\documentclass[aps,prl,reprint,nofootinbib,twoside,noeprint,superscriptaddress,longbibliography,floatfix]{revtex4-2}
\usepackage[T1]{fontenc}
\usepackage[utf8]{inputenc}
\usepackage{enumitem}
\usepackage{lmodern,amsmath,amssymb,mathtools,bm,booktabs,graphicx,xcolor}

\usepackage{tikz}
\usetikzlibrary{arrows.meta}
\usepackage{hyperref}
\hypersetup{colorlinks=true,linkcolor=blue!55!black,citecolor=blue!55!black,urlcolor=blue!55!black,
 pdfauthor={Mateo Cárdenes Wuttig, John Sous, Grace M. Sommers}}

\def\equationautorefname~#1\null{Eq. (#1)\null}
\newcommand{\tr}{\operatorname{tr}}
\newcommand{\rank}{\operatorname{rank}}
\newcommand{\diag}{\operatorname{diag}}
\usepackage{bbm}
\newcommand{\Ket}[1]{\lvert #1 \rangle\!\rangle}
\newcommand{\Bra}[1]{\langle \!\langle #1 \rvert}
\newcommand{\spn}{\operatorname{span}}
\newcommand{\U}{\mathrm U}
\newcommand{\C}{\mathbb C}
\newcommand{\ket}[1]{\lvert #1\rangle}
\newcommand{\bra}[1]{\langle #1\rvert}
\newcommand{\comment}[1]{}

\newcommand{\DU}[1]{\ensuremath{\mathrm{DU}_{#1}}}
\newcommand{\DUs}[1]{\ensuremath{\mathrm{DU}^*_{#1}}}
\newcommand{\FDU}[1]{\ensuremath{\mathrm{FDU}_{#1}}}
\newcommand{\dDU}[1]{\ensuremath{\overline{\mathrm{DU}}_{#1}}}

\usepackage[OT1]{fontenc}

\newcommand{\ours}{All Gates in the Two-Qutrit Dual-Unitary Hierarchy}
\newcommand{\yaffils}{\affiliation{Department of Applied Physics, Yale University, New Haven, Connecticut 06520, USA}
\affiliation{Yale Quantum Institute, Yale University, New Haven, Connecticut 06520, USA}}
\newcommand{\jaffils}
{\affiliation{Energy Sciences Institute, Yale University, West Haven, Connecticut 06516, USA}}
\hypersetup{pdftitle={\ours}}
\begin{document}
\setcounter{secnumdepth}{3}
\title{\ours}
\author{Mateo C\'ardenes Wuttig}\yaffils
\author{John Sous}\yaffils\jaffils
\author{Grace M. Sommers}\yaffils

\begin{abstract}
Dual-unitary circuits, which remain unitary when space and time are exchanged, are exactly solvable minimal models of quantum chaos. A complete parametrization of their gates is only known for qubits, which lack the perfect two-site gates that maximally scramble local quantum information.
Here we obtain one for qutrits, proving that, up to local rotations, every two-qutrit dual-unitary gate falls into one or more of three classes: perfect, a SWAP composed with an embedded controlled gate, or self-dual. 
We also find every gate in the hierarchy of generalized dual unitarity, which ends at the fifth level for qutrits and at the third for qubits.
These parametrizations constrain the dynamics of the corresponding circuits: they determine sufficient conditions for mixing and bound how fast operators spread.
\end{abstract}

\maketitle

\emph{Introduction.---} 
A brickwork quantum circuit models many-body quantum dynamics through discrete layers of unitary gates acting on two adjacent $q$-level sites (qudits)~\cite{nahum2017,nahum2018,keyserlingk2018,fisher2023}. When the dynamics remains unitary after exchanging time and space, the circuit is \textit{dual-unitary} (DU)~\cite{akila2016,gopalakrishnan2019,bertini2019,review}. This property allows exact calculations of entanglement growth~\cite{bertini2019prx,piroli2020,Zhou2020,zhou2022}, operator spreading~\cite{claeys2020front,bertini2020operator}, and dynamical correlations~\cite{bertini2019,piroli2020}. Dual unitarity accommodates a wide range of dynamical behavior, from integrable~\cite{gombor2022} and non-ergodic~\cite{claeys2021,borsi2022,holdendye2025} to maximally chaotic~\cite{bertini2018,bertini2019prx,bertini2021sff,aravinda}.
While some features of these circuits are fine-tuned,  recent works on generalized (\DU{k}) ~\cite{yu2024,foligno2024,rampp2024,Liu2025,rampp2025} and perturbed~\cite{kos2021,rampp2023} dual-unitary circuits, as well as asymptotically solvable ones~\cite{pickering2026}, approach more generic behavior while remaining analytically tractable in certain regimes. 
Yet without a complete parametrization, open questions remain about which properties hold for all of these gates. Only DU two-qubit gates ($q=2$) are fully parametrized: each such gate is a SWAP times an Ising gate, dressed by single-qubit gates~\cite{bertini2019}, leaving twelve free parameters~\cite{prosen}. 
For larger $q$, many families are known~\cite{krishnan1996,deschamps2016,rather2020,claeys2021,aravinda,borsi2022,gombor2022,claeys2022designs,rather2022,bell,singh2022,biunitary,rampp2025,clifford}, but no complete parametrization exists. Generalized DU gates are classified only for qubits at $k=2$ and $3$~\cite{yu2024}.

In this Letter, we address these gaps for the next simplest case, that of qutrits ($q=3$). Our complete parametrization of two-qutrit DU gates allows us to determine the largest number of real parameters for a smooth family of gates, as well as a tight bound on the entangling power of a gate required to ensure the exponential decay of dynamical correlations~\cite{bertini2019,aravinda}. Turning to the \DU{k} hierarchy, we classify all two-qutrit $\DU{k}$ gates for finite $k$. We prove that the hierarchy terminates at $k=5$ and show that, for both qubits and qutrits, every \textit{fully dual-unitary} ($\mathrm{FDU}_k$) gate~\cite{rampp2026fdu} with an even entanglement line tension already lies in $\DU{2}$.

\begin{figure*}[htb!]
\centering
\includegraphics[width=0.9\textwidth]{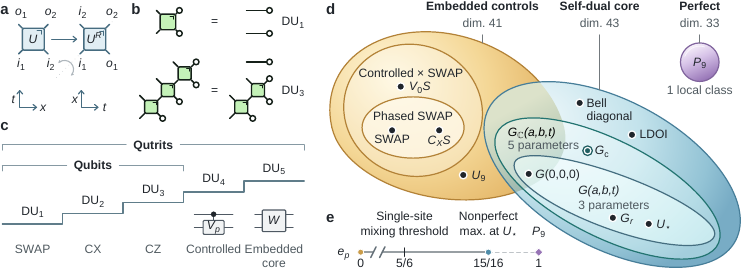}
\caption{\textbf{Two-qutrit (generalized) dual-unitary gates.}
(a) A two-qudit gate $U$ (left) and its dual $U^R$ (right) are related by exchanging space and time. 
(b) (Generalized) DU conditions in folded notation, where each green tensor corresponds to $U\otimes U^*$, and legs with open circles indicate contraction between the folded layers. A dual-unitary (\DU{1}) gate is unitary in the spatial direction, while a \DU{k}~gate satisfies the staircase condition (\autoref{duk}, shown here for $k=3$) along with its mirror image. 
(c) The \DU{k}~hierarchy terminates at $k=3$ for qubits and $k=5$ for qutrits. Representative two-qutrit gates are shown at the first level that includes them.
(d) Families of two-qutrit DU gates, with several known subfamilies marked: the perfect class~\cite{rather2023} (purple), which contains a single gate up to local equivalence (\autoref{perfectcore}); and two overlapping sets: gates with embedded controls (gold) and gates with a self-dual core $G=G^R$ of the form in \autoref{fig:proof}c (blue). The indicated dimensions include 33 real parameters for local rotations and a global phase. Up to this local equivalence, the self-dual core family and its subfamilies $G_{\mathbbm{C}}(a,b,t), G(a,b,t)$ have 10, 5, and 3 real parameters, respectively. 
(e) Every two-qutrit DU gate either has entangling power [\autoref{power}] $e_p=1$ (perfect gates), or $e_p \in [0,15/16]$~\cite{ratherthesis,seelman}. Circuits composed of gates with $e_p>5/6$, regardless of dressing by single-qutrit gates, are \textit{mixing}, {sharpening the threshold $7/8$ of Ref.~\cite{aravinda}:} infinite-temperature two-point correlations of traceless single-site observables decay exponentially.}
\label{fig:closure}
\end{figure*}

\emph{Preliminaries.---} Let $U \in \mathrm{U}(q^2)$ denote a two-qudit unitary gate, with matrix elements $U^{o_1 o_2}_{i_1 i_2} = \bra{o_1 o_2} U \ket{i_1 i_2}$. 
We label the computational basis states as $\ket 0,\ket1,\dots,\ket{q-1}$. Unitarity imposes $U U^\dag = U^\dag U = \mathbbm{1}$.
Exchanging space and time turns $U$ into its reshuffled gate $(U^R)^{i_2 o_2}_{i_1 o_1} = U^{o_1 o_2}_{i_1 i_2}$ (\autoref{fig:closure}a). The gate is \textit{dual-unitary} if $U^R$ is also unitary, $U^R U^{R\dagger} = U^{R\dagger} U^R = \mathbbm{1}$, depicted in the conventional ``folded notation'' in \autoref{fig:closure}b. Similarly, the gate is \textit{T-dual} if the partial transposes, $(U^{\Gamma_1})^{i_1 o_2}_{o_1 i_2} = (U^{\Gamma_2})^{o_1 i_2}_{i_1 o_2} = U^{o_1 o_2}_{i_1 i_2}$, are unitary. Since $U^{\Gamma_2}=(U^{\Gamma_1})^T$, the two are unitary together, and we write $U^\Gamma\equiv U^{\Gamma_1}$.

These conditions can be cast in a common framework through the Choi-Jamio\l{}kowski isomorphism~\cite{Jamiolkowski1972,Choi1975}: Viewing the gate $U$ as a four-qudit state in a doubled Hilbert space, $\Ket{U} = \sum_{o_1 o_2 i_1 i_2} U^{o_1 o_2}_{i_1 i_2} \Ket{i_1 i_2 o_1 o_2}$, imposing maximal entanglement across the input-output bipartition $(i_1 i_2 | o_1 o_2)$, the left-right bipartition $(i_1 o_1 | i_2 o_2)$, or the diagonally-opposite bipartition $(i_1 o_2 | i_2 o_1)$ yields unitarity, dual unitarity, or T-duality, respectively~\cite{goyeneche2015,borsi2022}.
Absolutely maximally entangled (AME) four-qudit states have maximal entanglement for all three bipartitions. Such gates are called \textit{perfect}, or 2-unitary, and only exist for $q\geq 3$~\cite{pastawski2015,goyeneche2015,higuchi2000,rather2022euler,amereview}.
 
Since bipartite entanglement of $\Ket{U}$ is unaffected by local unitary rotations, it is convenient to express the gate as a two-qudit ``core'' $G$ dressed by single-qudit unitaries:
\begin{equation}
 U=e^{i\phi}(u_1\otimes u_2)G(v_1\otimes v_2)\,,
 \label{lu} \quad u_i,v_i\in\mathrm{SU}(q).
\end{equation}
Two gates are locally equivalent if they can be written using the same core.
With the SWAP gate $S\ket{ij}=\ket{ji}$, finding all dual-unitary cores $G$ is equivalent to finding all gates $V = G S$ such that $V$ is T-dual~\cite{aravinda,deschamps2016}, where $V^\Gamma = G^R S$~\cite{aravinda}.

\emph{All dual-unitary qutrit gates.---} We prove that every dual-unitary two-qutrit gate belongs to at least one of the following three sets, shown in~\autoref{fig:closure}d:

\begin{enumerate}[wide, labelwidth=!] 
\item \textit{Perfect gate:}\label{case:perfect} 
As proven in Ref.~\cite{rather2023}, every perfect gate is locally equivalent to 
\begin{equation}
 P_9\ket{k,l}=\ket{k+l,k+2l},\qquad k,l\in\mathbb Z_3.
 \label{perfectcore}
\end{equation}
$P_9$, $P_9^R$, and $P_9^\Gamma$ are all permutation matrices. This set is isolated from the other two, since all other gates have entangling power at most $15/16$, while perfect gates reach the maximum, $1$ (\autoref{fig:closure}e).

\item \textit{Embedded controls:}\label{case:embedded} Every gate in this set is locally equivalent to either $G$ or $SGS$, where $V = GS$ takes the block-diagonal form shown in~\autoref{fig:proof}b. 

There are two subcases. In the \emph{uncoupled} case, the state $\ket{0}_1$ on the first qutrit is isolated from $\ket{1}_1, \ket{2}_1$, and the basis states are ordered as  $\ket{00},\ket{01},\ket{02}$; $\ket{10},\ket{20}$; $\ket{11},\ket{21}$; $\ket{12},\ket{22}$. In the \emph{coupled} case, the basis order is instead $\ket{00},\ket{01}$; $\ket{02},\ket{22}$; $\ket{10},\ket{20}$; $\ket{11},\ket{12}$; $\ket{21}$. Then
\begin{equation}
 V=\begin{cases}
 Q_0\oplus W_0\oplus W_1\oplus W_2 & \text{(uncoupled)}\\
 \Tilde{Q}_0\oplus H_a\oplus W_0\oplus M_1 \oplus 1 & \text{(coupled)},
 \end{cases}
 \label{control}
\end{equation}
where $\oplus$ denotes the direct sum. 
Here $Q_0\in\U(3)$, and all other blocks are unitaries in $\U(2)$. All matrices can be chosen freely, except $H_a$, which reads,
\begin{equation}
 H_a=\begin{pmatrix}a&\sqrt{1-a^2}\\ \sqrt{1-a^2}&-a\end{pmatrix},\qquad 0\le a<1 .
 \label{mixing}
\end{equation}
Off-diagonal elements of $H_a$ couple $\ket{0}_1$ to $\ket{2}_1$. Note that $H_a$ is diagonal for $a=1$, which reduces to the uncoupled case.

We call this set ``embedded controls'' because each block acts on one qutrit conditioned on a fixed state of the other. For example, in the uncoupled case, $Q_0$ is applied on the second qutrit if the first qutrit occupies $\ket{0}_1$. Otherwise, the second qutrit in state $\ket{j}_2$ acts as the control for applying $W_j$ on the subspace spanned by $\ket{1}_1, \ket{2}_1$ of the first qutrit.

Taking the partial transpose on the first qutrit implements a transpose within the blocks $W_j$, $H_a$, while preserving the block-diagonal structure. Unitarity of $V^\Gamma$, and thus dual-unitarity of $G$, immediately follows. 
\begin{figure*}[t]
\centering
\includegraphics[width=1\textwidth]{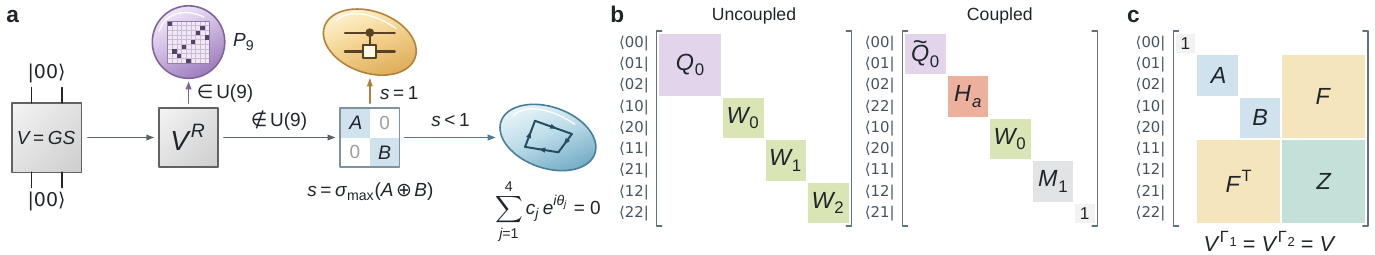}
\caption{
\textbf{Constructing a two-qutrit DU gate.} (a) Constructing a DU core $G$: Begin with a T-dual gate $V=GS$, which by a local change of basis can be chosen to stabilize the \textit{anchor} $\ket{00}$. If $V^R$ is unitary, then $V$ is perfect, and locally equivalent to $P_9$. Otherwise, let $s$ denote the largest singular value of the $4\times 4$ block containing one excited qutrit. If $s=1$, $V$ is an embedded control gate, which further splits into the uncoupled and coupled subcases (b). If $s<1$, local rotations make $V=V^{\Gamma_1}=V^{\Gamma_2}$, imposing the form depicted in (c) along with a ``quadrilateral'' phase constraint. 
In (b) and (c), the basis at left labels both rows and columns. Blank entries are zero.}
\label{fig:proof}
\end{figure*}
\item \emph{Self-dual cores:}\label{case:symmetric} 
The third set consists of cores that are self-dual, $G=G^R$, or equivalently $V=V^\Gamma$, and whose $V$ takes the form shown in~\autoref{fig:proof}c, where the basis states are ordered by the number $n$ of qutrits outside $\ket{0}$: $\ket{00}$; $\ket{01},\ket{02},\ket{10},\ket{20}$; $\ket{11}, \ket{12},\ket{21},\ket{22}$. Then
\begin{equation}
 V=1\oplus\begin{pmatrix}A\oplus B&F\\F^T&Z\end{pmatrix},
 \label{block}
\end{equation}
where $A,B$ are $2\times 2$ submatrices and $F$ is a $4\times 4$ matrix that couples the $n=1$ with the $n=2$ subspace.
It decomposes into
\begin{equation}\label{eq:F}
    F = \begin{pmatrix} P \\ Q \end{pmatrix}, \quad P = \begin{pmatrix} P_1 & P_2 \end{pmatrix}, \quad Q = \begin{pmatrix} q_{11}^\dag & q_{12}^\dag \\ q_{21}^\dag & q_{22}^\dag \end{pmatrix},
\end{equation}
where $P_1$ and $P_2$ are complex symmetric $2\times 2$ matrices, the $q_{ab}$ are column vectors in $\C^2$, and $q_{12}=q_{21}$.
The matrices $P$ and $Q$ satisfy $P Q^\dag = 0$, implying that $F F^\dag$ is block diagonal. Using a singular value decomposition, we write $F=X\diag(\sigma_j)Y^\dagger$, where $0<\sigma_j \leq 1$, and we can therefore take $X$ to be block diagonal.
We then fill the remaining matrices on the diagonal, $D=A\oplus B$ and $Z$, as $D=X\Lambda X^T$ and $Z=-\overline{Y\Lambda Y^T}$ with $\Lambda=\diag\left(e^{i\theta_j}\sqrt{1-\sigma_j^2}\right)$. The phases $\theta_j$ satisfy
\begin{equation}
 \sum_{j=1}^4 c_j e^{i\theta_j}=0,
 \label{closure}
\end{equation}
with $c_j=(Y_{1j} Y_{4j} - Y_{2j} Y_{3 j})\sqrt{1-\sigma_j^2}$.
Geometrically, the four terms are the sides of a quadrilateral with side lengths $|c_j|$, which exists exactly when no side exceeds the sum of the other three.~\autoref{closure} implies that $\bra{11} V \ket{22} = \bra{12} V \ket{21}$, which, together with the form of $F, D,$ and $Z$, is the only remaining condition needed to ensure $V = V^\Gamma$. The unitarity of $V$, and thus of $V^\Gamma$, can be seen by transforming into the singular bases of $F$, as detailed in~\autoref{sec:strict} of the Supplemental Material~\cite{supplemental}. 
\end{enumerate}
\vspace{-2mm}

The sets of embedded controls and self-dual cores overlap: a coupled embedded control is also a self-dual core exactly when none of $\tilde{Q}_0$, $W_0$, and $M_1$ are diagonal, while an uncoupled one never is (\autoref{sec:overlap} of the SM).

\emph{Completeness.---}
To prove that these three sets are exhaustive, we use two basic facts: (1) dual unitarity is preserved under local rotations, and (2) every two-qutrit unitary maps at least one product input to a product output~\cite{chen}. Together, these properties allow us to transform to a basis in which the input $\ket{00}$, which we call \textit{anchor}, is left untouched by the gate:
\begin{equation}
    G\ket{00} = V\ket{00} = \ket{00} \,.
\end{equation}
Unitarity of $V$ forces $\bra{00} V \ket{jk} = \bra{jk} V \ket{00} = 0$, and similarly for $V^\Gamma$, for all $\ket{jk} \neq \ket{00}$, restricting the support of $V$ to the blocks illustrated in \autoref{fig:proof}c.

We then use unitarity of $V$ and $V^\Gamma$ to impose a series of relations between and within the blocks. For example, the top right block again decomposes as in~\autoref{eq:F}, with $P Q^\dag = 0$. The lower left block, which need not equal $F^T$, decomposes as 
\begin{equation}
    F' = \begin{pmatrix} P' & Q' \end{pmatrix}, \quad P' = \begin{pmatrix} P'_1 \\ P'_2
    \end{pmatrix},
\end{equation}
with $P_1', P_2'$ a pair of $2\times 2$ matrices and $Q'$ a $4\times 2$ matrix satisfying $P'^\dag Q' = 0$. A full list of identities is provided in~\autoref{sec:anchor} of the SM.  
The remainder of the proof follows \autoref{fig:proof}(a). 
We first ask if $V^R$ is unitary, i.e., if $G$ is perfect. 
If not, consider the largest singular value $s\leq 1$ of $A\oplus B$. If $s=1$, then either $A$ or $B$ has a singular value of $1$; exchange sites as needed so that $A$ has the singular values $(1,a)$. Local rotations then bring $A$ to $\diag(1,a)$ and, by orthonormality, make $V$ fix $\ket{01}$ and couple $\ket{02}$ only to $\ket{22}$. This leaves two subcases:

If $a=1$, $V$ also fixes $\ket{02}$. On the remaining six states, where the first qutrit is in $\ket{1}$ or $\ket{2}$, $V$ is a T-dual gate on a qubit and a qutrit. Such a gate maps the $j$th of three orthonormal states of the qutrit to the $j$th of another orthonormal set while applying a unitary $W_j$ to the qubit~\cite{deschamps2016}. Rotating the input and output of the second qutrit into these bases gives the uncoupled form.

If $a<1$, both the coupled and uncoupled form can be obtained, as detailed in SM \autoref{sec:embedded}.

Finally, if $s<1$, we invoke additional block identities to prove that the pairs $P_1, P_2$ and $P_1', P_2'$ span the same two-dimensional space, and are related by a unitary transformation. Local rotations on the first qutrit make this unitary transformation the identity, leading to $V^{\Gamma_1}=V$~\cite{seelman}; similar reasoning applied to the second qutrit proves $V^{\Gamma_2} = V$. It remains to show that if $s<1$ and $V^{\Gamma_1}=V^{\Gamma_2}=V$, then $V$ must be constructed as in case~\ref{case:symmetric} above, which is proved in ~\autoref{sec:strict} of the SM.

We note that for larger local dimensions, anchors are no longer guaranteed~\cite{chen}, and there are infinitely many locally inequivalent perfect gates~\cite{rather2023}, so a complete parametrization would require a different approach from the one used here.

\emph{Dimension counting and examples.---} Our classification also determines how many real parameters each set has; see \autoref{sec:dimension} of the SM. Perfect gates have only the 33 parameters of~\autoref{lu}, and embedded controls have 41. For self-dual cores, the 16 parameters of $F$ are reduced to 8 by local rotations, while the phases $\theta_j$ subject to the quadrilateral constraint [\autoref{closure}] contribute an additional 2 real parameters, giving $8+2+33=43$. 
Thus, the largest smooth family has 43 parameters, fewer than the $(2q-1)q^2=45$ conjectured from a tangent space construction in Refs.~\cite{deschamps2016,prosen}.

Examples of gates with self-dual cores include a five-parameter family $G_{\mathbb C}(a,b,t)$ of self-dual cores, which couples each $n=1$ state to a single $n=2$ state with $A=\left(\begin{smallmatrix}a&t\\t&-\bar a\end{smallmatrix}\right)$ and $B=\left(\begin{smallmatrix}b&t\\t&-\bar b\end{smallmatrix}\right)$ for complex $a,b$ and real $t$ with $|a|^2+t^2<1$ and $|b|^2+t^2<1$. Its real subfamily $G(a,b,t)$, with real $a,b$, contains $G_{\rm r}=G(1/9,4/9,4/9)$, a gate outside the earlier explicit families listed in the SM. The gates $G(a,b,0)$ are also embedded controls, and $a=b=0$ gives the family discussed in Ref.~\cite{ratherthesis}~(\autoref{sec:example} of the SM).

\emph{Entangling power and mixing.---} Dual-unitary circuits range from integrable -- such as SWAP circuits -- to maximally chaotic, or Bernoulli~\cite{bertini2019,aravinda}. Prior work has tied the mixing and ergodicity properties of a dual-unitary brickwork circuit to the \textit{entangling power}~\cite{zanardi} of its gates~\cite{aravinda}, which for DU two-qutrit gates reads,
\begin{equation}
 e_p(U)=\frac{81-\tr[(U^\Gamma U^{\Gamma\dagger})^2]}{72},
 \label{power}
\end{equation}
such that $e_p=1$ for perfect gates and $e_p=0$ for SWAP.
 
We use our complete parameterization to derive two tight bounds. First, we prove that every circuit built from a gate with $e_p>5/6$, dressed by arbitrary single-qutrit gates, is \textit{mixing}: infinite-temperature two-point correlations of all traceless single-site observables decay exponentially. In a dual-unitary circuit, these correlations can be nonvanishing only along the light cone. The eigenvalues of the two channels that carry these correlations dictate the mixing properties of the circuit: each non-decaying mode corresponds to an eigenvalue with unit modulus, and thus to a singular value $s=1$. 

While the eigenvalues of the channels depend on local rotations, the singular values do not. We prove that if either channel, restricted to traceless operators, has a singular value of 1, then $G^\Gamma$ has rank $\leq 4$ and spectral norm $\geq \sqrt{3}$, hence $e_p\le5/6$ via~\autoref{power}. This threshold, which improves upon the bound $(q^2-2)/(q^2-1)=7/8$ of Ref.~\cite{aravinda}, is saturated (\autoref{sec:transport} of the SM). Second, $\tr[(G^\Gamma G^{\Gamma\dagger})^2]\ge81/\rank G^\Gamma$ and $\rank G^\Gamma\le6$ for all nonperfect gates, which therefore satisfy $e_p\le15/16$~\cite{ratherthesis,seelman}. The gate $U_\star = G(0,0,1/2)$ saturates this bound, leaving a gap below the perfect gates (\autoref{fig:closure}e). This proves that perfect gates are an isolated set.

\emph{Generalized dual-unitaries.---} The dual unitarity condition (\autoref{fig:closure}b) can be weakened to a condition on a staircase of $k$ gates as follows~\cite{yu2024}. Let $\mathcal{T}_0 = \mathbbm{1}_q$ and define the staircase $\mathcal T_k(U)=U^R_{k,k+1}\cdots U^R_{2,3}U^R_{1,2}$, where $U^R_{m,m+1}$ acts on sites $m,m+1$ of a chain. A gate $U$ belongs to $\DU{k}$ when both $\mathcal{T}_k(U)$ and $\mathcal{T}_k(U^T)$ satisfy
\begin{equation}
 \mathcal T_k^\dag \mathcal T_k=\mathcal T_{k-1}^\dag\mathcal T_{k-1} \otimes \mathbbm{1}_q.
 \label{duk}
\end{equation}
The folded staircase in \autoref{fig:closure}b shows the condition for $U$, while its mirror image corresponds to the condition on $U^T$. For $k=1$, both conditions are equivalent to dual unitarity. For $k>1$, unlike dual unitarity, these conditions are not invariant under arbitrary local rotations, but they remain invariant under phases, site exchange, and $U\mapsto(u_1\otimes u_2)U(u_2^\dagger\otimes u_1^\dagger)$.

In ~\autoref{sec:hierarchy} and \autoref{sec:spectators} of the SM, we prove that for qutrits, the hierarchy terminates at level five:
\begin{equation}
\DU{1}\subsetneq\DU{2}\subsetneq\DU{3}\subsetneq\DU{4}\subsetneq\DU{5}=\DU{k}\quad(k\ge5).
 \label{duchain}
\end{equation}
SM \autoref{tab:levels} lists the gates that first enter each level, examples of which are shown in~\autoref{fig:closure}c. For qubits, the hierarchy stops at $k=3$, proving that the complete parameterization of \DU{2}~and \DU{3}~in Ref.~\cite{yu2024} exhausts the hierarchy.

A useful organizing principle for the lower levels of this hierarchy is the operator Schmidt rank $\mathcal{R}$ of $U$, which equals the rank of $U^R$~\cite{muller2018}. DU gates have a flat Schmidt spectrum with the maximal rank, $\mathcal{R}=q^2$. This has immediate implications for the growth of entanglement: the entanglement line tension $\mathcal{E}(v)$, which quantifies the density of information flow across a spacetime cut of slope $v$, is a constant~\cite{Zhou2020}, and the entanglement velocity $v_E = \mathcal{E}(0)$ is maximal~\cite{zhou2022}. For DU2 gates, the Schmidt spectrum remains flat~\cite{foligno2024}, and the entanglement velocity is set by the Schmidt rank, $v_E = \log \mathcal{R}/\log q^2$~\cite{rampp2024}. For qutrits, we find that gates belonging to \DU{2} but not \DU{1} are either products of single-qutrit  gates ($\mathcal{R}=1, v_E=0$) or controlled unitaries with $\mathcal{R}=3$ and $v_E=1/2$. This proves the $q=3$ case of the conjecture of Ref.~\cite{rampp2024} that the Schmidt rank of an entangling \DU{2} gate divides $q^2$.

Additional controlled gates, with $\mathcal{R}=2,3$, appear at $k=3$ and $k=4$, selected by a simple graph criterion. Gates with $\mathcal{R}=4,5$ first enter at levels $k=4$ and $k=5$. Each gate acts as a two-qubit gate on two states of each qutrit, while the third state, a spectator, undergoes a single-qutrit rotation. With our parametrization in hand, we also answer, for $q=2$ and $q=3$, a question posed by Ref.~\cite{rampp2024}: all gates that first satisfy~\autoref{duk} for $k\geq 3$ have a butterfly velocity $v_B < 1$. This means that the operator front is strictly inside the light cone, in contrast to \DU{1}~and entangling \DU{2}~circuits, as proven in SM~\cite{supplemental}.

For $k\geq 3$, the \DU{k} conditions alone make the line tension and correlations solvable only in part of the light cone. To make them solvable everywhere while potentially allowing richer behavior than \DU{1}~and \DU{2}~alone, Ref.~\cite{rampp2026fdu} introduced a complementary set of conditions. Gates that satisfy both are called fully dual-unitary, $\mathrm{FDU}_k$.
We find, however, that for $q=2$ and $q=3$, all $\mathrm{FDU}_k$ gates already satisfy the staircase condition~\autoref{duk} for $U$ and/or $U^T$ at $k=2$. 
Thus, every fully dual-unitary gate has at most three discrete directions of information flow, which manifest as kinks in $\mathcal{E}(v)$~\cite{Sommers2024,rampp2025solvable} (\autoref{sec:fdu} of the SM).

\emph{Outlook.---} In this Letter, we fully parametrized two-qutrit gates at all finite levels of the dual unitary hierarchy. Circuits composed of (generalized) dual unitary gates constitute an important class of (partially) solvable quantum dynamics, and our classification inspires further questions about these dynamics. For example, we have shown that circuits built from any dual-unitary gate with $e_p>5/6$ or $\rank(U^\Gamma)>4$ are mixing. Below these thresholds, it remains open which gates are still mixing and which instead carry local conserved charges~\cite{Bertini2020soliton,holdendye2025}. It is also natural to ask which of these gates, beyond the self-dual kicked Ising family considered in Ref.~\cite{bertini2021sff}, lead to random-matrix spectral statistics, and how they approach generic behavior under perturbations~\cite{kos2021,rampp2023}. On qubits, dual-unitary gates have served as a testbed for quantum simulations~\cite{Mi2021,Chertkov2022,Fischer2026} and have also been used for measurement-based quantum computation~\cite{Stephen2024}; exploring these applications with qutrits is another potential research avenue. 

\emph{Statement of AI use.---} 
OpenAI's ChatGPT 6 Pro and Codex Astra-6 were prompted to derive a complete parametrization of dual-unitary gates for qutrits. The LLMs were then guided to simplify and explain the proofs, to perform supporting calculations, and to derive results on the dual-unitary hierarchy. 
Codex and Claude Opus 5.5 were used to create figures, produce a manuscript draft, and assist with literature review. We directed the agentic systems, reviewed and critiqued all LLM-generated content, and rewrote the manuscript. We assume full responsibility for the results. 

\emph{Acknowledgments.---}
This material is based upon work supported by the U.S. Department of Energy, Office of Science, National Quantum Information Science Research Centers, Co-design Center for Quantum Advantage (C2QA) under contract number DE-SC0012704.

\clearpage
\onecolumngrid
\makeatletter
\let\set@footnotewidth\set@footnotewidth@one
\let\compose@footnotes\compose@footnotes@one
\onecolumn@grid@setup
\makeatother
\setcounter{page}{1}
\pdfbookmark[0]{Supplemental Material}{supplement}
\begin{center}
{\large\bfseries Supplemental Material to: ``\ours''\par}
\end{center}
\makeatletter
\g@addto@macro\normalsize{%
 \setlength{\abovedisplayskip}{4pt plus 1pt minus .5pt}%
 \setlength{\belowdisplayskip}{4pt plus 1pt minus .5pt}%
 \setlength{\abovedisplayshortskip}{2pt plus 1pt}%
 \setlength{\belowdisplayshortskip}{4pt plus 1pt minus .5pt}}
\renewcommand\section{\@startsection{section}{1}{\z@}
 {12pt plus 2pt minus 1pt}{6pt}
 {\normalfont\small\bfseries\centering}}
\renewcommand\subsection{\@startsection{subsection}{2}{\z@}
 {8pt plus 2pt minus 1pt}{4pt}
 {\normalfont\small\bfseries}}
\makeatother
\normalsize
\setcounter{section}{0}\setcounter{subsection}{0}\setcounter{equation}{0}\setcounter{figure}{0}\setcounter{table}{0}
\renewcommand{\thesection}{\Roman{section}}
\renewcommand{\thesubsection}{\thesection.\Alph{subsection}}
\makeatletter\def\p@subsection{}\makeatother
\numberwithin{equation}{section}
\renewcommand{\theequation}{S\arabic{section}.\arabic{equation}}
\renewcommand{\thefigure}{S\arabic{figure}}
\renewcommand{\thetable}{S\arabic{table}}
\renewcommand*{\theHsection}{supp.\arabic{section}}
\renewcommand*{\theHsubsection}{supp.\arabic{section}.\arabic{subsection}}
\renewcommand*{\theHequation}{supp.\arabic{section}.\arabic{equation}}
\renewcommand*{\theHfigure}{supp.\arabic{figure}}
\renewcommand*{\theHtable}{supp.\arabic{table}}
\newcommand{\lettereq}[2]{\ifcsname r@#1\endcsname\eqref{#1}\else(#2)\fi}
\newcommand{\letterfig}[2]{\ifcsname r@#1\endcsname\ref{#1}\else#2\fi}
\newtheorem{proposition}{Proposition}\renewcommand{\theproposition}{S\arabic{proposition}}\def\theHproposition{supp.prop.\arabic{proposition}}
\newtheorem{lemma}{Lemma}\renewcommand{\thelemma}{S\arabic{lemma}}\def\theHlemma{supp.lemma.\arabic{lemma}}
\newtheorem{corollary}{Corollary}[proposition]
\makeatletter
\@ifundefined{proof}{%
 \newif\if@sqed
 \newenvironment{proof}[1][Proof]{\par\global\@sqedfalse\noindent\textit{#1.}\ }{\if@sqed\else\nobreak\hfill$\square$\fi\par}
 \newcommand{\qedhere}{\nobreak\hfill$\square$\global\@sqedtrue}}{}
\makeatother

\usetikzlibrary{arrows.meta}
\colorlet{qtGate}{blue!12}
\colorlet{qtAdj}{orange!18}
\colorlet{qtFold}{green!30!white}
\colorlet{dtFold}{black!30!white}
\newcommand{\qpic}[1]{\vcenter{\hbox{\begin{tikzpicture}[x=1pt,y=1pt,line width=.62pt,line cap=round,line join=round]#1\end{tikzpicture}}}}
\newcommand{\qbody}[2]{%
 \draw[rounded corners=1.4pt,fill=#1] (-7,-7) rectangle (7,7);
 \draw[line width=.48pt] (3.1,5.4)--(5.4,5.4)--(5.4,3.1);
 \node[inner sep=0pt] at (-.4,-.6) {$\scriptstyle #2$};}
\newcommand{\qbodym}[2]{%
 \draw[rounded corners=1.4pt,fill=#1] (-7,-7) rectangle (7,7);
 \draw[line width=.48pt] (-3.1,-5.4)--(-5.4,-5.4)--(-5.4,-3.1);
 \node[inner sep=0pt] at (.4,-.6) {$\scriptstyle #2$};}
\newcommand{\qlegs}{\draw (-7,7)--(-12,12) (7,7)--(12,12)
 (-7,-7)--(-12,-12) (7,-7)--(12,-12);}
\newcommand{\qcomponent}[6]{\qpic{\qlegs\qbody{#1}{#2}
 \node[anchor=south east,inner sep=.3pt] at (-12,12) {$\scriptstyle #3$};
 \node[anchor=south west,inner sep=.3pt] at (12,12) {$\scriptstyle #4$};
 \node[anchor=north east,inner sep=.3pt] at (-12,-12) {$\scriptstyle #5$};
 \node[anchor=north west,inner sep=.3pt] at (12,-12) {$\scriptstyle #6$};}}
\newcommand{\qopen}[2]{\draw[fill=white,line width=.7pt] (#1,#2) circle (1.7pt);}
\newcommand{\Xclose}[5]{\fill (#1,#2) circle (2pt);
\node[anchor=west, inner sep=0pt]
  at (#3,#4) {#5};}
\newcommand{\qfolded}[1]{\qpic{\qlegs\qbody{qtFold}{}#1}}
\newcommand{\dfolded}[1]{\qpic{\qlegs\qbody{dtFold}{}#1}}
\newcommand{\qfoldedW}[1]{\qpic{\qlegs\qbody{qtFold}{W}#1}}
\newcommand{\qunfold}{\qpic{%
 \begin{scope}[shift={(3,2)}]\qlegs
 \draw[rounded corners=1.4pt,fill=qtAdj] (-7,-7) rectangle (7,7);
 \draw[line width=.48pt] (3.1,-5.4)--(5.4,-5.4)--(5.4,-3.1);\end{scope}
 \begin{scope}[shift={(-3,-2)}]\qlegs\qbody{qtGate}{}\end{scope}}}
\newcommand{\qstack}[4]{\qpic{%
 \begin{scope}[shift={(0,12)}]\qlegs\qbody{#1}{#2}\end{scope}
 \begin{scope}[shift={(0,-12)}]\qlegs\qbody{#3}{#4}\end{scope}}}
\newcommand{\qside}[4]{\qpic{%
 \begin{scope}[shift={(-12,0)}]\qlegs\qbody{#1}{#2}\end{scope}
 \begin{scope}[shift={(12,0)}]\qlegs\qbodym{#3}{#4}\end{scope}}}
\newcommand{\qsidel}[4]{\qpic{%
 \begin{scope}[shift={(-12,0)}]\qlegs\qbodym{#1}{#2}\end{scope}
 \begin{scope}[shift={(12,0)}]\qlegs\qbody{#3}{#4}\end{scope}}}
\newcommand{\qvlines}{\qpic{\draw (-8,-22)--(-8,22) (8,-22)--(8,22);}}
\newcommand{\qhlines}{\qpic{\draw (-16,-10)--(16,-10) (-16,10)--(16,10);}}
\newcommand{\dstair}[1]{%
  \qpic{%
    \begin{scope}[scale=.78,transform shape]
      \foreach \step in {1,...,#1}{%
        \begin{scope}[
          shift={({24*(\step-1)},{-24*(\step-1)})}
        ]
          \qlegs
          \ifnum\step=1\relax
            \qbody{dtFold}{}
            \qopen{-12}{12}
          \else
            \qbody{qtFold}{}
          \fi
          \qopen{-12}{-12}
        \end{scope}
      }
    \end{scope}%
  }%
}

\newcommand{\dstairT}[1]{%
  \qpic{%
    \begin{scope}[scale=.78,transform shape]
      \foreach \step in {1,...,#1}{%
        \begin{scope}[
          shift={({24*(\step-1)},{-24*(\step-1)})}
        ]
          \qlegs
          \ifnum\step=#1\relax
            \qbody{dtFold}{}
          \else
            \qbody{qtFold}{}
          \fi

          \qopen{12}{12}

          \ifnum\step=#1\relax
            \qopen{12}{-12}
          \fi
        \end{scope}
      }
    \end{scope}%
  }%
}

\providecommand{\qstairgenbody}[3]{}
\renewcommand{\qstairgenbody}[3]{%
  \foreach \step in {0,1,3}{%
    \ifnum\step<#3\relax\else
      \begin{scope}[shift={({24*#1*\step},{-24*\step})}]
        \qlegs\qbody{qtFold}{}
        \qopen{{-12*#1}}{-12}
        \ifnum\step=#3\relax
          \qopen{{-12*#1}}{12}
        \fi
      \end{scope}%
    \fi
  }%
  \draw[dashed] ({36*#1},-36)--({60*#1},-60);
  \ifnum#3=1\relax
    \draw ({12*#1},0)--({-12*#1},0);
    \qopen{{-12*#1}}{0}
  \fi
  \draw[{Stealth[length=3pt]}-{Stealth[length=3pt]},line width=.4pt]
    ({(24*#3-30)*#1},{-24*#3-6})--({54*#1},-90);
  \node[inner sep=1pt] at
    ({(12*#3+3)*#1},{-12*#3-57}) {$#2$};
}

\providecommand{\qstairgen}[1]{}
\renewcommand{\qstairgen}[1]{\qpic{%
  \begin{scope}[scale=.78,transform shape]
    \qstairgenbody{-1}{#1}{0}
  \end{scope}}}
\providecommand{\qstairidgen}[1]{}
\renewcommand{\qstairidgen}[1]{\qpic{%
  \begin{scope}[scale=.78,transform shape]
    \qstairgenbody{-1}{#1}{1}
  \end{scope}}}
\providecommand{\qstairgenm}[1]{}
\renewcommand{\qstairgenm}[1]{\qpic{%
  \begin{scope}[scale=.78,transform shape]
    \qstairgenbody{1}{#1}{0}
  \end{scope}}}
\providecommand{\qstairidgenm}[1]{}
\renewcommand{\qstairidgenm}[1]{\qpic{%
  \begin{scope}[scale=.78,transform shape]
    \qstairgenbody{1}{#1}{1}
  \end{scope}}}

\newcommand{\qstairbody}[1]{%
 \foreach \step in {1,...,#1}{%
  \begin{scope}[shift={({24*(\step-1)},{-24*(\step-1)})}]
  \qlegs\qbody{qtFold}{}\qopen{12}{12}
  \ifnum\step=#1\relax\qopen{12}{-12}\fi
  \end{scope}}}
\newcommand{\qstair}[1]{\qpic{\begin{scope}[scale=.78,transform shape]\qstairbody{#1}\end{scope}}}
\newcommand{\qstairid}[1]{\qpic{\begin{scope}[scale=.78,transform shape]\qstairbody{#1}
 \draw ({24*#1-16},{-24*#1-4})--({24*#1+4},{-24*#1-4});\qopen{{24*#1+4}}{{-24*#1-4}}
 \end{scope}}}
\newcommand{\qstairbodym}[1]{%
 \foreach \step in {1,...,#1}{%
  \begin{scope}[shift={({-24*(\step-1)},{-24*(\step-1)})}]
  \qlegs\qbody{qtFold}{}\qopen{-12}{12}
  \ifnum\step=#1\relax\qopen{-12}{-12}\fi
  \end{scope}}}
\newcommand{\dstairm}[1]{%
  \qpic{%
    \begin{scope}[scale=.78,transform shape]
      \foreach \step in {1,...,#1}{%
        \begin{scope}[
          shift={({-24*(\step-1)},{-24*(\step-1)})}
        ]
          \qlegs
          \ifnum\step=1\relax
            \qbody{dtFold}{}
            \qopen{12}{12}
          \else
            \qbody{qtFold}{}
          \fi
          \qopen{12}{-12}
        \end{scope}
      }
    \end{scope}%
  }%
}

\newcommand{\qstairm}[1]{\qpic{\begin{scope}[scale=.78,transform shape]\qstairbodym{#1}\end{scope}}}
\newcommand{\qstairidm}[1]{\qpic{\begin{scope}[scale=.78,transform shape]\qstairbodym{#1}
 \draw ({-24*#1+16},{-24*#1-4})--({-24*#1-4},{-24*#1-4});\qopen{{-24*#1-4}}{{-24*#1-4}}
 \end{scope}}}
\newcommand{\qmap}[3]{\draw[fill=white,rounded corners=1pt] ({#1-7},{#2-4.5}) rectangle ({#1+7},{#2+4.5});
 \node[inner sep=0pt] at (#1,#2) {$\scriptstyle #3$};}
\newcommand{\qcorner}{\qpic{\begin{scope}[scale=.78,transform shape]
 \qlegs\qbody{qtFold}{W}
 \begin{scope}[shift={(-24,24)}]\qlegs\qbody{qtFold}{W}\end{scope}
 \begin{scope}[shift={(0,48)}]\qlegs\qbody{qtFold}{W}\end{scope}
 \draw (12,12)--(12,36) (12,60)--(12,76);
 \qmap{12}{24}{\tilde\Phi_U}\qmap{12}{68}{T}
 \node[anchor=north east,inner sep=.3pt] at (-12,-12) {$\scriptstyle X$};
 \node[anchor=north west,inner sep=.3pt] at (12,-12) {$\scriptstyle \mathbbm{1}$};
 \node[anchor=north east,inner sep=.3pt] at (-36,12) {$\scriptstyle A$};
 \end{scope}}}
\newcommand{\qdustair}{%
 \draw[dashed] (12,60)--(36,84);
 \begin{scope}[shift={(48,96)}]\qlegs\qbody{qtFold}{}\qopen{12}{-12}\end{scope}
 \begin{scope}[shift={(72,120)}]\qlegs\qbody{qtFold}{}\qopen{12}{12}\qopen{12}{-12}\end{scope}
 \draw[{Stealth[length=3pt]}-{Stealth[length=3pt]},line width=.4pt] (-46,46)--(50,142);
 \node at (-6,102) {$k$};}
\newcommand{\qdustarl}{\qpic{\begin{scope}[scale=.62,transform shape]
 \qlegs\qbody{qtFold}{}\qopen{12}{-12}
 \begin{scope}[shift={(-24,24)}]\qlegs\qbody{qtFold}{}\end{scope}
 \begin{scope}[shift={(24,24)}]\qlegs\qbody{qtFold}{}\qopen{12}{12}\qopen{12}{-12}\end{scope}
 \begin{scope}[shift={(0,48)}]\qlegs\qbody{qtFold}{}\end{scope}
 \qdustair\end{scope}}}
\newcommand{\qdustarr}{\qpic{\begin{scope}[scale=.62,transform shape]
 \qlegs\qbody{qtFold}{}\qopen{12}{12}\qopen{12}{-12}
 \begin{scope}[shift={(-24,24)}]\qlegs\qbody{qtFold}{}\end{scope}
 \begin{scope}[shift={(0,48)}]\qlegs\qbody{qtFold}{}\qopen{12}{-12}\end{scope}
 \qdustair\end{scope}}}
\colorlet{qtFoldTwo}{violet!25}
\newcommand{\qsq}[2]{\draw[fill=white,line width=.7pt] ({#1-1.6},{#2-1.6}) rectangle ({#1+1.6},{#2+1.6});}
\newcommand{\qstairtwo}[1]{\qpic{\begin{scope}[scale=.78,transform shape]
 \foreach \step in {1,...,#1}{%
  \begin{scope}[shift={({24*(\step-1)},{24*(\step-1)})}]
  \qlegs\qbody{qtFoldTwo}{}\qsq{-12}{12}\qopen{12}{-12}
  \ifnum\step=1\relax\qsq{-12}{-12}\fi
  \ifnum\step=#1\relax\qopen{12}{12}\fi
  \end{scope}}\end{scope}}}

\newcommand{\qstairin}[2]{\qpic{\begin{scope}[scale=.78,transform shape]
 \foreach \step in {1,...,#1}{%
  \begin{scope}[shift={({24*(\step-1)},{24*(\step-1)})}]
  \qlegs\qbody{qtFold}{}\qopen{12}{-12}
  \ifnum\step=1\relax\Xclose{-12}{-12}{-24}{-18}{#2}\fi
  \end{scope}}\end{scope}}}
\newcommand{\qstairino}[2]{\qpic{\begin{scope}[scale=.78,transform shape]
 \foreach \step in {1,...,#1}{%
  \begin{scope}[shift={({24*(\step-1)},{24*(\step-1)})}]
  \qlegs\qbody{qtFold}{}\qopen{12}{-12}
  \ifnum\step=#1\relax\qopen{12}{12}\fi
  \ifnum\step=1\relax\Xclose{-12}{-12}{-24}{-18}{#2}\fi
  \end{scope}}\end{scope}}}
\newcommand{\qTdiagram}[2]{%
  \qpic{\begin{scope}
    \draw (0,-12.5)--(0,-4.5);
    \fill (0,-12.5) circle (2pt);
    \node[anchor=east,inner sep=3pt] at (0,-12.5)
      {$\scriptstyle#1$};

    \qmap{0}{0}{T}

    \draw[line width=1.2pt] (-7,4.5)--(-15,12.5);
    \node[anchor=south east,inner sep=1pt] at (-15,12.5)
      {$\scriptstyle n$};

    \draw (7,4.5)--(15,12.5);

    #2
  \end{scope}}%
}
\newcommand{\qdustairm}{%
 \draw[dashed] (-12,60)--(-36,84);
 \begin{scope}[shift={(-48,96)}]\qlegs\qbody{qtFold}{}\qopen{-12}{-12}\end{scope}
 \begin{scope}[shift={(-72,120)}]\qlegs\qbody{qtFold}{}\qopen{-12}{12}\qopen{-12}{-12}\end{scope}
 \draw[{Stealth[length=3pt]}-{Stealth[length=3pt]},line width=.4pt] (46,46)--(-50,142);
 \node at (6,102) {$k$};}
\newcommand{\qdustarlm}{\qpic{\begin{scope}[scale=.62,transform shape]
 \qlegs\qbody{qtFold}{}\qopen{-12}{-12}
 \begin{scope}[shift={(24,24)}]\qlegs\qbody{qtFold}{}\end{scope}
 \begin{scope}[shift={(-24,24)}]\qlegs\qbody{qtFold}{}\qopen{-12}{12}\qopen{-12}{-12}\end{scope}
 \begin{scope}[shift={(0,48)}]\qlegs\qbody{qtFold}{}\end{scope}
 \qdustairm\end{scope}}}
\newcommand{\qdustarrm}{\qpic{\begin{scope}[scale=.62,transform shape]
 \qlegs\qbody{qtFold}{}\qopen{-12}{12}\qopen{-12}{-12}
 \begin{scope}[shift={(24,24)}]\qlegs\qbody{qtFold}{}\end{scope}
 \begin{scope}[shift={(0,48)}]\qlegs\qbody{qtFold}{}\qopen{-12}{-12}\end{scope}
 \qdustairm\end{scope}}}

This Supplemental Material is organized as follows.
\begin{itemize}
 \item \autoref{sec:notation} establishes the notation and definitions used throughout the SM.
 \item \autoref{sec:anchor}--\autoref{sec:strict} prove the classification of two-qutrit dual-unitary gates:
 \begin{itemize}
 \item In \autoref{sec:anchor}, we derive the general form of the anchored matrix $V$, along with a set of identities relating its blocks.
 \item We treat the case $A=B=0$, which includes all perfect gates, in \autoref{sec:zero}. Letting $s$ denote the largest singular value of $A\oplus B$, the cases $s=1$ and $s<1$ are treated in \autoref{sec:embedded} and \autoref{sec:strict}, respectively.
 \end{itemize}
 \item \autoref{sec:dimension}--\autoref{sec:transport} discuss several consequences of the DU classification:
 \begin{itemize}
 \item \autoref{sec:dimension} performs the dimension counting for smooth families of DU gates.
 \item \autoref{sec:example} elaborates on~\autoref{fig:closure}d of the main text, situating several explicit families from prior work, along with gates that are new to this work, within the classification.
 \item \autoref{sec:transport} proves that $e_p>5/6$ guarantees mixing.
 \end{itemize}
 \item The \DU{k} hierarchy is (re-)introduced in \autoref{sec:hierarchy}, and its classification for qubits and qutrits is derived in~\autoref{sec:controlled} and~\autoref{sec:spectators}.
 \item The remaining two sections use the established hierarchy to obtain bounds on the butterfly velocity (\autoref{sec:vB}) and prove no-go results on full dual unitarity for $q=2$ and $q=3$ (\autoref{sec:fdu}).
\end{itemize}
Letters such as $C$, $H$, $K$, $L$, $X$, $Y$, and $Z$ denote different objects in different sections and are defined where they are used.

\section{Notation and conditions}\label{sec:notation}
A two-qudit gate has matrix elements $U^{o_1o_2}_{i_1i_2}=\bra{o_1o_2}U\ket{i_1i_2}$, with outputs $o_1,o_2$ and inputs $i_1,i_2$. We follow the conventions of Ref.~\cite{aravinda} in defining the two realignments (spacetime dual gates) and the two partial transposes
\begin{equation}
 (U^{R_1})^{i_2o_2}_{i_1o_1}=U^{o_1o_2}_{i_1i_2},\qquad
 (U^{R_2})^{o_1i_1}_{o_2i_2}=U^{o_1o_2}_{i_1i_2},\qquad
 (U^{\Gamma_1})^{i_1o_2}_{o_1i_2}=U^{o_1o_2}_{i_1i_2},\qquad
 (U^{\Gamma_2})^{o_1i_2}_{i_1o_2}=U^{o_1o_2}_{i_1i_2},
 \label{srearrange}
\end{equation}
shown in \autoref{fig:reshuffle}. Introducing the SWAP gate $S\ket{i_1 i_2} = \ket{i_2 i_1}$, we find
\begin{equation}
    U^{R_2} = S (U^{R_1})^T S, \quad U^{\Gamma_2} = (U^{\Gamma_1})^T,
\end{equation}
which implies that $U^{R_2}$ is unitary if and only if $U^{R_1}$ is unitary, and $U^{\Gamma_2}$ is unitary if and only if $U^{\Gamma_1}$ is unitary. For the classification of dual-unitary gates, it therefore suffices to consider $U^{R_1}$ and $U^{\Gamma_1}$; as in the main text, we will henceforth drop subscripts. For the \DU{k} hierarchy, however, the two choices of realignment will manifest as two separate conditions on the gate.

A unitary gate $U$ is said to be dual-unitary when $U^R$ is unitary~\cite{bertini2019}, T-dual unitary when $U^\Gamma$ is unitary~\cite{aravinda}, and perfect (2-unitary) when it is both~\cite{goyeneche2015}. Local rotations preserve these conditions, because
\begin{equation}
 \begin{aligned}
 [(u_1\otimes u_2)U(v_1\otimes v_2)]^R&=(v_2^T\otimes u_2)\,U^R\,(v_1\otimes u_1^T),\\
 [(u_1\otimes u_2)U(v_1\otimes v_2)]^\Gamma&=(v_1^T\otimes u_2)\,U^\Gamma\,(u_1^T\otimes v_2).
 \end{aligned}
 \label{srotations}
\end{equation}
Thus, in our classification of DU gates we need only classify the two-qudit ``core'' $G$ (\autoref{lu} of the main text). We write $V = GS$, so that $V^\Gamma = G^R S$ and $G$ is dual-unitary if and only if $V$ is T-dual.

\begin{figure}[b]
\centering
\definecolor{r00}{HTML}{EBA6A6}\definecolor{r01}{HTML}{F4C892}\definecolor{r02}{HTML}{F1E29B}
\definecolor{r10}{HTML}{BCE0A8}\definecolor{r11}{HTML}{9ED8CF}\definecolor{r12}{HTML}{A9C8EA}
\definecolor{r20}{HTML}{C7B5E3}\definecolor{r21}{HTML}{E7B6D5}\definecolor{r22}{HTML}{D2D2D2}
\begin{tikzpicture}[x=0.2cm,y=0.2cm]
\newcommand{\grid}[1]{%
 \draw[black!25,line width=.2pt] (#1,-9) grid ++(9,9);
 \draw[black!70,line width=.6pt] (#1,0) rectangle ++(9,-9);
 \foreach \t in {3,6}{\draw[black!70,line width=.5pt] ({#1+\t},0)--({#1+\t},-9) (#1,-\t)--({#1+9},-\t);}}
\foreach \i in {0,1,2}{\foreach \k in {0,1,2}{
 \fill[r\i\k] ({3*\k},{-3*\i}) rectangle ++(3,-3);
 \fill ({3*\k+1.5},{-3*\i-.5}) circle (.17);}}
\grid{0}
\node at (4.5,-10.5) {$U$};
\foreach \i in {0,1,2}{\foreach \k in {0,1,2}{
 \fill[r\i\k] ({12+3*\k+\i},0) rectangle ++(1,-9);
 \fill ({12+3*\k+\i+.5},-3.5) circle (.17);}}
\grid{12}
\node at (16.5,-10.5) {$U^{R_1}$};
\foreach \i in {0,1,2}{\foreach \k in {0,1,2}{
 \fill[r\i\k] (24,{-(3*\i+\k)}) rectangle ++(9,-1);
 \fill (25.5,{-(3*\i+\k)-.5}) circle (.17);}}
\grid{24}
\node at (28.5,-10.5) {$U^{R_2}$};
\foreach \i in {0,1,2}{\foreach \k in {0,1,2}{
 \fill[r\i\k] ({36+3*\i},{-3*\k}) rectangle ++(3,-3);
 \fill ({36+3*\i+1.5},{-3*\k-.5}) circle (.17);}}
\grid{36}
\node at (40.5,-10.5) {$U^{\Gamma_1}$};
\foreach \i in {0,1,2}{\foreach \k in {0,1,2}{
 \fill[r\i\k] ({48+3*\k},{-3*\i}) rectangle ++(3,-3);
 \fill ({48+3*\k+.5},{-3*\i-1.5}) circle (.17);}}
\grid{48}
\node at (52.5,-10.5) {$U^{\Gamma_2}$};
\end{tikzpicture}
\caption{The rearrangements defined in~\autoref{srearrange}. Colors mark the $3\times3$ blocks of fixed $o_1,i_1$, and the dot marks the entry $(o_2,i_2)=(0,1)$ of each block. Rows and columns are ordered $\ket{00},\ket{01},\dots,\ket{22}$.}
\label{fig:reshuffle}
\end{figure}

\subsection{Diagrammatic notation}
To lighten the burden of the linear-algebra-heavy calculations that follow, it will be useful to adopt the standard diagrammatic notation (see, e.g., Ref.~\cite{review}). 

We begin defining a unitary gate and its adjoint:

\begin{equation}
    U^{o_1o_2}_{i_1i_2}=\qcomponent{qtGate}{U}{o_1}{o_2}{i_1}{i_2},\qquad U^\dag=\qcomponent{qtAdj}{U^\dag}{}{}{}{}.
\end{equation}
The mark in the top right corner will remind the reader of the gate's orientation. Folding $U^\dag$ behind $U$ yields the folded gate $W=U\otimes U^*$, shown in green below: 
\begin{equation}
    W=\qfoldedW{}=\qunfold
\label{sfolded-gate}.
\end{equation}
Folded gates act on vectorized operators, $\Ket{0}=\sum_{ij}O_{ij}\ket{i,j}$~\cite{review}. The most common of these, the identity operator, receives its own special symbol: $\ket{\circ}=\Ket{\mathbbm{1}}/\sqrt q$. In this notation, unitarity of $U$ and $U^R$ become, respectively,

\begin{align}
\qstack{qtGate}{}{qtAdj}{}=\qvlines\, ,\qquad \qstack{qtAdj}{}{qtGate}{}=\qvlines 
\qquad &\Longleftrightarrow \qquad \qfolded{\qopen{-12}{-12}\qopen{12}{-12}}=\qpic{\draw (-7,-8)--(-7,8) (7,-8)--(7,8);\qopen{-7}{-8}\qopen{7}{-8}}\, ,\quad
\qfolded{\qopen{-12}{12}\qopen{12}{12}}=\qpic{\draw (-7,-8)--(-7,8) (7,-8)--(7,8);\qopen{-7}{8}\qopen{7}{8}} \qquad [U \in \mathrm{U}(q^2)],
\label{sfolded-unitarity} \\
    \qside{qtGate}{}{qtAdj}{}=\qhlines,\qquad \qsidel{qtAdj}{}{qtGate}{}=\qhlines \qquad
&\Longleftrightarrow \qquad \qfolded{\qopen{12}{12}\qopen{12}{-12}}=\qpic{\draw (-8,7)--(8,7) (-8,-7)--(8,-7);\qopen{8}{7}\qopen{8}{-7}},\quad
\qfolded{\qopen{-12}{12}\qopen{-12}{-12}}=\qpic{\draw (-8,7)--(8,7) (-8,-7)--(8,-7);\qopen{-8}{7}\qopen{-8}{-7}} \qquad [U^R \in \mathrm{U}(q^2)].
\label{sfolded-duality}
\end{align}
The convenience of the folded notation is especially apparent for T-duality:
\begin{equation} U^\Gamma U^{\Gamma\dagger}=U^{\Gamma\dagger}U^\Gamma=\mathbbm{1}
\qquad \Longleftrightarrow \qquad \qfolded{\qopen{-12}{-12}\qopen{12}{12}}=\qpic{\draw (-7,-8)--(-7,8) (7,-8)--(7,8);\qopen{-7}{-8}\qopen{7}{8}},\quad
\qfolded{\qopen{-12}{12}\qopen{12}{-12}}=\qpic{\draw (-7,-8)--(-7,8) (7,-8)--(7,8);\qopen{-7}{8}\qopen{7}{-8}}
\label{sfolded-tduality}
\end{equation}

Beginning in \autoref{sec:hierarchy} of this Supplement, we will be using a generalization of~\autoref{sfolded-duality}, the \DU{k} hierarchy. Let $\mathcal T_k(U) = U_{k,k+1}^R U_{k-1,k}^{R}\cdots U_{1,2}^R$, with $\mathcal{T}_0 = \mathbbm{1}_q$. Then, as introduced in the main text, a unitary gate $U$ is said to be \DU{k} if it satisfies~\cite{yu2024}
\begin{subequations}\label{eq:duk}
\begin{align}
\mathcal T_k(U)^\dagger\mathcal T_k(U)
&=\mathcal T_{k-1}(U)^\dagger\mathcal T_{k-1}(U)
  \otimes\mathbbm{1}
\quad\Longleftrightarrow\quad
\qstairgen{k}=\qstairidgen{k-1},
\label{sfolded-duk}\\[10pt]
\mathcal T_k(U^T)\bigl[\mathcal T_k(U^T)\bigr]^\dagger
&=\mathbbm{1}\otimes
  \mathcal T_{k-1}(U^T)
  \bigl[\mathcal T_{k-1}(U^T)\bigr]^\dagger
\quad\Longleftrightarrow\quad
\qstairgenm{k}=\qstairidgenm{k-1}.\label{sfolded-dukm}
\end{align}
\end{subequations}
For $k>1$, these are two separate conditions. \autoref{sfolded-duk} is equivalent to $\mathcal T_k(U) \mathcal{T}_k(U)^\dag = \mathbbm{1} \otimes \mathcal{T}_{k-1}(U) \mathcal{T}_{k-1}(U)^\dag$, and \autoref{sfolded-dukm} is equivalent to $[\mathcal{T}_k(U^T)]^\dag \mathcal{T}_k(U^T) = [\mathcal{T}_{k-1}(U^T)]^\dag \mathcal{T}_{k-1}(U^T) \otimes \mathbbm{1}$.
\subsection{Additional notation}

Before proceeding to the main technical results, we introduce a few more pieces of notation.

First, we recall the operator Schmidt decomposition: a gate of operator Schmidt rank $\mathcal R$ decomposes as~\cite{aravinda}
\begin{equation}
 U=\sum_{n=1}^{\mathcal R}s_n\,A_n\otimes B_n,\qquad \tr(A_m^\dagger A_n)=\tr(B_m^\dagger B_n)=\delta_{mn},\qquad s_n>0.
 \label{sschmidt}
\end{equation}
By unitarity of $U$,
\begin{equation}
 \sum_n s_n^2 A_n^\dagger A_n
 =\sum_n s_n^2 A_nA_n^\dagger=
 \sum_n s_n^2 B_n^\dagger B_n
 =\sum_n s_n^2 B_nB_n^\dagger=q\mathbbm{1}.
 \label{eq:spect-balance}
\end{equation}
From the definition of the reshuffled gate, we can identify the operator Schmidt coefficients $s_n$ as the nonzero singular values of $U^R$, so that $\mathcal{R} = \rank U^R$. We use this decomposition in two ways. For \textit{any} DU gate, regardless of its mixing or entangling power, unitarity of $U^R$ implies that $\mathcal{R} = q^2$ and the Schmidt spectrum is flat; the operator Schmidt spectrum of $V = G S$, however, determines the entangling power of $G$~\cite{zanardi,aravinda} and plays an important role in our classification. For generalized dual unitary gates, the operator Schmidt decomposition of $U$ itself will organize our classification (\autoref{tab:levels}).

In discussing specific examples, we use the generalized Pauli matrices $\mathsf X\ket j=\ket{j+1}$ and $\mathsf Z\ket j=\omega_q^j\ket j$, with $j$ modulo the local dimension $q$ and $\omega_q=e^{2\pi i/q}$. When the subscript is omitted, $q=3$ is implicit.

\section{The anchor and the block identities}\label{sec:anchor}
We now explain our classification proof, which puts all two-qutrit DU gates into one of three sets. We use the fact that every two-qutrit unitary gate maps some product state to a product state~\cite{chen}, which we call an \textit{anchor} and define as $V\ket{00}=\ket{00}$. Since this implies $(V^\Gamma)^{00}_{00}=1$, unitarity of $V$ and $V^\Gamma$ sets all other entries in the row and column of $\ket{00}$ to zero, as depicted in \autoref{fig:proof}c of the main text. We use two tests -- first, whether $V^R$ is unitary, and second, whether the largest singular value of a block that contains an excited qutrit is 1 or $<1$ -- to bring every gate into three sets (sketched in~\autoref{fig:proof}): perfect gates, embedded controls, or a self-dual cores.

\begin{figure}[htbp]
\centering
\begin{tikzpicture}[x=0.6cm,y=0.6cm,font=\small]
\colorlet{cA}{blue!14}\colorlet{cF}{yellow!35}\colorlet{cFp}{orange!22}\colorlet{cZ}{green!20}
\newcommand{\blk}[6]{\fill[#5] (#3,-#1) rectangle (#4+1,-#2-1); \draw[black!60,line width=.4pt] (#3,-#1) rectangle (#4+1,-#2-1); \node at ({(#3+#4+1)/2},{-(#1+#2+1)/2}) {$#6$};}
\blk{0}{0}{0}{0}{black!6}{1}
\blk{1}{2}{1}{2}{cA}{A}
\blk{3}{4}{3}{4}{cA}{B}
\blk{1}{2}{5}{6}{cF}{P_1}
\blk{1}{2}{7}{8}{cF}{P_2}
\blk{3}{3}{5}{6}{cF}{q_{11}^\dagger}
\blk{3}{3}{7}{8}{cF}{q_{12}^\dagger}
\blk{4}{4}{5}{6}{cF}{q_{21}^\dagger}
\blk{4}{4}{7}{8}{cF}{q_{22}^\dagger}
\blk{5}{6}{1}{2}{cFp}{P'_1}
\blk{7}{8}{1}{2}{cFp}{P'_2}
\blk{5}{6}{3}{3}{cFp}{q'_{11}}
\blk{5}{6}{4}{4}{cFp}{q'_{12}}
\blk{7}{8}{3}{3}{cFp}{q'_{21}}
\blk{7}{8}{4}{4}{cFp}{q'_{22}}
\blk{5}{6}{5}{6}{cZ}{Z_{11}}
\blk{5}{6}{7}{8}{cZ}{Z_{12}}
\blk{7}{8}{5}{6}{cZ}{Z_{21}}
\blk{7}{8}{7}{8}{cZ}{Z_{22}}
\draw[black!70,line width=.6pt] (0,0) rectangle (9,-9);
\foreach \r/\l in {0/00,1/01,2/02,3/10,4/20,5/11,6/12,7/21,8/22}{
 \node[anchor=east,font=\footnotesize] at (-.1,{-\r-.5}) {$\bra{\l}$};
 \node[font=\footnotesize] at ({\r+.5},.45) {$\ket{\l}$};}
\end{tikzpicture}
\caption{The blocks of the anchored $V$. White corresponds to zero. Each $q_{ab}^\dagger$ is a row and each $q'_{ab}$ a column of two entries.}
\label{fig:blocks}
\end{figure}
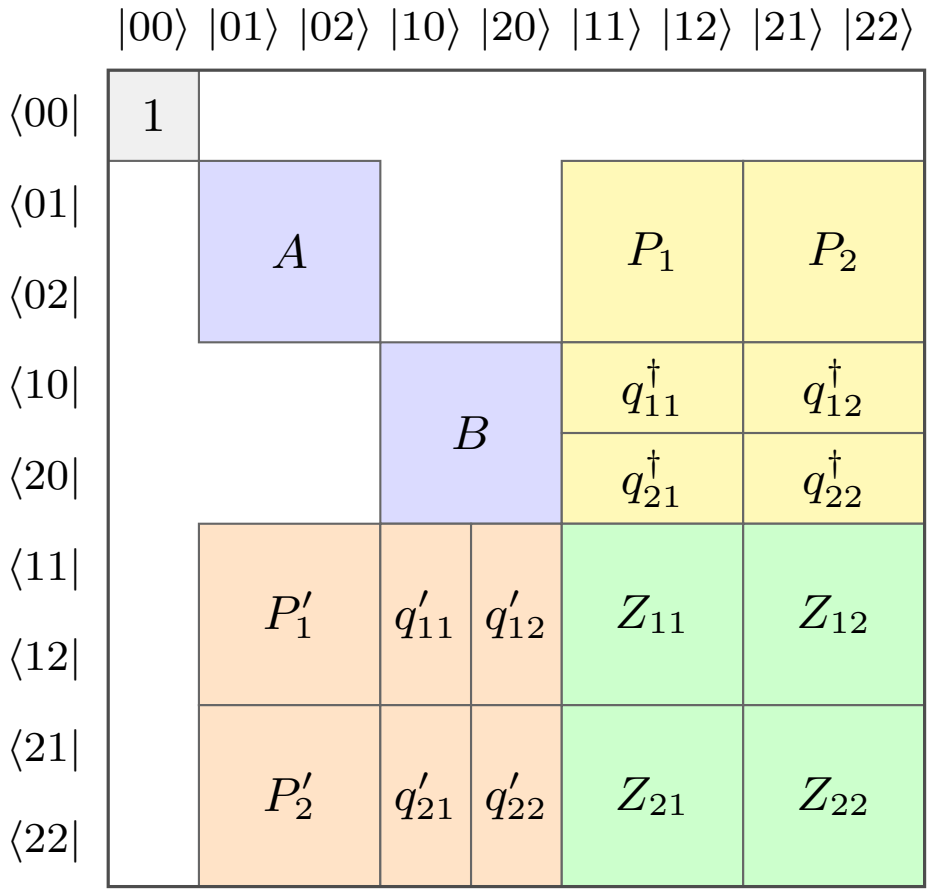

Here, we use the basis order $\ket{00}$; $\ket{01},\ket{02},\ket{10},\ket{20}$; $\ket{11},\ket{12},\ket{21},\ket{22}$ which corresponds to ~\autoref{block} in the main text. Then,
\begin{equation}
V=1\oplus\begin{pmatrix}A&0&P\\0&B&Q\\P'&Q'&Z\end{pmatrix}
 \label{sVblocks}
\end{equation}
with the blocks of~\autoref{fig:blocks}. Their entries are
\begin{equation}
 \begin{gathered}
 A_{jk}=\bra{0j}V\ket{0k},\quad B_{ab}=\bra{a0}V\ket{b0},\\
 (P_b)_{jk}=\bra{0j}V\ket{bk},\quad (P'_a)_{jk}=\bra{aj}V\ket{0k},\quad (Z_{ab})_{jk}=\bra{aj}V\ket{bk},\\
 q_{ab}^\dagger=\bigl(\bra{a0}V\ket{b1},\bra{a0}V\ket{b2}\bigr),\qquad
 q'_{ab}=\bigl(\bra{a1}V\ket{b0},\bra{a2}V\ket{b0}\bigr)^T,
 \end{gathered}
 \label{sentries}
\end{equation}
with $a,b,j,k\in\{1,2\}$.
In~\autoref{block} of the main text, we defined $D=A\oplus B$ and $F=(P,Q)$. Two blocks in $V$ are zero because $\bra{0j}V\ket{a0}=(V^\Gamma)^{aj}_{00}$ and $\bra{a0}V\ket{0j}=(V^\Gamma)^{00}_{aj}$ lie in the first row and column of $V^\Gamma$, corresponding to  $\ket{00}$. Site exchange, $V\mapsto SVS$, exchanges $A$ and $B$ and maps $P_b$ and $P'_a$ to
\begin{equation}
 (Q_k)_{ab}=\bra{a0}V\ket{bk},\qquad (Q'_j)_{ab}=\bra{aj}V\ket{b0}.
 \label{sQslices}
\end{equation}
These matrix elements correspond to the entries of the $q_{ab}$ and $q'_{ab}$: $(q_{ab})_k=\overline{(Q_k)_{ab}}$ and $(q'_{ab})_j=(Q'_j)_{ab}$.

Unitarity of $V$ makes its block rows and block columns orthonormal, which gives the following identities:
\begin{equation}
 \begin{gathered}
 AA^\dagger+PP^\dagger=A^\dagger A+P'^\dagger P'=\mathbbm{1},\qquad AP'^\dagger+PZ^\dagger=A^\dagger P+P'^\dagger Z=0,\\
 BB^\dagger+QQ^\dagger=B^\dagger B+Q'^\dagger Q'=\mathbbm{1},\qquad BQ'^\dagger+QZ^\dagger=B^\dagger Q+Q'^\dagger Z=0,\\
 PQ^\dagger=P'^\dagger Q'=0 .
 \end{gathered}
 \label{sblockid}
\end{equation}
The partial transposes $V^{\Gamma_2}$ and $V^{\Gamma_1}=(V^{\Gamma_2})^T$ are unitary and obey the anchor condition as well. Both $V^{\Gamma_1}$ and $V^{\Gamma_2}$ obey \autoref{sblockid} with the blocks
\begin{equation}
 \begin{aligned}
 \Gamma_2&:\ (A,B,P_b,P'_a,Q_k,Q'_k,Z_{ab})\mapsto(A^T,B,P_b^T,P_a'^T,Q'_k,Q_k,Z_{ab}^T),\\
 \Gamma_1&:\ (A,B,P_b,P'_a,Q_k,Q'_k,Z_{ab})\mapsto(A,B^T,P'_b,P_a,Q_k^T,Q_k'^T,Z_{ba}),
 \end{aligned}
 \label{ssubst}
\end{equation}
since $\Gamma_2$ and $\Gamma_1$ exchange the output and input states of site two and of site one, respectively. With all sums over $\{1,2\}$, \autoref{sblockid} for $V$ and $V^{\Gamma_2}$ gives
\begin{equation}
 \sum_bP_bP_b^\dagger=\sum_aP'_aP_a'^\dagger=\mathbbm{1}-AA^\dagger,\qquad
 \sum_bP_b^\dagger P_b=\sum_aP_a'^\dagger P'_a=\mathbbm{1}-A^\dagger A.
 \label{sgrams}
\end{equation}
This means that the singular values of $A$, and likewise of $B$, are at most one, and
\begin{equation}
 \sum_bP_bq_{ab}=\sum_bq_{ab}'^\dagger P_b=0,\qquad
 \sum_aP'_aq_{ab}=\sum_aq_{ab}'^\dagger P'_a=0,
 \label{svec}
\end{equation}
\begin{equation}
 \sum_bP_bZ_{ab}^\dagger=-AP_a'^\dagger,\qquad
 \sum_bZ_{ab}^\dagger P_b=-P_a'^\dagger A,\qquad
 \sum_aP'_aZ_{ab}^\dagger=-AP_b^\dagger,\qquad
 \sum_aZ_{ab}^\dagger P'_a=-P_b^\dagger A.
 \label{sbulk}
\end{equation}
Since $\|V\|_F^2=9$, \autoref{sblockid} gives the identity
\begin{equation}
 \sum_{ab}\|Z_{ab}\|_F^2=\|A\|_F^2+\|B\|_F^2.
 \label{snorm}
\end{equation}
Site exchange gives \autoref{sgrams}--\eqref{sbulk} with $B,Q_k,Q'_j$ instead of $A,P_b,P'_a$.

We now use these identities to classify all gates. In \autoref{sec:zero}, we show that a perfect gate has $A=B=0$, and that a gate with $A=B=0$ is locally equivalent to $P_9$ or is a self-dual core. For the other gates, the largest singular value $s$ of $A\oplus B$ decides to which set they belong. For $s=1$, we have an embedded control gate (Sec.~\ref{sec:embedded}), and $s<1$ gives a self-dual core (Sec.~\ref{sec:strict}).

\section{The case \texorpdfstring{$A=B=0$}{A=B=0}}\label{sec:zero}

In this section, we prove the following proposition:
\begin{proposition}[The case $A=B=0$]\label{prop:zero} A perfect gate has $A=B=0$. A gate with $A=B=0$ is locally equivalent to $P_9$ or is a self-dual core with $\rank G^\Gamma=5$.
\end{proposition}

\begin{proof} Since $(G^\Gamma)^{i_1o_2}_{o_1i_2}=V^{o_1o_2}_{i_2i_1}$, the row of $\ket{00}$ in $G^\Gamma$ ($i_1=o_2=0$) has the entries $\bra{o_10}V\ket{i_20}$, which are $1$, the entries of $B$, and zeros, and the column of $\ket{00}$ ($o_1=i_2=0$) has the entries $\bra{0o_2}V\ket{0i_1}$, which are $1$, the entries of $A$, and zeros. If $G^\Gamma$ is unitary, this row and column have norm one, so $1+\|B\|_F^2=1+\|A\|_F^2=1$ and thus $A=B=0$.

Let $A=B=0$, so $Z=0$ by \autoref{snorm}. The column $V\ket{bk}$ then consists of the $k$th column of $P_b$ and the $b$th column of $Q_k$. Since $V$ is unitary, the columns $V\ket{bk}$ and $V\ket{ck}$ are orthonormal. Summed over $k$, this gives
\begin{equation}
 \tr(P_b^\dagger P_c)+\sum_k(Q_k^\dagger Q_k)_{bc}=2\delta_{bc}.
 \label{szero:cols}
\end{equation}
Likewise, $\bra{ak}V^{\Gamma_2}\ket{b0}=\bra{a0}V\ket{bk}=(Q_k)_{ab}$, so the column $V^{\Gamma_2}\ket{b0}$ consists of the $b$th columns of $Q_1$ and $Q_2$. Since $V^{\Gamma_2}$ is unitary, the columns $V^{\Gamma_2}\ket{b0}$ and $V^{\Gamma_2}\ket{c0}$ are orthonormal, which gives
\begin{equation}
 \sum_kQ_k^\dagger Q_k=\mathbbm{1}.
 \label{szero:Qnorm}
\end{equation}
By \autoref{szero:cols} and~\eqref{szero:Qnorm}, the blocks $P_1,P_2$ of \autoref{sentries} are orthonormal $2\times2$ matrices with $\sum_bP_bP_b^\dagger=\sum_bP_b^\dagger P_b=\mathbbm{1}$ by \autoref{sgrams}.

Rotations of site two and of the input of site one (which keep the anchor and $A=B=0$) bring $P_1,P_2$ to $P_b=\ket b\bra b$. In the singular basis of $P_1$, $P_2^\dagger P_2=P_2P_2^\dagger=\mathbbm{1}-P_1^\dagger P_1$ is diagonal, so $P_2$ is diagonal too (after a further rotation of site two if $P_1\propto\mathbbm{1}$), and two orthonormal diagonal matrices are a unitary combination of $\ket1\bra1$ and $\ket2\bra2$. With $P_b=\ket b\bra b$, the identity $\sum_bP_bq_{ab}=0$ of \autoref{svec} becomes $\sum_b(q_{ab})_b\ket b=0$, so $(q_{ab})_b=\overline{(Q_b)_{ab}}=0$, meaning that the $b$th column of $Q_b$ vanishes. For $V^{\Gamma_2}$, the same identity becomes $\sum_bP_b^T\,\overline{q'_{ab}}=0$ by \autoref{ssubst}, so $(q'_{ab})_b=(Q'_b)_{ab}=0$, i.e., the $b$th column of $Q'_b$ vanishes as well. Hence
\begin{equation}
 Q_1=(0\ u_1),\qquad Q_2=(u_2\ 0),\qquad Q'_1=(0\ v_1),\qquad Q'_2=(v_2\ 0),
 \label{szero:Q}
\end{equation}
where the columns $u_1,u_2$ are orthonormal since $QQ^\dagger=\mathbbm{1}$, and similar for $v_1,v_2$. 
By \autoref{szero:Q}, the two columns of $Q'$, with entries $\bra{aj}V\ket{b0}=(Q'_j)_{ab}$, are $v_2\otimes e_2$ and $v_1\otimes e_1$ in $\C^2\otimes\C^2$. The two columns of $P'$, with entries $\bra{aj}V\ket{0k}=(P'_a)_{jk}$, are orthonormal ($P'^\dagger P'=\mathbbm{1}$, see \autoref{sblockid}) and orthogonal to the columns of $Q'$ ($P'^\dagger Q'=0$), so they form an orthonormal basis of the span of $v_2\otimes e_1$ and $v_1\otimes e_2$. Hence:
\begin{equation}
 P'_a=\begin{pmatrix}(v_2)_a&0\\0&(v_1)_a\end{pmatrix}w,\qquad w\in\U(2).
 \label{sPprime}
\end{equation}

Both $u_1,u_2$ and $v_1,v_2$ are orthonormal bases of the space spanned by the output states $\ket1,\ket2$ of site one. So far, nothing relates the two bases or constrains $w$. We now show that the unitarity of $V^{\Gamma_2}$ does both.
By \autoref{ssubst}, $V^{\Gamma_2}$ has $P_a'^T$ instead of $P'_a$ and $Q_k$ instead of $Q'_k$. 
By \autoref{sPprime} and~\eqref{szero:Q}, the columns of the block $P'$ of $V^{\Gamma_2}$ are therefore $v_2\otimes w^Te_1$ and $v_1\otimes w^Te_2$, and those of the block $Q'$ of $V^{\Gamma_2}$ are $u_2\otimes e_2$ and $u_1\otimes e_1$.

As before, the columns of $P'$ are orthonormal and orthogonal to those of $Q'$, so they lie in the span of $u_1\otimes e_2$ and $u_2\otimes e_1$. Each column of the block $P'$ of $V^{\Gamma_2}$ is thus a product vector that must lie in the span of $u_1\otimes e_2$ and $u_2\otimes e_1$. Since $\alpha\,u_1\otimes e_2+\beta\,u_2\otimes e_1$ is a product vector only if $\alpha=0$ or $\beta=0$, each column is along $u_1\otimes e_2$ or $u_2\otimes e_1$, and the two orthogonal columns cannot be along the same one. Comparing the factors of the first column, $v_2\otimes w^Te_1$, with those of $u_1\otimes e_2$ and $u_2\otimes e_1$ then leaves two cases.

\begin{enumerate}
\item \textbf{$v_1\parallel u_1$ and $v_2\parallel u_2$.} Then the columns $v_2\otimes w^Te_1$ and $v_1\otimes w^Te_2$ are along $u_2\otimes e_1$ and $u_1\otimes e_2$, respectively, so $w^Te_1\parallel e_1$ and $w^Te_2\parallel e_2$, i.e., $w$ is diagonal. \autoref{sPprime} and~\eqref{szero:Q} then give
\begin{equation}
 P'_a=w_{11}(v_2)_a\,P_1+w_{22}(v_1)_a\,P_2,\qquad Q'_j=\langle u_j|v_j\rangle\,Q_j.
\end{equation}
So the $P'_a$ are a unitary recombination of the $P_b$, and each $Q'_j$ is a phase times $Q_j$. By Sec.~\ref{sec:strict}, the gate is then a self-dual core, and its block form with $A=B=Z=0$ gives $\rank G^\Gamma=1+2+2=5$.

\item \textbf{$v_1\parallel u_2$ and $v_2\parallel u_1$.} Then the columns $v_2\otimes w^Te_1$ and $v_1\otimes w^Te_2$ are along $u_1\otimes e_2$ and $u_2\otimes e_1$, respectively, so $w^Te_1\parallel e_2$ and $w^Te_2\parallel e_1$, i.e., $w$ is antidiagonal.

We now show that this gate is $P_9$. A local unitary on the output of site one lets us take $u_1=e_1$ and $u_2=e_2$, so that $v_1\parallel e_2$ and $v_2\parallel e_1$. With this choice, \autoref{szero:Q} and~\eqref{sPprime} leave every block of $V$ with at most one nonzero entry in each row and column. Hence $V$ is a permutation matrix up to phases, and the blocks give $V\ket{k,l}\propto\ket{k-l,-k-l}$; for example, $P_1=\ket1\bra1$ gives $V\ket{11}\propto\ket{01}$. Because $G=VS$ first swaps the two inputs, $G\ket{k,l}\propto\ket{-k+l,-k-l}$. Relabeling the input of site one as $k\mapsto-k$ turns this into $G\ket{k,l}\propto\ket{k+l,k+2l}$. This is exactly $P_9$ of \autoref{perfectcore} of the main text, except that each basis state may pick up its own phase.

These phases can be removed with diagonal local unitaries. Such unitaries multiply $G\ket{k,l}$ by $e^{i[\alpha(k)+\beta(l)+\gamma(k+l)+\delta(k+2l)]}$, where $\alpha,\beta,\gamma,\delta$ can be chosen freely, and any function of $(k,l)\in\mathbb Z_3^2$ can be written as such a sum.
\end{enumerate}
In summary, a gate with $A=B=0$ is either a self-dual core with $\rank G^\Gamma=5$ (Case 1) or locally equivalent to $P_9$ (Case 2). A perfect gate has $A=B=0$, as shown at the start of the proof, and since its $G^\Gamma$ is unitary, $\rank G^\Gamma=9$. It therefore falls into Case 2 and is locally equivalent to $P_9$, in agreement with Ref.~\cite{rather2023}.
\end{proof}

\section{The case $s=1$: embedded controls}\label{sec:embedded}

This section fills in the technical details of the ``embedded controls'' class sketched in the main text. We prove the following:

\begin{proposition}[Embedded control gates]\label{prop:embedded} If the largest singular value $s$ of $A\oplus B$ (as defined in~\autoref{sVblocks}) is 1, the gate has the uncoupled or coupled form of \autoref{control} and~\autoref{mixing} of the main text, with $\rank G^\Gamma\le5$.
\end{proposition}

\begin{proof} We assume that $A$ has the singular value one; if instead $B$ does, we exchange the two sites. Since $A$ acts only on site two, local rotations of site two can diagonalize it by its singular value decomposition, giving $A=\diag(1,a)$ with $0\le a\le1$. Then $V\ket{01}=\ket{01}$, since this column of $V$ already has unit norm from $A_{11}=1$. With this $A$, \autoref{sgrams} gives $\sum_bP_bP_b^\dagger=\sum_bP_b^\dagger P_b=\diag(0,1-a^2)$, so the only nonzero entry of each $P_b$ is $(P_b)_{22}=p_b$, with $\sum_b|p_b|^2=1-a^2$. Likewise, the only nonzero entry of each $P'_a$ is $(P'_a)_{22}=p'_a$. 

The entries $p_b=\bra{02}V\ket{b2}$ form a vector $(p_1,p_2)$ with one entry for each input state $\ket b$ of site one. Likewise, the entries $p'_a=\bra{a2}V\ket{02}$ form a vector $(p'_1,p'_2)$ with one entry for each output state $\ket a$ of site one. Both vectors have length $\sqrt{1-a^2}$. A rotation of the states $\ket1,\ket2$ of site one at the input rotates the first vector, so it can turn it into $(0,\sqrt{1-a^2})$. A second rotation (at the output) turns the second vector into $(0,\sqrt{1-a^2})$. We can choose the two rotations independently, since local rotations at the input and at the output both keep $V$ T-dual. None of these rotation acts on $\ket0$ of site one, so they do not change $A$ or the fixed state $\ket{01}$. Each rotation also leaves the other vector unchanged, since $p_b$ has site one in $\ket0$ at the output and $p'_a$ has it in $\ket0$ at the input. After these rotations,
\begin{equation}
 V\ket{01}=\ket{01},\qquad \bra{02}V\ket{22}=\bra{22}V\ket{02}=\sqrt{1-a^2}.
 \label{sembedded:fixed}
\end{equation}
These two entries are the off-diagonal entries of the block $H_a$ below. They are equal because we have chosen the two rotations this way, and thus $H_a$ is symmetric.

We now show that, apart from a single $2\times2$ block, $V$ does not couple the three states with site one in $\ket0$ to the six states with site one in $\ket1$ or $\ket2$. Following the main text, we discuss the two cases of $a=1$ and $a<1$.

If $a=1$, then $A=\mathbbm{1}$ and $p=p'=0$, so $V$ fixes $\ket{00}$, $\ket{01}$, and $\ket{02}$. Ordering the basis by the state of site one,
\begin{equation}
 V=\begin{pmatrix}\mathbbm{1}_3&0\\0&C\end{pmatrix},
 \label{sembedded:split}
\end{equation}
where $C$ is a unitary on the six states with site one in $\ket1$ or $\ket2$.

If $a<1$, the row and column of $\ket{02}$ already have unit norm from their entries $a$ and $\sqrt{1-a^2}$, so all other entries vanish. Orthogonality of the rows of $\ket{02}$ and $\ket{22}$ then gives $\bra{22}V\ket{22}=-a$, so the row and column of $\ket{22}$ have no other entries either. In the basis $\ket{00},\ket{01}$; $\ket{02},\ket{22}$; and the remaining five states,
\begin{equation}
 V=\begin{pmatrix}\mathbbm{1}_2&0&0\\0&H_a&0\\0&0&C'\end{pmatrix},\qquad H_a=\begin{pmatrix}a&\sqrt{1-a^2}\\\sqrt{1-a^2}&-a\end{pmatrix},
\end{equation}
with $H_a$ as in \autoref{mixing} of the main text and $C'$ unitary. $\Gamma$ transposes the block $H_a$, which is symmetric, so $V^\Gamma$ contains the same block. Replacing $H_a$ by $\mathbbm{1}_2$ therefore keeps $V$ and $V^\Gamma$ unitary. This gives \autoref{sembedded:split} with $C=C'\oplus1$, i.e., $C\ket{22}=\ket{22}$.


To reach the forms of \autoref{control} of the main text, it remains to determine $C$, which acts on the states $\ket1,\ket2$ of site one and all three states of site two. Since both $C$ and $C^\Gamma$ are unitary, Ref.~\cite{deschamps2016} shows that $C$ is controlled by site two: there are orthonormal bases $\{\ket{r_j}\}$ and $\{\ket{\ell_j}\}$ of site two such that $C(\ket\psi\otimes\ket{r_j})=W_j\ket\psi\otimes\ket{\ell_j}$ for every state $\ket\psi$ of site one, that is,
\begin{equation}
 C=\sum_{j=1}^3W_j\otimes\ket{\ell_j}\bra{r_j},\qquad W_j\in\U(2).
 \label{scontrol}
\end{equation}
If $\ket{\ell_j}=\ket{r_j}=\ket m$, the term $W_j\otimes\ket m\bra m$ is the block $W_m$ of \autoref{control} of the main text, acting on $\ket{1m},\ket{2m}$. What remains is to bring both bases to the computational basis by local rotations of site two. For $a=1$, we can use any rotation of site two. For $a<1$, we can only use rotations that leave the state $\ket2$ of site two unchanged, since any other rotation would mix $\ket{02}$ and $\ket{22}$, on which $V$ acts as $H_a$, with other states.

\begin{enumerate}
\item \textbf{Case 1: $a=1$.}  Rotations of site two at the output and input map the $\ket{\ell_j}$ and the $\ket{r_j}$ to the computational basis. This turns every term of \autoref{scontrol} into a block $W_m$, and $\mathbbm{1}_3$ into a unitary $Q_0\in\U(3)$. This is the uncoupled form.
\item \textbf{Case 2: $a<1$.} Here we also know that $C\ket{22}=\ket{22}$. Inserting \autoref{scontrol} and comparing the coefficients of each $\ket{\ell_j}$ gives
\begin{equation}
 \langle r_j|2\rangle\,W_j\ket2=\langle\ell_j|2\rangle\ket2.
 \label{sembedded:fix2}
\end{equation}
If $\ket{r_j}$ is not orthogonal to $\ket2$, this says that $\ket2$ is an eigenvector of $W_j$, so $W_j$ is diagonal. Absorbing a phase into $\ket{\ell_j}$, we can take $W_j=\diag(e^{i\alpha_j},1)$, and then $\langle\ell_j|2\rangle=\langle r_j|2\rangle$. If $\ket{r_j}$ is orthogonal to $\ket2$, \autoref{sembedded:fix2} gives $\langle\ell_j|2\rangle=0$, so again $\langle\ell_j|2\rangle=\langle r_j|2\rangle$. The unitary that maps each $\ket{r_j}$ to $\ket{\ell_j}$ therefore leaves $\ket2$ unchanged, so undoing it at the output of site two is allowed and gives $\ket{\ell_j}=\ket{r_j}$. This rotation turns $\mathbbm{1}_3$ into $K\oplus1$, with $K\in\U(2)$ acting on $\ket{00},\ket{01}$. 

A rotation of site two that fixes $\ket2$ can map an $\ket{r_j}$ to $\ket0$ or $\ket1$ only if this $\ket{r_j}$ is orthogonal to $\ket2$. For every other $\ket{r_j}$, $W_j$ is diagonal, so its term in \autoref{scontrol} can instead be read as controlled by site one. Which form of \autoref{control} of the main text we reach therefore depends on how many $\ket{r_j}$ are orthogonal to $\ket2$. Since the $\ket{r_j}$ form a basis, there are zero, one, or two: zero or two give the uncoupled form, and one gives the coupled form.

\begin{enumerate}
\item \textbf{No $\ket{r_j}$ is orthogonal to $\ket2$.} Then every $W_j=\diag(e^{i\alpha_j},1)$, so \autoref{scontrol} becomes
\begin{equation}
 C=\ket1\bra1\otimes M+\ket2\bra2\otimes\mathbbm{1}_3,\quad M=\sum_je^{i\alpha_j}\ket{r_j}\bra{r_j}\in\U(3).
\end{equation}
So $V$ applies $M$ to site two when site one is in $\ket1$, and never mixes $\ket1$ of site one with $\ket0$ or $\ket2$. On the states $\ket0,\ket2$ of site one, site two is the control: $V$ acts by $H_a$ when site two is in $\ket2$, and by $\diag(\kappa,1)$ when site two is in an eigenvector of $K$ with eigenvalue $\kappa$, since $K$ acts only when site one is in $\ket0$. We take the eigenvectors of $K$ and $\ket2$ as the basis of site two, which keeps $\ket2$ fixed, and exchange the labels $\ket0$ and $\ket1$ of site one. This gives the uncoupled form with $Q_0=M$, $W_0=\diag(\kappa_0,1)$, $W_1=\diag(\kappa_1,1)$, and $W_2=H_a$, where $\kappa_0,\kappa_1$ are the eigenvalues of $K$.

\item \textbf{One $\ket{r_j}$ is orthogonal to $\ket2$.} Since this $\ket{r_j}$ is orthogonal to $\ket2$, we can rotate it to $\ket0$ while keeping $\ket2$ fixed. Its term in \autoref{scontrol} is then the block $W_0$ on $\ket{10},\ket{20}$. The other two $\ket{r_j}$ are now orthogonal to $\ket0$, so they span $\ket1,\ket2$. They are not orthogonal to $\ket2$, so the corresponding $W_j$ are $\diag(e^{i\alpha_j},1)$. \autoref{scontrol} therefore becomes
\begin{equation}
 C=W_0\otimes\ket0\bra0+\ket1\bra1\otimes M_1+\ket2\bra2\otimes(\ket1\bra1+\ket2\bra2),\quad M_1=\sum_{\langle r_j|2\rangle\neq0}e^{i\alpha_j}\ket{r_j}\bra{r_j}\in\U(2).
\end{equation}
So $V$ acts on $\ket{00},\ket{01}$ by $K$ written in the new basis of site two, which is the block $\tilde Q_0$; on $\ket{02},\ket{22}$ by $H_a$; on $\ket{10},\ket{20}$ by $W_0$; on $\ket{11},\ket{12}$ by $M_1$; and it fixes $\ket{21}$. This is the coupled form $V=\tilde Q_0\oplus H_a\oplus W_0\oplus M_1\oplus1$.

\item \textbf{Two $\ket{r_j}$ are orthogonal to $\ket2$.} The third $\ket{r_j}$ is then $\ket2$ up to a phase. So when site two is in $\ket2$, $V$ keeps site two in $\ket2$ and acts on site one by $H_a$ on $\ket0,\ket2$ and by a phase on $\ket1$. When site two is in $\ket0$ or $\ket1$, $V$ acts by $K$ if site one is in $\ket0$, and otherwise by the other two terms of \autoref{scontrol}. These two terms form a two-qubit gate on the states $\ket1,\ket2$ of site one and $\ket0,\ket1$ of site two that is controlled by site two. Up to a local unitary, such a gate is diagonal in a product basis, so it is also controlled by site one. Exchanging the two sites and relabeling, so that $\ket2$ of site two becomes $\ket0$ of site one, therefore gives the uncoupled form.
\end{enumerate}
\end{enumerate}
It remains to show that $\rank G^\Gamma\le5$, as stated in Proposition~\ref{prop:embedded}. We write $V=\sum_{o_1,i_1}\ket{o_1}\bra{i_1}\otimes V_{o_1i_1}$, where each $V_{o_1i_1}$ is a $3\times3$ matrix acting on site two. By $(G^\Gamma)^{i_1o_2}_{o_1i_2}=V^{o_1o_2}_{i_2i_1}$, each column of $G^\Gamma$ is one of these matrices, written as a vector of nine numbers. Hence $\rank G^\Gamma$ is the number of linearly independent $V_{o_1i_1}$.

In the uncoupled form, the only block of \autoref{control} of the main text that acts on site two is $Q_0$; in the coupled form, these blocks are $\tilde Q_0$ and $M_1$. All other blocks act on site one while site two stays in a fixed state $\ket m$, so they only add multiples of $\ket m\bra m$ to the $V_{o_1i_1}$. In the uncoupled form, every $V_{o_1i_1}$ is therefore a combination of the four matrices $Q_0$, $\ket0\bra0$, $\ket1\bra1$, and $\ket2\bra2$, so $\rank G^\Gamma\le4$. In the coupled form, $Q_0$ is replaced by the two matrices $\tilde Q_0\oplus0$ and $0\oplus M_1$, so $\rank G^\Gamma\le5$.\end{proof}

\section{The case \texorpdfstring{$s<1$}{s<1}: symmetries and self-dual cores}\label{sec:strict}

In this section, we show that every gate with $s<1$ that is not perfect is a self-dual core. Two facts are used throughout. First, recall that $P_1,P_2$ and $P'_1,P'_2$ are the $2\times2$ blocks of $F$ and $F'$ [\autoref{eq:F} of the main text and \autoref{sVblocks}]. Since $s<1$, $\sum_bP_b^\dagger P_b=\mathbbm{1}-A^\dagger A$ and $\sum_bP_bP_b^\dagger=\mathbbm{1}-AA^\dagger$ are positive definite [\autoref{sgrams}]. So no nonzero $v$ satisfies $P_1v=P_2v=0$, as this would give $\sum_bP_b^\dagger P_bv=0$, and likewise no nonzero $w$ satisfies $w^\dagger P_1=w^\dagger P_2=0$. The same holds for $P'_1,P'_2$, and $QQ^\dagger=\mathbbm{1}-BB^\dagger$ and $Q'^\dagger Q'=\mathbbm{1}-B^\dagger B$ are positive definite as well. Second, every statement below also holds with $P_b$ and $P'_a$ exchanged [\autoref{ssubst}], and with $B,Q_k,Q'_j$ in place of $A,P_b,P'_a$ [\autoref{sQslices}].

\begin{lemma}\label{lem:plane} Each of the pairs $P_1,P_2$; $P'_1,P'_2$; $Q_1,Q_2$; and $Q'_1,Q'_2$ is linearly independent, and its span contains an invertible matrix.
\end{lemma}

\begin{proof} We show this for $P'_1,P'_2$; the other pairs follow by symmetry.

\textit{Independence.} Suppose that $P'_1$ and $P'_2$ are multiples of one matrix, $P'_a=\xi_a\hat P$. Then $\sum_aP'_aP_a'^\dagger=\|\xi\|^2\hat P\hat P^\dagger$ is positive definite, so $\hat P$ is invertible. \autoref{svec}, $\sum_aP'_aq_{ab}=0$, then gives $\sum_a\xi_aq_{ab}=0$ for $b=1,2$. This says that the two rows of $Q$ are linearly dependent, $\xi^\dagger Q=0$, which is impossible, since $QQ^\dagger=\mathbbm{1}-BB^\dagger$ is invertible.

\textit{Invertible matrix.} Suppose that every matrix in the span has rank at most one, and write $P'_a=x_ay_a^T$. Since $P'_1+P'_2$ also has rank at most one, $x_1\parallel x_2$ or $y_1\parallel y_2$, i.e., the two matrices have the same range or the same kernel. The first makes $\sum_aP'_aP_a'^\dagger$ singular, and the second makes $\sum_aP_a'^\dagger P'_a$ singular, which contradicts positivity.
\end{proof}

\begin{proposition}[Self dual cores from $s<1$]\label{prop:sym} If $s<1$ and $G$ is not perfect, local rotations of the outputs, which keep the anchor, give $V^{\Gamma_1}=V^{\Gamma_2}=V$. That is, $V$ is unchanged when the input and output of either site are exchanged. Equivalently, the core is self-dual, $G=G^R$, and $V=V^T$.
\end{proposition}

\begin{proof} By \autoref{ssubst}, $\Gamma_1$ swaps $P_b$ and $P'_a$, so we need $P'_a=P_a$. A rotation of the output of site one mixes the $P'_a$ but leaves the $P_b$ unchanged, so it is enough to show that $P'_a=\sum_b\Theta_{ab}P_b$ with a unitary $2\times2$ matrix $\Theta$. A unitary $\Theta$ would leave the sums of $PP^\dagger$ and of $P^\dagger P$ unchanged, and \autoref{sgrams} shows that the two pairs do have the same sums. This is necessary but not sufficient, so we prove the claim in two steps and then check that the remaining blocks agree.

\begin{enumerate}
\item \textbf{The $P'_a$ are combinations of the $P_b$.} We rotate site one so that $P_1$ and $P'_1$ are invertible (Lemma~\ref{lem:plane}) and set $M=P_1^{-1}P_2$ and $N=P_1'^{-1}P'_2$. From \autoref{svec}, $q_{21}=-Mq_{22}$, $q_{12}=-Nq_{22}$, and $q_{11}=MNq_{22}=NMq_{22}$. Hence $M$ and $N$ commute; otherwise $q_{22}$ would be a common eigenvector of both, and $Q_1$ would be proportional to $Q_2$. In the same way, $P_2P_1^{-1}$ and $P'_2P_1'^{-1}$ commute. The two pairs therefore span $P_1\mathcal D$ and $P'_1\mathcal D$, where $\mathcal D=\spn\{\mathbbm{1},M\}$, and these spaces are equal exactly when $C=P_1'^{-1}P_1$ lies in $\mathcal D$. 
Since $M$ is not a multiple of $\mathbbm{1}$ and $C\mathcal DC^{-1}=\mathcal D$, there are two other possibilities: if $M$ has distinct eigenvalues, $C$ is antidiagonal in its eigenbasis; otherwise, $C$ is upper triangular with unequal diagonal entries in a basis where $M$ is a Jordan block.
If $C$ is antidiagonal, \autoref{sbulk} and \autoref{snorm} give $A=B=Z=0$, and since the spans differ, the gate is the perfect gate $P_9$ (\autoref{sec:zero}). If $C$ is upper triangular, \autoref{sbulk} and \autoref{sgrams} give $P_1\propto P_2$, which contradicts Lemma~\ref{lem:plane}. Hence the spans are equal, and $P'_a=\sum_b\Theta_{ab}P_b$ with an invertible $2\times2$ matrix $\Theta$.

\item \textbf{$\Theta$ is unitary.} Suppose not, so that $\Theta^\dagger\Theta\neq\mathbbm{1}$. Rotating the input of site one replaces $P_1,P_2$ by a unitary combination of them, and hence $\Theta$ by $\Theta w$ with a unitary $w$. We choose $w$ such that $w^\dagger(\Theta^\dagger\Theta-\mathbbm{1})w=\diag(\mu_1,\mu_2)$. Then \autoref{sgrams} reads
\begin{equation}
 \mu_1P_1P_1^\dagger+\mu_2P_2P_2^\dagger=\mu_1P_1^\dagger P_1+\mu_2P_2^\dagger P_2=0.
\end{equation}
Since $P_1$ and $P_2$ are nonzero, $\mu_1$ and $\mu_2$ have opposite signs, and we set $\kappa=-\mu_2/\mu_1>0$. If $P_2v=0$, the equation gives $P_1v=0$, which is impossible because $\sum_bP_b^\dagger P_b=\mathbbm{1}-A^\dagger A$ is invertible for $s<1$. So $P_2$ is invertible, and by the equation $\Omega=P_1P_2^{-1}/\sqrt\kappa$ and $\Omega'=P_2^{-1}P_1/\sqrt\kappa$ are unitary. Because $\Omega P_2=P_2\Omega'$, $P_2$ maps each eigenvector of $\Omega'$ to an eigenvector of $\Omega$ with the same eigenvalue, and the two eigenvalues differ, since otherwise $P_1\propto P_2$. Rotating the input of site two to the eigenvectors of $\Omega'$ and its output to those of $\Omega$ therefore makes all $P_b$ and $P'_a$ diagonal, $P_b=\diag(p_{b1},p_{b2})$ and $P'_a=\diag(p'_{a1},p'_{a2})$. For these, \autoref{sgrams} says $\sum_b|p_{bj}|^2=\sum_a|p'_{aj}|^2$ for $j=1,2$, but the overlaps $g=\sum_bp_{b1}\bar p_{b2}$ and $g'=\sum_ap'_{a1}\bar p'_{a2}$ differ, since otherwise the invertible matrix $p=(p_{bj})$ and $p'=\Theta p$ would satisfy $p'^\dagger p'=p^\dagger p$, and $\Theta$ would be unitary. By \autoref{sbulk}, $A$ and all $Z_{ab}$ are then diagonal as well. The rows of $V$ through $\ket{a1}$ and $\ket{c2}$ are orthogonal, and so are the corresponding columns of $V^{\Gamma_2}$, which gives $Q'_1Q_2'^\dagger=Q_2'^\dagger Q'_1=0$. But by \autoref{svec}, these products are proportional to $\bar g$ and $\bar g'$, so $g=g'=0$, a contradiction.

\item \textbf{The remaining blocks agree.} Rotating the output of site one by $\Theta^\dagger$, we can take $P'_a=P_a$, so that $V$ and $V^{\Gamma_1}$ share $A$, $P_b$, and $P'_a$. Comparing \autoref{svec} and \autoref{sbulk} for the two gates gives $P_b(q_{12}-q_{21})=(q'_{12}-q'_{21})^\dagger P_b=P_b(Z_{12}-Z_{21})^\dagger=0$, and by positivity $q_{12}=q_{21}$, $q'_{12}=q'_{21}$, and $Z_{12}=Z_{21}$. The two gates can then differ only by $B\mapsto B^T$. Both satisfy $BQ'^\dagger+QZ^\dagger=0$, so $(B-B^T)Q'^\dagger=0$. Since $Q'\neq0$ and a nonzero antisymmetric $2\times2$ matrix is invertible, $B=B^T$, and hence $V^{\Gamma_1}=V$. Exchanging the two sites and rotating the output of site two, which does not affect $V^{\Gamma_1}=V$, gives $V^{\Gamma_2}=V$ in the same way.\qedhere
\end{enumerate}
\end{proof}

\begin{proposition}[Block form of self-dual cores]\label{prop:quad}
If $s<1$ and $V^{\Gamma_1}=V^{\Gamma_2}=V$, the gate is a self-dual core of \autoref{block} and~\autoref{closure} of the main text, with $\rank G^\Gamma=5$ or $6$.
\end{proposition}

\begin{proof} By \autoref{ssubst}, $V^{\Gamma_2}=V$ makes $A$, $P_b$, and $Z_{ab}$ symmetric and gives $Q'_k=Q_k$, and $V^{\Gamma_1}=V$ makes $B$ symmetric and gives $P'_a=P_a$ and $q_{12}=q_{21}$. So $V=V^T$ has the form of \autoref{block} and \autoref{eq:F} (main text). Conversely, a $V$ of this form satisfies both symmetries exactly when $Z_{12}=Z_{21}$, i.e., $\bra{11}V\ket{22}=\bra{12}V\ket{21}$.

It remains to make $V$ unitary. The top-left and top-right blocks of $VV^\dagger=\mathbbm{1}$ require $DD^\dagger=\mathbbm{1}-FF^\dagger$ and $D\bar F+FZ^\dagger=0$.
The first equation gives $D$ the singular values $\sqrt{1-\sigma_j^2}$ and, as left singular vectors, the columns of $X$. Since $D$ is symmetric, its Takagi factorization (the analogue of the singular value decomposition for symmetric matrices, $D=W\Sigma W^T$ with $W$ unitary and $\Sigma$ diagonal and nonnegative) then fixes $D=X\Lambda X^T$ up to the phases $\theta_j$ in $\Lambda$. 
Since $F$ is invertible, the second equation then determines $Z$ uniquely, $Z^\dagger=-F^{-1}D\bar F$, which gives $Z=-\overline{Y\Lambda Y^T}$.
This gives $D$ and $Z$ as in the main text. Conversely, in the singular bases of $F$, the $8\times8$ block of $V$ splits into the $2\times2$ unitaries $\bigl(\begin{smallmatrix}\lambda_j&\sigma_j\\ \sigma_j&-\bar\lambda_j\end{smallmatrix}\bigr)$ with $\lambda_j=\sqrt{1-\sigma_j^2}\,e^{i\theta_j}$. Finally, $\bra{11}V\ket{22}-\bra{12}V\ket{21}=-\overline{\sum_jc_je^{i\theta_j}}$, so the remaining condition is exactly the quadrilateral condition of \autoref{closure}.

For the rank, $(G^\Gamma)^{i_1o_2}_{o_1i_2}=V^{o_1o_2}_{i_2i_1}$ turns the two symmetries into $SG^\Gamma=G^\Gamma S=G^\Gamma$, so $G^\Gamma$ does not change when its two inputs or its two outputs are exchanged. It therefore acts only on the six symmetric states of two qutrits, and $\rank G^\Gamma\le6$. In the basis of these states, ordered by the number of excited qutrits,
\begin{equation}
 G^\Gamma\simeq\begin{pmatrix}1&0&*\\0&0&\tilde Q\\ *&\tilde P&*\end{pmatrix},
\end{equation}
where $\tilde P$ and $\tilde Q$ contain the entries of $P$ and $Q$, and the blocks marked $*$ contain those of $A$, $B$, and $Z$, which the bound does not use. Both $\tilde P$ and $\tilde Q$ have rank two by Lemma~\ref{lem:plane}. Because of the zeros, the $1$, $\tilde P$, and $\tilde Q$ add to the rank independently, so $\rank G^\Gamma\ge1+2+2=5$.
\end{proof}

\subsection{Overlap of embedded controls and self-dual cores}\label{sec:overlap}
Self-dual cores have $\rank G^\Gamma\ge5$, while uncoupled embedded controls have $\rank G^\Gamma\le4$ (\autoref{sec:embedded}), so an uncoupled embedded control never belongs to the class of self-dual cores.\footnote{A note on terminology: we use the term ``self-dual core'' to refer specifically to gates of the form~\autoref{block} and~\autoref{closure}. Other DU gates can be self-dual-unitary without taking this form; for example, the SWAP gate is self-dual has $\rank G^\Gamma = 1$.} A coupled embedded control is a sum of five products, one for each of the blocks $\tilde Q_0$, $H_a$, $W_0$, $M_1$, and $1$ in \autoref{control} of the main text. If one of $\tilde Q_0$, $W_0$, $M_1$ is diagonal, its product merges with the others, so $\rank G^\Gamma\le4$ and the gate is not a self-dual core. Otherwise, $\rank G^\Gamma=5$, and the gate is a self-dual core. To see this, take the state $\ket{21}$, which $V$ leaves unchanged, as the anchor. Then $A$ and $B$ are diagonal, with entries $\bra{20}V\ket{20}$, $-a$ and $\bra{01}V\ket{01}$, $\bra{11}V\ket{11}$, all of modulus below one. So $s<1$, the gate is not perfect since $\rank G^\Gamma<9$, and Propositions~\ref{prop:sym} and~\ref{prop:quad} apply.

\section{Dimensions}\label{sec:dimension}
We now count the real parameters of the gates in each set. Each count includes the 33 parameters of \autoref{lu} of the main text, 8 for each of the four single-qutrit rotations and 1 for the global phase.

We begin with the self-dual cores, which have dimension 43. In the form of \autoref{block} of the main text, a self-dual core is fixed by its couplings $F$ and the four phases $\theta_j$. Only $P_1$, $P_2$, and $q_{12}$ can be chosen freely in $F$, as $q_{11}$ and $q_{22}$ then follow from \autoref{svec}. The two complex symmetric matrices contribute six real parameters each, and $q_{12}$ contributes four, i.e., 16 in total. The quadrilateral condition of \autoref{closure} (main text) imposes two real conditions on the phases, leaving two of them free. 
Local rotations have 33 free parameters, from which we have to remove eight, because the rotations $V\mapsto(x_1\otimes x_2)V(x_1\otimes x_2)^T$ with $x_i=1\oplus u_i$ and $u_i\in\U(2)$ preserve the form of \autoref{block}. These eight parameters are therefore already included in the $16+2=18$ described above. 
Thus, the total count is at most $16+2+33-8=43$. The special cases in which $P$ or $Q$ has a repeated singular value, or case in which some $c_j$ are zero, do not increase this bound because these conditions are compensated by the additional constraints on $F$.

The bound is reached at $P_1=\diag(8,4)/9$, $P_2=4\sigma_x/9$, and $q_{12}=(4,0)^T/9$, with the phases $\theta_j$ chosen such that the four terms $c_je^{i\theta_j}$ in \autoref{closure} are $2/45$, $-7i/18$, $7i/18$, and $-2/45$, which add up to zero. Near this point, the gate depends smoothly on all parameters, since $X$ and $Y$ depend smoothly on $F$ when neither $P$ nor $Q$ has a repeated singular value, and \autoref{closure} can be solved smoothly for two of the phases when the four terms do not all lie on one line. At the point itself, the map from the 18 parameters and the 33 local ones to gates has rank 43, so the family has dimension 43 near it. We computed this rank exactly, since all entries of $V$ lie in $\mathbb Q(i)$.

Embedded controls have dimension 41. In the uncoupled form, the isolated input and output states of site one have four parameters each, $Q_0$ has nine, and the controlled block on the other six states has 24~\cite{deschamps2016}. These $8+9+24=41$ parameters are independent near $(W_0,W_1,W_2)=(\mathbbm{1}_2,\sigma_x,\sigma_z)$. In the coupled form, $C\ket{22}=\ket{22}$ leaves 13 of the 24 parameters of the block $C$ in \autoref{sembedded:split}, and $a$ adds one. Of the 33 local rotations, six (two phases of site one and a $\U(2)$ of site two) leave this form unchanged and are already among these 14, so the coupled form has at most $14+33-6=41$ parameters.

Perfect gates have dimension 33, since they are all locally equivalent to $P_9$ (\autoref{sec:zero}) and only a discrete set of local rotations leaves $P_9$ unchanged.

Refs.~\cite{deschamps2016,prosen} conjectured 45 parameters by counting the small changes that keep a gate dual-unitary to first order, at gates such as a SWAP composed with a controlled gate. Since no smooth family has more than 43 parameters, this first-order count is larger than the true dimension.

\section{Examples and invariants}\label{sec:example}
\subsection{The families \texorpdfstring{$G_{\mathbb C}(a,b,t)$}{GC(a,b,t)} and \texorpdfstring{$G(a,b,t)$}{G(a,b,t)}}\label{sec:families}
In $G_{\mathbb C}(a,b,t)$, each state with one excited qutrit is coupled to a single state with two: $\ket{01}$ to $\ket{11}$, $\ket{02}$ to $\ket{22}$, $\ket{10}$ to $\ket{12}$, and $\ket{20}$ to $\ket{21}$. This gives
\begin{equation}
 F=\diag(s_a,s_a,s_b,s_b)\,\Pi,\qquad Z=-\Pi^T\bar D\Pi,
\end{equation}
with $s_c=\sqrt{1-|c|^2-t^2}$ for $c=a,b$ and the permutation $\Pi x=(x_1,x_4,x_2,x_3)^T$. The gate is unitary because $AA^\dagger=(1-s_a^2)\mathbbm{1}$ and $BB^\dagger=(1-s_b^2)\mathbbm{1}$. It has both symmetries because $A$ and $B$ are symmetric with the same $t$.

For real $a$ and $b$, the determinant of $G^\Gamma$ on the symmetric states is $8t(1+t)s_a^2s_b^2$. So for $t\neq0$ the rank is six, and $G(a,b,t)$ is not an embedded control. For $t=0$, $V$ maps $\ket{20}$ and $\ket{21}$ to $\ket2\otimes(-b\ket0+s_b\ket1)$ and $\ket2\otimes(s_b\ket0+b\ket1)$. Local rotations turn these inputs into $\ket{00}$ and $\ket{01}$ and their images into $\ket{00}$ and $\ket{01}$, so that $V$ fixes both. Hence $A$ has the singular value one, $s=1$, and $G(a,b,0)$ is an embedded control.

For $U_\star=G(0,0,1/2)$, the six nonzero singular values of $G^\Gamma$ are equal, so $e_p=15/16$ by \autoref{power} of the main text. The gates with $a=b=0$ are those of Ref.~\cite{ratherthesis}. With the T-dual gate $T_\theta$ of that reference, $U_s(\theta)=ST_\theta$~\cite{amereview}, the swaps $\pi_{01}$ of $\ket0,\ket1$ and $\pi_{12}$ of $\ket1,\ket2$, $D_1=\diag(1,-1,1)$, and $D_2=\diag(1,1,-1)$,
\begin{equation}
 G(0,0,-\cos\theta)=(\pi_{01}\otimes D_2\pi_{12})\,U_s(\theta)\,(\pi_{12}D_2\otimes\pi_{01}D_1),\qquad 0<\theta<\pi .
 \label{srather}
\end{equation}

\autoref{fig:closure}d of the main text states that, up to local rotations, $G_{\mathbb C}$ has five parameters and $G$ has three. That is, no change of these parameters can be undone by local rotations. To show this, we use the singular values of $G^\Gamma$, which local rotations do not change because they only multiply $G^\Gamma$ by unitaries (\autoref{srotations}). Near $G_{\rm c}=G_{\mathbb C}(i/9,4/9,4/9)$, every change of the five parameters of $G_{\mathbb C}$ changes these singular values, and near $G_{\rm r}=G(1/9,4/9,4/9)$, every change of the three parameters of $G$ does. (In both cases, the traces $\tr H^m$ of the powers of $H=G^\Gamma G^{\Gamma\dagger}$ have a Jacobian of full rank with respect to the parameters.)

\autoref{fig:closure}d also places $G_{\rm c}$ outside $G(a,b,t)$: no local rotation turns $G_{\rm c}$ into a gate $G(a,b,t)$. To show this, we use another quantity that local rotations do not change,
\begin{equation}
 \mathcal J=\operatorname{Im}\tr\bigl([\tr_2H^2,\tr_2H^3]^3\bigr),
 \label{sinvariants}
\end{equation}
since they only rotate the partial traces $\tr_2H^m$. Complex conjugation flips the sign of $\mathcal J$, so $\mathcal J=0$ for every real gate, and in particular for every $G(a,b,t)$. At $G_{\rm c}$, however, an exact computation gives $\mathcal J\neq0$.

\subsection{Earlier families}\label{sec:representatives}
Here we show that the gate $G_{\rm r}=G(1/9,4/9,4/9)$ of the main text is new: to our knowledge, no local rotation turns it into a gate of an earlier explicit family. So self-dual cores contain gates that no earlier construction gives. For each family, we name a property that all its gates share, that local rotations do not change, and that $G_{\rm r}$ lacks. Then no gate of that family is locally equivalent to $G_{\rm r}$. We checked the following properties of $G_{\rm r}$:
\begin{itemize}
\item Embedded controls have $\rank G^\Gamma\le5$, while $G_{\rm r}^\Gamma$ has rank six.
\item Clifford gates~\cite{clifford}, which map products of $\mathsf X$ and $\mathsf Z$ to such products, have $\rank G^\Gamma\in\{1,3,9\}$. So do four-Hadamard gates~\cite{claeys2022designs,biunitary,rampp2025}, which are built from four complex Hadamard matrices. Since every $3\times3$ Hadamard matrix is the Fourier matrix up to phases and permutations~\cite{claeys2022designs}, and every permutation of three states is affine, they are Clifford gates up to diagonal single-qutrit phases.
\item Phased permutations, which permute the basis states up to phases, and the deformations of Yang--Baxter maps of Ref.~\cite{gombor2022} are perfect or have a product state in a kernel of $G^\Gamma$. $G_{\rm r}$ is not perfect, and the kernels of $G_{\rm r}^\Gamma$ contain no product state.
\item On the curve~\autoref{srather}~\cite{ratherthesis}, $G^\Gamma G^{\Gamma\dagger}$ has the eigenvalue $2(1-t^2)$ of multiplicity at least four, while the nonzero eigenvalues of $G_{\rm r}^\Gamma G_{\rm r}^{\Gamma\dagger}$ are all different.
\item Three families have a local rotation other than a phase that leaves each of their gates unchanged: direct sums of smaller dual-unitary gates~\cite{borsi2022}, gates that are diagonal in a basis of maximally entangled states built from $\mathsf X$ and $\mathsf Z$~\cite{bell,yu2024}, and gates that do not change when the same diagonal sign matrix acts on both qutrits~\cite{singh2022}. No such rotation leaves $G_{\rm r}$ unchanged, since only multiples of the identity commute with $\tr_2$ of the second and third powers of $G_{\rm r}^\Gamma G_{\rm r}^{\Gamma\dagger}$ and of $G_{\rm r}^{\Gamma\dagger}G_{\rm r}^\Gamma$.
\item The coupled quantum cat map~\cite{aravinda}, a quantization of coupled classical cat maps, gives perfect gates for odd $q$.
\end{itemize}

\subsection{The gates marked in \texorpdfstring{\autoref{fig:closure}d}{Fig. 1(d)} of the main text}\label{sec:atlas}
\autoref{fig:closure}d of the main text places several known gates in the classification. Most of them follow from the rank of $G^\Gamma$, which local rotations do not change and which satisfies
\begin{equation}
 \rank G^\Gamma\ \begin{cases}=9&\text{for perfect gates},\\ \ge5&\text{for self-dual cores},\\ \le5&\text{for embedded controls},\\ \le3&\text{for a controlled gate times SWAP}.\end{cases}
\end{equation}
We show the following gates:
\begin{itemize}
\item The gate $C_XS$ is a phased SWAP, that is, a diagonal phase gate times SWAP, up to local rotations. This follows from
\begin{equation}
 C_X=(\mathbbm{1}\otimes F_3^\dagger)\,D_3\,(\mathbbm{1}\otimes F_3),
\end{equation}
where $(F_3)_{jk}=\omega^{jk}/\sqrt3$ is the Fourier matrix and $D_3\ket{jk}=\omega^{jk}\ket{jk}$ is a diagonal phase gate, so that $C_XS=(\mathbbm{1}\otimes F_3^\dagger)(D_3S)(F_3\otimes\mathbbm{1})$.
\item The gate $V_0S$, with
\begin{equation}
 V_0=\sum_i\ket i\bra i\otimes U_i,\qquad (U_0,U_1,U_2)=(\mathbbm{1},\mathsf X,\mathsf Z),
\end{equation}
is a controlled gate times SWAP. This is not a phased SWAP, which have $s_+=s_-=1$ (\autoref{sec:transport}). 
For $V_0S$, the channel $\Phi_-(O)=(O+\mathsf X^\dagger O\mathsf X+\mathsf Z^\dagger O\mathsf Z)/3$ of \autoref{channels} preserves the norm of a traceless $O$ only if $\mathsf X^\dagger O\mathsf X=\mathsf Z^\dagger O\mathsf Z=O$, which no traceless $O$ satisfies, so $s_-<1$.
\item The gate $U_9$ of Ref.~\cite{rather2022} has $\rank G^\Gamma=4$. It is therefore an embedded control, but not a controlled gate times SWAP.
\item The Bell-diagonal gate~\cite{bell} is diagonal in the basis of Bell states,
\begin{equation}
 U_{\rm B}=\sum_{a,b}\lambda_{ab}\ket{\Phi_{ab}}\bra{\Phi_{ab}},\qquad \ket{\Phi_{ab}}=\frac{1}{\sqrt3}\sum_j\omega^{aj}\ket{j,j+b},
\end{equation}
with $(\lambda_{ab})=\left(\begin{smallmatrix}1&-1&\zeta^4\\1&\zeta^4&\zeta\\\zeta&1&1\end{smallmatrix}\right)$ and $\zeta=e^{i\pi/3}$. The LDOI gate~\cite{singh2022} does not change when the same diagonal sign matrix acts on both qutrits,
\begin{equation}
 U_{\rm L}=\sum_{j,k}\alpha_{jk}\ket{jk}\bra{jk}+\sum_{j\ne k}\bigl(\beta_{jk}\ket{jj}\bra{kk}+\gamma_{jk}\ket{jk}\bra{kj}\bigr),
\end{equation}
with $\alpha=\beta=2J/3-\mathbbm{1}$ for the all-ones matrix $J$, $\gamma_{jj}=-1/3$, and $\gamma_{j\ne k}=i\sqrt5/3$. Both gates have $\rank G^\Gamma=6$, so they are self-dual cores.
\end{itemize}

\section{Entangling power and mixing}\label{sec:transport}
In this section, we derive a bound on the mixing properties of dual-unitary qutrit circuits.

Consider the brickwork circuit composed of alternating odd and even layers,
\begin{equation}
    \mathbbm{U} = \mathbbm{U}_o\mathbbm{U}_e = \vcenter{\hbox{%
\begin{tikzpicture}[
  x=24pt,y=24pt,
  line width=.62pt,line cap=round,line join=round
]

  \foreach \s in {-4,-2,0,2}{
    \begin{scope}[shift={({\s+.5},-1.5)},x=1pt,y=1pt]
      \qlegs\qbody{qtGate}{}
    \end{scope}
  }

  \foreach \s in {-3,-1,1,3}{
    \begin{scope}[shift={({\s+.5},-0.5)},x=1pt,y=1pt]
      \qlegs\qbody{qtGate}{}
    \end{scope}
  }

  \foreach \y/\lab in {
    -2/{0},
    -1/{\frac{1}{2}},
     0/{1}
  }{
    \node[anchor=east,inner sep=0pt]
      at (4.8,\y) {$\lab$};
  }

  \foreach \s/\lab in {
    -4/{-2},
    -3/{-\frac{3}{2}},
    -2/{-1},
    -1/{-\frac{1}{2}},
     0/{0},
     1/{\frac{1}{2}},
     2/{1},
     3/{\frac{3}{2}}
  }{
    \node[anchor=north,inner sep=0pt]
      at (\s,-2.13) {$\lab$};
  }
\end{tikzpicture}}}
\end{equation}

Now consider an infinite temperature correlation function of the form\footnote{In this section, we stray from the rest of the text by working in the Heisenberg picture, as in Ref.~\cite{bertini2019}: $O(t) = \mathbbm{U}^{-t} O \mathbbm{U}^{t}$ for integer $t$.}
\begin{equation}\label{eq:corr}
    C_{O_1,O_2}(x_1,x_2,t_1,t_2) = \frac{1}{q^N}\tr\left[O_1(x_1,t_1) O_2(x_2,t_2)\right]
\end{equation}
in an $N$-qudit system, where we take $N\rightarrow\infty$. By spacetime translation invariance, this correlation function depends only on $x:=x_1-x_2,t:=t_2-t_1$ and the parity of $x_1$. For traceless operators, unitarity forces~\autoref{eq:corr} to vanish for $|x| > |t|$, while dual unitarity forces it to vanish for $|t| > |x|$, leaving only the light cone edges $x = \pm t$ as the possible nonvanishing directions~\cite{bertini2019}. As a result, \autoref{eq:corr} simplifies to~\cite{bertini2019}
\begin{equation}
C_{O_1,O_2}(x_1,x_1-\nu t,0, t) = \frac{1}{q}\tr[O_1 \Phi_{\nu}^{2t}(O_2)], \qquad \nu = (-1)^{2 x_1},
\end{equation}
where
\begin{equation}
     \Phi_+(O)=\tfrac1q\tr_1[U^\dag(O\otimes \mathbbm{1})U] = \qfolded{\qopen{-12}{-12}\qopen{12}{12}\Xclose{-12}{12}{-22}{14}{$\scriptstyle{O}$}}, \qquad \Phi_-(O)=\tfrac1q\tr_2[U^\dag(\mathbbm{1}\otimes O)U]  = \qfolded{\qopen{-12}{12}\qopen{12}{-12}\Xclose{12}{12}{16}{14}{$\scriptstyle{O}$}}.
 \label{channels}
\end{equation}
Both channels are contractive in the Hilbert-Schmidt norm, so all eigenvalues of the superoperators $\Phi_\pm [U]$ satisfy $|\lambda|\leq 1$. One of these eigenvalues is immediate: since $\Phi_{\pm}$ are unital, $\Phi_+(\mathbbm{1}) = \Phi_-(\mathbbm{1}) = \mathbbm{1}$. For notational convenience, we therefore ``peel off'' this trivial eigenoperator by defining
\begin{equation}\label{eq:Phi-tilde}
    \tilde{\Phi}_\pm(O) = \Phi_\pm(O) - \tr(O) \mathbbm{1}/q, 
\end{equation}
i.e., we consider the eigenvalues within the subspace of traceless operators. In vectorized notation, these channels are $q^2\times q^2$ matrices which depend on $U$~\cite{aravinda}:
\begin{equation}\label{eq:Phi-matrix}
    \tilde{\Phi}_+[U] = \frac{1}{q} \left(U^{\Gamma_2} U^{\Gamma_2^\dag} - \mathbbm{1}\right)^{R_1}, \qquad \tilde{\Phi}_-[U] = \frac{1}{q} \left({U^{\Gamma_2}}^\dag U^{\Gamma_2} - \mathbbm{1} \right)^{R_2}
\end{equation}Order the nontrivial eigenvalues by their modulus, $1 \geq |\lambda_{1,+}| \geq |\lambda_{2,+}|\geq ... |\lambda_{q^2-1}| \geq 0$ and likewise for $\lambda_{j,-}$. Dual-unitary circuits are classified by the $q^2-1$ nontrivial eigenvalues of each channel: non-interacting if all eigenvalues are 1, non-ergodic if some eigenvalues are 1, ergodic but non-mixing if no eigenvalues are 1 but some have modulus 1 (so that some correlations have persistent oscillations), and mixing if all eigenvalues satisfy $|\lambda| < 1$~\cite{bertini2019}. For general $q$, all of these classes of behavior are realizable~\cite{claeys2021}. For $q>2$, a ``maximally ergodic'', or quantum Bernoulli, edge case in which $\tilde{\Phi}_{\pm}$ are diagonalizable with all zero eigenvalues, so that correlations vanish for $t>0$, is realized by perfect gates, for which T-duality [\autoref{sfolded-tduality}] yields $\tilde{\Phi}_\pm = 0$~\cite{aravinda}.\footnote{Ref.~\cite{review} provides a looser definition of Bernoulli circuits, allowing $\tilde{\Phi}_{\pm}$ to not be diagonalizable, as long as its eigenvalues vanish; then correlations decay to zero after \textit{finitely} many time steps. This behavior is realizable even in qubit circuits~\cite{aravinda}; see Ref.~\cite{Sommers2023} for an example that is also Clifford.}

For weakly entangling gates, whether or not a circuit is mixing can depend on the single-qudit gates dressing the core [\autoref{lu}]. However, a sufficiently strongly entangling core can guarantee mixing. Specifically, Ref.~\cite{aravinda} proved that if $e_p > e_p^* = (q^2-2)/(q^2-1)$, then all eigenvalues of~\autoref{eq:Phi-matrix} satisfy $|\lambda|<1$. For even $q$, this bound was demonstrated to be tight, in the sense that there existing non-mixing circuits with $e_p=e_p^*$. Here we prove that it is loose for $q=3$, by constructing a stronger bound which is indeed tight. 

\begin{proposition}[Guaranteed mixing for $e_p>5/6$]\label{prop:transport}
Let $U$ be any dual-unitary two-qutrit gate with entangling power $e_p > 5/6$. Then all eigenvalues of the channels $\tilde{\Phi}_\pm[U]$, as defined in~\autoref{eq:Phi-matrix}, satisfy $|\lambda| < 1$. Conversely, there exists a dual-unitary two-qutrit gate $U$ with $e_p=5/6$ for which at least one of $\tilde{\Phi}_+[U],\tilde{\Phi}_-[U]$ has eigenvalues with modulus 1.
\end{proposition}

\begin{proof} 
For the forward direction, we need to prove that $|\lambda_{1,+}|=1$ or $|\lambda_{1,-}|=1$ implies $e_p \leq 5/6$. Exchanging sites as needed, we may assume $|\lambda_{1,+}|=1$, so it suffices to consider $\Phi_+$.

The key step is that while the eigenvalues $\lambda_{k}$ depend on local rotations, the singular values do not. Let $s_{+}(U)$ denote the leading singular value of $\tilde{\Phi}_+[U]$; evidently, $|\lambda_{1,+}|=1$ implies $s_+=1$. Under the transformation $U \mapsto U' = (u_1 \otimes u_2) U (v_1 \otimes v_2)$, the channels $\Phi_\pm$ transform as
\begin{equation}
 \tilde{\Phi}_+[U']= (v_2^\dag \otimes v_2^T) \tilde{\Phi}_+[U] (u_1^\dag \otimes u_1^T) ,\qquad
 \tilde{\Phi}_-[U']= (v_1^\dag \otimes v_1^T) \tilde{\Phi}_-[U] (u_2^\dag \otimes u_2^T),
 \label{srotation}
\end{equation}
leaving the singular values of $\tilde{\Phi}_\pm$ invariant. We may therefore take $U=G= V S$. Note that $\Phi_+(O) = \frac{1}{3} \tr_2 [V^\dag (O\otimes \mathbbm{1}) V]$.

We first show that $s_+=1$ implies $\rank G^\Gamma \leq 4$.

If $s_+=1$, then there exists a nonzero traceless Hermitian operator $O$ satisfying $\Phi_+^\dag (\Phi_+(O)) = O$. As a nonzero traceless Hermitian $3\times 3$ matrix, $O$ has at least one unique eigenvalue, whose eigenvector can be taken to be $\ket{0}$ by applying rotations on the left output leg of $V$. Now we show that, after change of basis on the left input leg, $O$ can be pushed through the gate. To see this, let $O'=\Phi_+(O)$. Using
\begin{equation}
\|V^\dag (O\otimes \mathbbm{1}) V - O'\otimes \mathbbm{1}\|_F^2 = 3(\|O\|_F^2 - \|O'\|_F^2) = 0,
\end{equation}
we find 
\begin{equation}
V^\dag(O\otimes \mathbbm{1})V = O'\otimes \mathbbm{1}.
\end{equation}
Thus, $O$ and $O'$ have the same spectrum, so independent rotations on the left input and output leg of $V$ bring $O'$ and $O$, respectively, into the same diagonal form.

Since $O\otimes \mathbbm{1}$ commutes with $V$ in this new basis, $V$ must take the form
\begin{equation}
 V=\ket0\bra0\otimes V'+ C,
 \qquad V'\in\U(3).
 \label{slosslessblock}
\end{equation}
Here $C$ acts on
$\spn\{\ket1_1,\ket2_1\}\otimes\C^3$, i.e., it annihilates $\ket{0}_1$ and acts as a unitary (qubit $\times$ qutrit) gate on the remaining six-dimensional subspace. T-duality of $V$ also imposes that $C^\Gamma$ is unitary, which, by Ref.~\cite{deschamps2016}, imposes the controlled unitary structure
\begin{equation}\label{eq:C}
 C=\sum_{a=0}^2 W_a\otimes\ket{\ell_a}\bra{r_a}.
\end{equation}
Here, $\{\ket{\ell_a}\}$ and $\{\ket{r_a}\}$ are orthonormal
bases on the second qutrit, and each $W_a$ is unitary on
$\spn\{\ket1,\ket2\}$ and is extended by zero on $\ket0$. Plugging into~\autoref{slosslessblock}, we see that $V$ is the sum of four product terms, so its operator Schmidt rank at most 4. Since $G^\Gamma=V^R S$, we obtain
\begin{equation}\label{eq:rank}
 \rank G^\Gamma=\rank V^R\le4.
\end{equation}

Let $s_n$ denote the Schmidt coefficients in the Schmidt decomposition of $V$, as in~\autoref{sschmidt}. The largest of these coefficients satisfies $s_{\rm max}\geq \sqrt{3}$, since
\begin{equation}
    s_{\rm max} \geq \frac{\tr\left[V^\dag (\ket{0}\bra{0}\otimes V')\right]}{\|\ket{0}\bra{0}\|_F \|V'\|_F} = \sqrt{3}.
\end{equation}
Therefore,
\begin{equation}
    \sum s_j^4 \geq s_{\rm max}^4 + \frac{(\|V\|^2_F-s_{\rm max}^2)^2}{3} \geq 21 \quad \Longrightarrow \quad e_p = \frac{81 - \sum s_j^4}{72} \leq \frac{5}{6}.
\end{equation}

Tightness of the bound is proven by construction. Let $V'=\mathsf X$ in~\autoref{slosslessblock}, and let
\begin{equation}
\ket{\ell_a} = \ket{r_a} = \ket{a}, \qquad (W_0, W_1, W_2) = (\mathbbm{1}_2, \sigma_x, \sigma_z).
\end{equation}
Then $O = \diag(-2,1,1)$ satisfies $\tilde{\Phi}_+(O) = O$: it is a conserved charge moving along the right edge of the light cone (an \textit{ultralocal soliton} ~\cite{Bertini2020soliton}) for the circuit with gate $G=VS$. The Schmidt coefficients of $V$ are $(\sqrt{3},\sqrt{2},\sqrt{2},\sqrt{2})$, so $e_p=5/6$.
\end{proof}

\emph{Remark.} From an intermediate step of the proof, we also found that nonmixing imposes an upper bound of 4 on $\mathrm{rank}(G^\Gamma)$ (\autoref{eq:rank}). Since this quantity is a local unitary invariant, we conclude that all gates in the self-dual core class, which have $\rank G^\Gamma \geq 5$, are mixing, even if their entangling power falls below $5/6$. 
\section{Generalized dual unitarity: preliminaries and main results}\label{sec:hierarchy}
In the remainder of this Supplement, we turn to generalized dual unitarity, as defined in~\autoref{eq:duk}. In this section, we set up the notation and key ingredients of the classification, concluding with formal statements of the central results. 

\subsection{Defects}
A helpful way to visualize generalized dual unitarity is to define the defect
\begin{equation}
D_1[U] = \dfolded{\qopen{12}{12}\qopen{12}{-12}} := \qfolded{\qopen{12}{12}\qopen{12}{-12}}-\qpic{\draw (-8,7)--(8,7) (-8,-7)--(8,-7);\qopen{8}{7}\qopen{8}{-7}} = \frac{1}{q}\left[(U^R)^\dag U^R - \mathbbm{1}_{q^2}\right].
\end{equation}
If $U$ is dual-unitary, this defect vanishes. If $U$ is \DU{k}, it vanishes after propagating along a length $k$ chain:
\begin{equation}\label{eq:Dk}
D_k = \dstairm{3},
\end{equation}
shown here for $k=3$. We emphasize that vanishing of $D_k$ is only one of two independent conditions that a \DU{k} gate must satisfy; the other condition, its mirror image, is
\begin{equation}
    U \in \DU{k} \Rightarrow D_k[SUS] = \dstair{3} = 0.
\end{equation}
As proven in Ref.~\cite{yu2024}, the vanishing of $D_k[SUS]$ is equivalent to the vanishing of $D_k[U^T]$, which we assign its own name, $\tilde{D}_k$, for convenience:
\begin{equation}\label{eq:tildeDk}
\tilde{D}_k := D_k[U^T]=\dstairT{3}.
\end{equation}

Let $\dDU{k} = \DU{k} \backslash \DU{k-1}$, i.e., a gate is in \dDU{k}~if $k$ is the lowest level at which both $D_k=0$ and $\tilde{D}_k=0$. In what follows, we will primarily focus on the conditions involving $D_k$, with the understanding that replacing $U \rightarrow U^T$ will recover the corresponding conditions for $\tilde{D}_k$. Since these defects might vanish at different levels, we can therefore define a more fine-grained notion of generalized dual-unitarity: call a gate \dDU{k,\tilde{k}} if $k$ is the smallest integer for which the defect $D$ vanishes, and $\tilde{k}$ the smallest integer for which the defect $\tilde{D}$ vanishes. For notational convenience, we will adopt the notation \dDU{k,\cdot} to denote gates for which $D$ vanishes exactly at level $k$, regardless of whether $\tilde{D}$ ever vanishes, or at what level.

To express the recursion relation for $D_k$ in a compact form, we first define the completely positive map
\begin{equation}\label{eq:channel-M}
\mathcal{M}(X) = (U^R)^\dag (\mathbbm{1} \otimes X) U^R = \sum_{ab} \mathcal{M}_{ab}(X) \otimes \ket{a}\bra{b} = \sqrt{q} \qfolded{\qopen{12}{-12}\Xclose{12}{12}{16}{12}{$\scriptstyle{X}$}},
\end{equation}
where $\ket{a}\bra{b}$ labels the upper left leg. $D_k$ therefore satisfies the recursion relation
\begin{equation}
 D_{j+1}=\frac{1}{\sqrt{q}}\bigl[(U^R)^\dagger\otimes \mathbbm{1}^{\otimes j}\bigr](\mathbbm{1}\otimes D_j)\bigl[U^R\otimes \mathbbm{1}^{\otimes j}\bigr] = \frac{1}{\sqrt{q}}(\mathcal{M} \otimes \mathrm{id}^{\otimes j})(D_j).
 \label{hier:ladder}
\end{equation}

Finally, before proceeding, we remind the reader that generic local rotations do not preserve membership \DU{k} for $k>1$. Therefore, unlike in the previous sections, we henceforth work directly with $U$ itself, rather than with an anchored core representative. However, membership in \DU{k} \textit{is} preserved under a global phase, exchanging the two sites, and a restricted set of single-qudit rotations:
\begin{equation}
 U\longmapsto(u_1\otimes u_2)U(u_2^\dagger\otimes u_1^\dagger).
 \label{hier:gauge}
\end{equation}

\subsection{Equivalent conditions on $D_k$}\label{sec:hier:cond}
To determine the level at which a gate enters the hierarchy, we consider two recursively defined sequences of subspaces of $M_q$, where $M_q$ is the space of $q\times q$ complex matrices. The first sequence consists of operators annihilated by propagating $j$ times through $\mathcal{M}$:
\begin{equation}\label{eq:Nj}
    \mathcal N_0 = \{0\}, \qquad \mathcal{N}_{j+1} = \{X \, : \, \mathcal{M}_{ab}(X) \in \mathcal{N}_j \, \forall \, a,b\}.
\end{equation}
By induction and the identities \[\tr \mathcal{M}_{ab}(X) = \delta_{ab} \tr(X), \qquad \mathcal{M}_{ab}(X^\dag) = \mathcal{M}_{ba}(X)^\dag,\]
it follows that $\mathcal{N}_j$ is closed under adjoints and contains only traceless matrices.
Note that $\mathcal{N}_{j} \subseteq \mathcal{N}_{j+1}$, and if $\mathcal{N}_j = \mathcal{N}_{j+1}$ for some $j$, then $\mathcal{N}_{j'} = \mathcal{N}_j$ for all $j'\geq j$. 

From~\autoref{hier:ladder}, and decomposing $D_1 = \sum_{ab} (D_1)_{ab} \otimes \ket{a} \bra{b}$, we obtain the condition
\begin{equation}
 D_k=0\quad\Longleftrightarrow\quad (D_1)_{ab} \in \mathcal{N}_{k-1} \, \forall a,b.
 \label{hier:test1}
\end{equation}
It also follows that if $U \in \dDU{k,\cdot}$, then the sequence terminates at $k-1$: $\mathcal{N}_{k-2} \subset \mathcal{N}_{k-1} = \mathcal{N}_k$.

The second sequence of operators consists of those that survive along the right edge of the light cone, when propagated through a sequential circuit in the original time direction:
\begin{equation}
 \mathcal A_0=M_q,\qquad \mathcal A_{j+1}=\spn\{\mathcal{M}^\dag_{ab}(Y):\ Y\in\mathcal A_j, \, \forall \, a,b\}.
 \label{hier:survive}
\end{equation}
From this definition, $\mathcal{A}_{j+1} \subseteq \mathcal{A}_j$; if the two sets are equal for some $j$, then $\mathcal{A}_{j'} = \mathcal{A}_j$ for all $j'\geq j$.

To see why \autoref{hier:survive} corresponds to forward evolution through a sequential circuit, note that $
U(Y\otimes\mathbbm1)U^\dagger
=\sum_{a,b}|a\rangle\langle b|
\otimes\mathcal M_{ab}^\dagger(Y)$. Capping off this evolution with the defect $D_1$, we find
\begin{equation}
D_k = 0 \quad \Longleftrightarrow \quad \tr[Y^\dag (D_1)_{ab}] = 0 \, \forall \, a, b \text{ and } \forall \, Y \in \mathcal{A}_{k-1}.\label{hier:obs1}
\end{equation}

\autoref{hier:test1} and \autoref{hier:obs1} are equivalent conditions, as can be verified by noting that $\mathcal{A}_j = \mathcal{N}_j^\perp$. Nevertheless, in the discussion below we will find it convenient to move back and forth between these complementary perspectives. We will also make use of the channels
\begin{equation}\label{eq:phiU}
\Phi_{U,1}(Y):=\tfrac1q\tr_2[U(Y\otimes \mathbbm{1})U^\dagger] = \qfolded{\qopen{12}{12}\qopen{12}{-12}\Xclose{-12}{-12}{-22}{-14}{$\scriptstyle{Y}$}}, \qquad \Phi_{U,2}(Y):=\Phi_{SUS,1}(Y) = \tfrac1q\tr_1[U(\mathbbm{1}\otimes Y)U^\dagger] = \qfolded{\qopen{-12}{-12}\qopen{-12}{12}\Xclose{12}{-12}{16}{-14}{$\scriptstyle{Y}$}}.
\end{equation}
In terms of the former, \autoref{hier:obs1} becomes
\begin{equation}
 D_k=0\quad\Longleftrightarrow\quad
 \Phi_{U,1}(Y)=\tfrac1q\tr(Y)\,\mathbbm{1}
 \quad\forall \, Y\in\mathcal A_{k-1}.
 \label{hier:obs2}
\end{equation}

For future convenience, we record here a simple sufficient condition for $D_k=0$, which follows from the fact that $\Phi_{U,i}$ is a unital channel: 
\begin{equation}\label{eq:Aid}
    \mathcal{A}_{k-1} = \C \mathbbm{1} \Longrightarrow D_k = 0.
\end{equation}
We will sometimes use the notation $\mathcal{N}_j[U], \mathcal{A}_j[U]$ to make the dependence on the gate $U$ explicit. The subspaces
\begin{equation}
    \tilde{\mathcal{N}}_j := \mathcal{N}_j[U^T], \qquad \tilde{\mathcal{A}}_j :=\mathcal{A}_j[U^T]
\end{equation}
define analogous tests for the defect $\tilde{D}$.

\subsection{Operator Schmidt decompositions}\label{sec:hier:rank}
Recall the operator Schmidt decomposition of a unitary $U$ in~\autoref{sschmidt}. In the preceding sections, we used this decomposition for the gate $V=GS$, where $G$ was a dual-unitary core. Now, we apply the decomposition to the \DU{k} gate $U$ itself, whose operator Schmidt rank $\mathcal{R}$ will organize our classification.

The dual matrix decomposes as~\cite{aravinda}
\begin{equation}
    U^R = \sum_{n=1}^{\mathcal{R}} s_n \Ket{B_n^T}\Bra{A_n^\dag}
\end{equation}
Let $E_1=\spn\{A_n\}, E_2 = \spn\{B_n\}$ be the left and right operator Schmidt
subspaces in~\autoref{sschmidt}, so that $\dim E_1 = \dim E_2=\mathcal R$. Where necessary, we will make the dependence on the gate explicit with the notation $E_i[U]$; note that $E_1[SUS] = E_2[U]$. Further define the product of subspaces as the span of the produces, i.e. $E F := \spn\{C D \, : \, C\in E, D\in F\}$.

A few lines of algebra give
\begin{equation}\label{eq:M-schmidt}
\mathcal{M}(X)
 =
 \sum_{m,n}s_ms_n\,
 \tr(B_m^\dagger X B_n)\,
 \Ket{A_m^\dagger}\Bra{A_n^\dagger}.
 \end{equation}
Since the $s_n$ are nonzero and the $\Ket{A_n^\dag}$ are orthonormal, comparing to \autoref{eq:Nj} yields
\begin{equation}\label{eq:N1}
 \mathcal N_1
 =
 \{X:\tr(B_m^\dagger X B_n)=0\ \text{for all }m,n\}
 =
 (E_2E_2^\dagger)^\perp \Rightarrow \mathcal{A}_1 = E_2 E_2^\dag.
\end{equation}
Applying the staircase in the opposite direction, i.e. substituting $U^T$ for $U$, yields
\begin{equation}
\tilde{\mathcal N}_1^T = (E_2^\dag E_2)^\perp, \qquad \tilde{\mathcal A}_1^T = E_2^\dag E_2,
\end{equation}
The left Schmidt subspace $E_1$ appears in the sequences $\mathcal{N}_1[SUS] = (E_1 E_1^\dag)^\perp$ and $\left(\tilde{\mathcal{N}}_1[SUS]\right)^T = (E_1^\dag E_1)^\perp$.

The channels $\Phi_{U,i}$ in~\autoref{eq:phiU} can be written in terms of the $A_n, B_n$ as
\begin{equation}
    \Phi_{U,1}(Y) = \frac{1}{q}\sum_n s_n^2 A_n Y A_n^\dag, \qquad \Phi_{U,2}(Y) = \frac{1}{q} \sum_n s_n^2 B_n Y B_n^\dag.
\end{equation}
These definitions lead to a bound on $\mathcal{R}$ for two-qutrit \DU{k}~gates. From~\autoref{hier:ladder}, we already know that if $U \in \dDU{k}$ for $k>1$, then $U^R$ is not invertible: if it were, then given $D_k=0$ and ``unraveling'' the chain via invertibility, we would deduce $D_1 = 0$, a contradiction. For qubits, the only allowed Schmidt ranks that remain are $\mathcal{R}=1,2$~\cite{Dur2002}, a fact that we will use in the proof of the \DU{k} qubit hierarchy below (\autoref{sec:qubits}). For two-qutrit unitary gates, all ranks are allowed~\cite{Tyson2003}, but once we restrict to the gates in the finite hierarchy, we obtain
\begin{lemma}\label{lem:rank}
Two-qutrit \dDU{k} gates with finite $k>1$ have operator Schmidt rank $\mathcal{R} \leq 5$.
\end{lemma}

\begin{proof}
Above level one of the hierarchy, $E_2 E_2^\dag = \mathcal A_1 \neq M_3$, since equality would imply membership in \DU{1}. Similarly, $E_2^\dag E_2 = \tilde{\mathcal{A}}_1^T \neq M_3$.

Let $X$ denote a nonzero Hermitian matrix in the orthogonal complement of $E_2^\dag E_2$. Unitarity implies that $\mathbbm{1} \in E_2^\dag E_2$, so $X$ is traceless. There are two possibilities. If $X$ is invertible, then it has one eigenvector, call it $\ket{v_+}$, whose eigenvalue has opposite sign to the other two. The map 
\begin{equation}
    \pi_+ : E_2 \rightarrow \mathbb{C}^3, \quad \pi_+(B) = B \ket{v_+} \label{eq:piplus}
\end{equation}
is injective, so $\dim E_2 \leq 3$. 

If $X$ is singular, then since it is also traceless and nonzero, it has one positive eigenvalue, one negative eigenvalue, and one zero eigenvalue, which can be rescaled to $1,-1,0$. Denoting the eigenvectors $\ket{v_+}, \ket{v_-}, \ket{n_X}$, 

\begin{equation}
    0 = \tr(B X B^\dag) = \| B \ket{v_+}\|^2 - \|B \ket{v_-}\|^2 \quad \forall \, B \in E_2.
\end{equation}
This means the map
\begin{equation}
    \pi_{+0} : E_2 \rightarrow \mathbb{C}^3 \oplus \mathbb{C}^3,  \quad \pi_{+0} (B) = (B \ket{v_+}, B \ket{n_X})
\end{equation}
is injective, $\dim E_2\le6$.
If $\dim E_2=6$, this map is also surjective. This would in turn imply that for every
$\ket{w}\in\C^3$, there exists $B_w \in E_2$ for which $B_w \ket{v_+} = 0$ (and thus $B_w \ket{v_-} = 0$) and $B_w \ket{n_X}=\ket{w}$. Writing $B_w = \ket{w} \bra{n_X} \in E_2$ and applying this reasoning to two arbitrary vectors $\ket{w},\ket{v}$ would then yield $E_2E_2^\dagger=M_3$, a contradiction.
This leaves $\mathcal{R} = \dim E_2 \leq 5$.
\end{proof}

\subsection{Classifications for $q=2$ and $q=3$}
The next two sections contain proofs of the following two propositions.

\begin{proposition}[Finite dual-unitary hierarchy for qutrits]\label{prop:hier} For $q=3$, the set \dDU{k}~is nonempty for $k\leq 5$, with the classification shown in~\autoref{tab:levels}, and empty for $5 < k <\infty$.
\end{proposition}

\begin{table}[htbp]
\centering\renewcommand{\arraystretch}{0.95}\small
\begin{tabular}{@{}c|c|l|l|c@{}}\toprule
$k\quad$ & $\tilde{k}\quad$ & $\mathcal{R}$ & Gates, up to \autoref{hier:gauge} & Sec.\\\midrule
1 & 1 & 9 & Dual-unitary gates: perfect, embedded controls, self-dual cores & \ref{sec:anchor}--\ref{sec:strict}\\
2 & 2 & 1, 3 & Product gates, controlled gates with both graphs complete & \ref{sec:hier:controlled}\\
2 & 3 & 3 & Controlled gates with $G$ complete, $\tilde{G}$ edgeless & \ref{sec:hier:controlled}\\
3 & 3 & 2,3 & Controlled gates with both graphs edgeless, or Schmidt rank 2 & \ref{sec:hier:controlled}\\
3 & 4 & 3 & Controlled gates with $G$ edgeless, $\tilde{G}$ single-edge & \ref{sec:hier:controlled} \\
4 & 4 & 3, 4 & Controlled gates with $\mathcal{R}=3$, both graphs single-edge; crossed spectators with $\eta=1$ & \ref{sec:hier:controlled}, \ref{sec:hier:spect}\\
5 & 5 & 4, 5 & parallel spectator gates; crossed spectator gates with $\eta\ne1$ & \ref{sec:hier:spect}\\\bottomrule
\end{tabular}
\caption{The gates that first enter at level $(k,\tilde{k})$ of the qutrit hierarchy. Exchanging sites exchanges $\tilde{k}\leftrightarrow k$. For controlled unitaries, the graphs $G,\tilde{G}$ are defined in~\autoref{sec:hier:controlled} and are determined by the relations between the gates acting on the target.}
\label{tab:levels}
\end{table}

\begin{proposition}[Finite dual-unitary hierarchy for qubits]\label{prop:qubits} For $q=2$, the set \dDU{k} is nonempty for $k\leq 3$ and empty for $3 < k <\infty$.
\end{proposition}

\section{Generalized dual unitarity: controlled unitaries}\label{sec:controlled}

This section classifies the \DU{k} gates that are expressible as controlled unitaries, which covers all \DU{k} two-qutrit gates with $\mathcal{R}\leq 3$ as well as all \dDU{k>1} two-qubit gates. For both qubits and qutrits, we use a graphical approach to study the sequences $\mathcal{A}_j$ and $\tilde{\mathcal{A}}_j$. 

\subsection{Qutrits: $\mathcal R \leq 3$}\label{sec:hier:controlled}
A two-qutrit unitary gate with $\mathcal{R}\leq 3$ is locally equivalent to a controlled unitary~\cite{cohen2013,chenyu2014}. After exchanging sites, we obtain
\begin{equation}\label{eq:controlled}
    U = (a_1 \otimes a_2) \left[ \sum_i \ket{i} \bra{i} \otimes W_i \right] (b_1 \otimes b_2), \quad a_1,a_2,b_1,b_2 \in \rm{U}(3).
\end{equation}
Taking $u_1 = a_1^\dag$ and $u_2 = b_1$ in \autoref{hier:gauge} brings this into the form
\begin{equation}\label{eq:cUV}
     U  \longmapsto U = \sum_i \ket{i} \bra{i} \otimes V_i, \quad \mathrm{where} \quad V_i = b_1 a_2 W_i b_2 a_1.
\end{equation}

Defining $\Delta_{ab}=V_aV_b^\dagger$, substitution into~\autoref{hier:survive} and~\autoref{eq:phiU} yields
\begin{equation}
 \mathcal A_1=\spn\{\Delta_{ab}\},\qquad
 \mathcal A_{j+1}=\spn\{\Delta_{ab}: X_{ab}\ne0\text{ for some }X\in\mathcal A_j\},\qquad
 (\Phi_{U,1}(X))_{ab}=\tfrac13 X_{ab}\tr\Delta_{ab}.
 \label{hier:graph}
\end{equation}
Note that $\Delta_{aa} = \mathbbm{1}$, so $\Phi_{U,1}(\mathbbm{1}) = \mathbbm{1}$, as it must. 

Next, we associate a graph $G$ to the gate $U$ as follows. Vertices of $G$ correspond to computational basis states on the second qutrit, and two distinct vertices $\ket{i},\ket{j}$ are connected by an edge if there exists some $\Delta_{ab}$ with a nonzero $ij$ entry. Recalling that the opposite staircase [\autoref{eq:tildeDk}] uses $U^T$ in place of $U$, we analogously define the graph $\tilde{G}$ whose connectivity is determined by $\tilde{\Delta}_{ab} = (V^\dag_b V_a)^T$.

Each graph can take one of three forms: (1) the edge set is empty, (2) the graph contains a single edge, (3) the graph is complete.\footnote{To see why a graph with exactly two edges cannot appear, note that the absence of the edge $(12)$ from $G$ means that $\spn_a V_a^\dag e_1 \perp \spn_a V_a^\dag e_2$, so one of these two subspaces, say $\spn_a V_a^\dag e_2$, is one-dimensional. By unitarity, that subspace is then orthogonal to \textit{both} $\spn_a V_a^\dag e_0$ and $\spn_a V_a^\dag e_1$, making 2 an isolated vertex.}

We first consider the graph $G$ and discuss the three possible graphs in turn. In all three cases, since 

\begin{equation}
\Delta_{ab} = \Delta_{a0}\Delta_{b0}^\dag, \quad V_a = \Delta_{a0} V_0
\end{equation}
and $\Delta_{00}=\mathbbm{1}$ is fixed by unitarity, the only degrees of freedom are the unitaries $\Delta_{10}$, $\Delta_{20}$, and $V_0$. The forms of $\Delta_{10}$ and $\Delta_{20}$ will be constrained by the connectivity of $G$ and requiring that $D_k$ vanishes for some $k$. $V_0$ will determine the level $\tilde{k}$ of the opposite orientation. The Schmidt rank $\mathcal{R}$ is
\begin{equation}
    \mathcal R = \dim \spn\{V_0, V_1,V_2\} = \dim \spn\{\mathbbm{1}, \Delta_{10},\Delta_{20}\}.
\end{equation}

\begin{enumerate}
    \item \textbf{Edgeless:} In this case, all $\Delta_{ab}$ are diagonal, so every $X \in \mathcal{A}_1$ is diagonal. By \autoref{hier:graph}, this means $\mathcal{A}_j = \C \mathbbm{1}$ for $j\geq 2$, so $D_3 =0$ by \autoref{hier:obs1}.
    
    To ensure $\Delta_{ab}$ is diagonal for all $a,b$, it suffices to impose that $\Delta_{10},\Delta_{20}$ are diagonal. If both are proportional to the identity, then $\mathcal{A}_1 = \C\mathbbm{1}$ and the defect already vanishes at level 2; this is the case of product gates, for which $\mathcal{R}=1$. Otherwise, $U$ passes the defect test at exactly $k=3$, and can have Schmidt rank $2$ or $3$.
    \item \textbf{Single edge:} Taking the edge to be 01 without loss of generality, all $\Delta_{ab}$ are block diagonal on the blocks $(0,1)\oplus 2$. This has two consequences: \autoref{hier:graph} implies
    \begin{equation}
        \mathcal{A}_2 = \spn\{\mathbbm{1}, \Delta_{01}, \Delta_{10}\}, 
    \end{equation}
    and unitarity of $\Delta_{ab}$ implies that $|(\Delta_{ab})_{22}|=1$.

    We first show that $D_2 \neq 0$. Indeed, if \autoref{hier:obs2} is satisfied at $k=2$, then 
    \begin{equation}
        (\Delta_{ab})_{ii} = \frac{1}{3} \tr \Delta_{ab} = (\Delta_{ab})_{22} \, \forall i \Rightarrow \Delta_{ab} = e^{i\theta_{ab}} \mathbbm{1},
    \end{equation}
   where the second implication follows again from unitarity of $\Delta_{ab}$. All diagonal $\Delta_{ab}$  contradicts the fact that $G$ has an edge.

   Otherwise, if $\Delta_{10}$ is scalar, then $\mathcal{A}_2 = \C \mathbbm{1}$ and $D_3 = 0$.  If $\Delta_{10}$ is nonscalar but diagonal, then $D_3 \neq 0$ but $\mathcal{A}_3 = \C \mathbbm{1}$, so $D_4 = 0$. Finally, if $\Delta_{10}$ is not diagonal, then $\mathcal{A}_3 = \mathcal{A}_2$ and $D_k\neq 0$ for all finite $k$. 

   Thus, to completely parametrize the finite $D_k=0$ members of this class, choose a unitary matrix $V_0$, a diagonal unitary $\Delta_{10}$, and a block diagonal unitary $\Delta_{20}$ whose two-dimensional block is not itself diagonal. The corresponding two-qutrit unitary $U$ has Schmidt rank $\mathcal{R}=2$ when $\Delta_{10}$ is scalar, and $\mathcal{R}=3$ otherwise.
   \item \textbf{Complete graph:} From~\autoref{hier:graph}, $\mathcal A_2=\mathcal A_1$, so either the gate is outside the finite hierarchy, or $D_2 = 0$. The latter holds if and only if $\Delta_{a\neq b}$ has all zeroes on the diagonal.
Consequently,
\begin{equation}
 \tr(V_a^\dagger V_b)=\tr\Delta_{ba}=3\delta_{ab}.
\end{equation}
Thus $V_a/\sqrt3$ are Hilbert--Schmidt orthonormal, so~\autoref{eq:cUV} is already a Schmidt decomposition, with $\mathcal{R} = 3$ and $s_n = \sqrt{3}$.

To parametrize this class, note that a zero-diagonal qutrit unitary is a phased three-cycle, that is, a cyclic permutation gate with arbitrary phases on its nonzero entries. To wit: two distinct rows can overlap on at most one nonzero column. Because the rows are orthogonal, their supports must be disjoint. Thus, each row contains one nonzero entry. Since the diagonals are zero, the only remaining possibilities are the two three-cycle permutations, with arbitrary phases on the entries. 
$\Delta_{10}$ and $\Delta_{20}$ must be phased three-cycles
in opposite directions: cycles in the same direction would make
$\Delta_{12}=\Delta_{10}\Delta_{20}^\dagger$ diagonal.
\end{enumerate}
Now fix $\Delta_{10}, \Delta_{20}$ and consider the graph $\tilde{G}$. The identity 

\begin{equation}\label{eq:tildeDelta}
\tilde{\Delta}_{ab} = \left(V_0^\dag \Delta_{b0}^\dag \Delta_{a0} V_0\right)^T
\end{equation}
shows how the choice of $V_0$ influences the connectivity of $\tilde{G}$: in particular, it sets the orthonormal basis
\begin{equation}\label{eq:z-basis}
    \ket{z_j} = V_0 \ket{j}.
\end{equation}
in which the products $\Delta_{b0}^\dag \Delta_{a0}$ are evaluated. Our task now is to choose the columns of $V_0$ so that $\tilde{D}$ vanishes at some finite $\tilde{k}$.

\subsubsection{$G$ and $\tilde{G}$ both incomplete.} First, suppose that $G$ is incomplete, with at most the edge $01$. 
The matrices $\Delta_{10}$ and $\Delta_{20}$ are respectively
diagonal and block diagonal on $(0,1)\oplus2$. Now choose a label $\ell\in\{0,1,2\}$, and define column $\ell$ of $V_0$ such that $\ket{z_\ell}$ is a common normalized eigenvector of $\Delta_{10},\Delta_{20}$. (There is always at least one such common eigenvector, since $\ket{2}$ is an eigenvector of all $\Delta_{ab}$.) Let $c_0=1,c_1,c_2$ denote the associated eigenvalues for $\Delta_{00}=\mathbbm{1},\Delta{10},\Delta_{20}$ respectively. Note that $\ket{z_\ell}$ is also an eigenvector of $\Delta_{b0}^\dag \Delta_{a0}$ for all $a,b$, with eigenvalue $c_a / c_b$. For distinct $m,n,\ell$, we can therefore complete the eigenbasis of $\Delta_{n0}^\dag \Delta_{m0}$ with eigenvectors $\ket{z_m}, \ket{z_n}$, which fix the remaining two columns of $V_0$.

With this choice of columns,~\autoref{eq:tildeDelta} implies that $\ell$ is an isolated vertex of $\tilde{G}$. The only possible edge of $\tilde{G}$ is $mn$. If this edge is present, then since $\tilde{\Delta}_{mn}$ is diagonal for this choice of $V_0$, $\tilde{D}_{\tilde{k}}$ vanishes for a finite $\tilde{k}$: $\tilde{k}=3$ if $\tilde{\Delta}_{mn}$ is scalar, and $\tilde{k}=4$ otherwise. If this edge is absent, then $\tilde{G}$ first passes the defect test at $\tilde{k}=2$ if $U$ is a product gate, and otherwise at $\tilde{k}=3$.

This gives all admissible $V_0$ for which $\tilde G$ is incomplete.
Indeed, any such $V_0$ has a column at an isolated vertex $\ell$ that
is a common eigenvector of $\Delta_{10},\Delta_{20}$. Requiring $\tilde{D}$ to vanish at finite $\tilde{k}$ then requires $\tilde\Delta_{mn}$ to be diagonal, so its other
two columns are eigenvectors of
$\Delta_{n0}^\dagger\Delta_{m0}$. 

\subsubsection{$G$ incomplete, $\tilde{G}$ complete.} 
Next we exhaustively parametrize the gates for which $G$ is incomplete but $\tilde{G}$ is complete. Suppose $\Delta_{10}, \Delta_{20}$ satisfy
\begin{equation}
 \tr\Delta_{10}=0,
 \qquad
 \Delta_{10}\Delta_{20}\propto\mathbbm{1}.
 \label{eq:incomplete-G-complete-tildeG}
\end{equation}
From the second condition, we further deduce that $\Delta_{20} = c \Delta_{10}^\dag$, i.e. is diagonal, so this family occurs only when $G$ is edgeless.

When~\autoref{eq:incomplete-G-complete-tildeG} is satisfied, we can choose $V_0$ to be proportional to a \textit{complex Hadamard matrix}~\cite{banica2024}, i.e., in addition to being unitary, it satisfies
\begin{equation}
 |(V_0)_{ij}|=\frac1{\sqrt3}
 \qquad \forall \, i, j.\label{eq:chm}
\end{equation}
Tracelessness of $\Delta_{10}$ implies that $\Delta_{10}$ is not scalar, so $k=3$; together with \autoref{eq:chm}, it also implies $\tilde{\Delta}_{a\neq b}$ has zeroes on the diagonal, so referring to case 3 above, $\tilde{G}$ passes the test at the finite level $\tilde{k} = 2$. 

To prove that \autoref{eq:incomplete-G-complete-tildeG} and \autoref{eq:chm} are both necessary conditions for a finite-hierarchy family with $G$ incomplete and $\tilde{G}$ complete, suppose $\tilde G$ is complete and $\tilde{D}_2 = 0$. From case 3 above, $\tilde{\Delta}_{10}^T = V_0^\dagger\Delta_{10}V_0$ and $\tilde{\Delta}_{20}^T = V_0^\dagger\Delta_{20}V_0$ are phased three-cycles in opposite directions, whose product is therefore a diagonal matrix. Since vertex 2 is isolated in $G$, $V_0^\dag \ket{2}$ is a common eigenvector of $\tilde{\Delta}_{10}^T, \tilde{\Delta}_{20}^T$, and their product. This eigenvector has three nonzero components of equal modulus, from which we deduce that $\tilde{\Delta}_{10}^T \tilde{\Delta}_{20}^T$, and thus $\Delta_{10}\Delta_{20}$, is scalar. Tracelessness of $\Delta_{10}$ follows directly from tracelessness of $\tilde{\Delta}_{10}$ and \autoref{eq:tildeDelta}. This proves the necessity of~\autoref{eq:incomplete-G-complete-tildeG}.

Since $\tilde{D}_2 = 0$, $V_0^\dag \Delta_{10} V_0$ has zeroes on the diagonals; together with $\Delta_{10}$ being diagonal, this gives
\begin{equation}\label{eq:diag}
 \sum_{i=0}^2(\Delta_{10})_{ii}|(V_0)_{ij}|^2=0
 \qquad \forall \, j.
\end{equation}
A few lines of algebra show that the diagonal entries of $\Delta_{10}$ are proportional to $1,\omega,\omega^2$ in some order, which, substituted into the above equation, gives $|(V_0)_{ij}| = 1/\sqrt{3}$. This proves necessity of~\autoref{eq:chm}.

Replacing $U$ with $U^T$ exchanges the role of $G$ and $\tilde{G}$, covering the case of complete $G$ and incomplete $\tilde{G}$. This leaves the case where both $G$ and $\tilde{G}$ are complete.

\subsubsection{Both $G$ and $\tilde{G}$ complete}

If $G$ is complete and $U$ passes at finite $k$, $\Delta_{10},\Delta_{20}$ are phased three-cycles in opposite directions, whose product is diagonal. The construction of $V_0$ depends
on whether that product is scalar.

\emph{Nonscalar product.}
If $\Delta_{10}\Delta_{20}$ is nonscalar, choose any phased permutation matrix
$V_0$. Each product $\Delta_{b0}^\dagger\Delta_{a0}$
with $a\ne b$ is also a phased three-cycle.
Conjugation by a phased permutation matrix preserves zero diagonals, so
every $\tilde\Delta_{a\neq b}$ has zero diagonal. Thus $\tilde G$ is complete and $\tilde k=2$, as desired.

To prove that $V_0$ must be a phased permutation matrix, we first reuse the argument from the case above that $\tilde{G}$ complete and $\tilde{D}_2=0$ implies $\tilde{\Delta}_{10}^T$ and $\tilde{\Delta}_{20}^T$ are phased three-cycles in opposite directions, whose product is diagonal. Since $\Delta_{10}\Delta_{20}$ is nonscalar, $\tilde{\Delta}_{10}^T \tilde{\Delta}_{20}^T = V_0^\dag \Delta_{10} \Delta_{20} V_0$ is likewise nonscalar. A nonscalar diagonal $3\times3$ matrix has
at least one unique eigenvalue, so the corresponding column of $V_0$ has a single nonzero entry, i.e., is a coordinate vector up to a phase. Since
\begin{equation}
 \Delta_{10}V_0
 =V_0\bigl(V_0^\dagger\Delta_{10}V_0\bigr),
\end{equation}
$\Delta_{10}$ cyclically permutes the columns of $V_0$, up to
phases. It also cycles coordinate vectors, so the other two
columns must be coordinate vectors as well. Hence $V_0$ is a phased permutation matrix.

\emph{Scalar product.}
If $\Delta_{10}\Delta_{20}$ is scalar, let the columns of $H$
be an orthonormal eigenbasis of the fixed matrix $\Delta_{10}$,
ordered so that
\begin{equation}
 \Delta_{10}=\alpha_1H\mathsf ZH^\dagger, \qquad
 \Delta_{20}=\alpha_2H\mathsf Z^2H^\dagger, \qquad |\alpha_1|=|\alpha_2|=1. \label{eq:both-complete}
\end{equation}
Each eigenvector of a phased three-cycle matrix has three nonzero components of equal modulus, so $H$
is a complex Hadamard matrix. Now choose a complex Hadamard $L$ and set $V_0 = H L$, so 
\begin{equation}
V_a=\alpha_aH\mathsf Z^aL,
 \qquad \alpha_0=1.
\end{equation}
To prove that $L$ must be a complex Hadamard matrix, write an arbitrary unitary $V_0$ as $H L$. From \autoref{eq:tildeDelta} and \autoref{eq:both-complete}, we obtain
\begin{equation}
 \tilde\Delta_{ab}
 =\alpha_a\alpha_b^*
   \left(L^\dagger\mathsf Z^{a-b}L\right)^T.
\end{equation}
$\tilde{\Delta}_{ab}$ has zero diagonal, so applying an identical argument to that used in~\autoref{eq:diag} with $\mathsf Z$ or $\mathsf Z^2$ in place of $\Delta_{01}$ and $L$ in place of $V_0$ shows that $L$ is proportional to a complex Hadamard matrix.

In summary, $\mathcal{R}=1$ leads to $(k,\tilde{k})=(2,2)$, $\mathcal{R}=2$ leads to $(k,\tilde{k})=(3,3)$, and $\mathcal{R}=3$ admits the combinations $(2,2),(2,3),(3,2),(3,3),(3,4),(4,3),(4,4)$.

\subsection{Qubits}\label{sec:qubits}

Before proceeding to ranks $\mathcal{R}\geq 4$ for qutrits, we use the tools already developed in this section to prove \autoref{prop:qubits}.

\begin{proof}[Proof of \autoref{prop:qubits}]
The Schmidt rank of unitary two-qubit gates is restricted to $\mathcal{R}=1,2,4$~\cite{Dur2002}. As noted above, gates with $\mathcal{R}=4$ are either DU or do not belong to the finite hierarchy. Gates with $\mathcal{R}=1$, i.e. product gates, belong to \dDU{2}. This leaves gates with $\mathcal{R}=2$, which by Ref.~\cite{cohen2013} are controlled unitaries. The gate $U$ can be brought into the form of~\autoref{eq:cUV}, where $V_0, V_1$ are now elements of $\mathrm{U}(2)$. Diagonalizing $\Delta_{01}$ yields
\begin{equation}\label{eq:Delta01}
    V_0 V_1^\dag = e^{i\phi} v e^{2 i J \sigma_z} v^\dag, \quad 0 < J \leq \pi/4, \quad v \in \U(2).
\end{equation}
Defining $u = e^{-i J \sigma_z} v^\dag V_0$, we obtain
\begin{equation}
    V_0 = v e^{i J \sigma_z} u, \qquad V_1 = e^{-i\phi} v e^{-i J \sigma_z} u,
\end{equation}
so that
\begin{equation}\label{eq:myU}
U = (d \otimes v) e^{i J \sigma_z \otimes \sigma_z} (\mathbbm{1} \otimes u) \simeq (u d \otimes v) e^{i J \sigma_z \otimes \sigma_z},
\end{equation}
where $d = \diag(1, e^{-i\phi})$ and we have used the residual freedom of~\autoref{hier:gauge} to obtain the final form.

In the graphical approach of the previous subsection, $G, \tilde{G}$ are now two-vertex graphs that are either edgeless or complete. We find
\begin{equation}
    \mathcal{A}_1 = \spn\{\mathbbm{1}, v \mathsf \sigma_z v^\dag\}, \qquad \tilde{\mathcal{A}}_1 = \spn\{\mathbbm{1}, u^T \sigma_z u^*\}.
\end{equation}
First suppose $\Delta_{01}$ contains off-diagonal entries. Then $G$ is complete, so if $U$ falls inside the finite hierarchy, $D_2=0$. Using the complete graph criterion, $\Delta_{01}$ must have zero diagonals, which forces $J=\pi/4$ and requires $v$ to be proportional to a complex Hadamard matrix. The same reasoning holds for a complete graph $\tilde{G}$, with $u$ in place of $v$. 

Otherwise, $\Delta_{01}$ is diagonal. This requires $v$ to be a phased permutation matrix. Since $J>0$, $\Delta_{01}$ is not scalar, so the chain of $\mathcal{A}_j$ terminates exactly at $\mathcal{A}_2 = \C \mathbbm{1}$, placing $U$ in \dDU{3,\cdot}. Similarly, $U \in \dDU{\cdot,3}$ if and only if $u$ is a phased permutation matrix. 

This proves that there are no gates in the finite hierarchy beyond $k=3,\tilde{k}=3$. \end{proof}
This analysis connects to the previously derived parametrization of \dDU{2} and \dDU{3} two-qubit gates in Ref.~\cite{yu2024} as follows. Ref.~\cite{yu2024} impose the following form, up to a global phase and gauge transformations:
\begin{equation}
    U = (v_1\otimes v_2) e^{i J \sigma_z \otimes \sigma_z}, \qquad 0 \leq J \leq \pi/2, \quad v_1, v_2 \in \mathrm{SU}(2),
\end{equation}
which matches~\autoref{eq:myU} upon identifying $v_1 = ud, v_2 = v$. They derive the following constraints on $v_1, v_2, J$ (setting aside product gates, which immediately belong to \dDU{2}):
\begin{itemize}
    \item If $J=\pi/4$ and $v_1, v_2$ are both proportional to complex Hadamard gates, then $U \in \dDU{2}$. 
    \item If $v_1$ and $v_2$ are both phased permutation gates\footnote{Ref.~\cite{yu2024} allows $v_1,v_2$ either be diagonal, or of the form $v_i = \cos\phi\sigma_x + \sin\phi \sigma_y$; together, these two possibilities are precisely permutation gates with arbitrary phases.}, $U \in \dDU{3}$ for any $J$.
\end{itemize}
Though not written explicitly in their classification, gates with a $J=\pi/4$ core, dressed with one phased permutation gate and one complex Hadamard gate also belong to \dDU{3}; more precisely, we would classify them as \dDU{2,3} or \dDU{3,2}.

\section{Generalized dual unitarity: spectators at $k=4,5$}\label{sec:spectators}
Returning to qutrits, this section completes the proof of \autoref{prop:hier}: we classify \dDU{k} gates with $\mathcal{R} = 4,5$, which enter the hierarchy at $k=4,5$, and prove $\dDU{k}=\emptyset$ for $k > 5$. We first prove that each qutrit has a one-dimensional \textit{spectator} sector,
and then determine the gates for which both staircase defects vanish
at finite levels.

\subsection{Spectator qutrits for $\mathcal{R}=4,5$}\label{sec:hier:block}
The key step in classifying gates at higher levels is to study the operator Schmidt subspaces $E_1, E_2$ on the first and second qutrit, defined in~\autoref{sec:hier:rank}. We prove the following:
\begin{proposition}[Spectators on both operator Schmidt subspaces]\label{prop:spect} For a two-qutrit gate $U$ in the finite \DU{k} hierarchy with operator Schmidt subspaces $E_1, E_2$ of dimension 4 or 5, there exist unitary rotations $a_1,b_1,a_2, b_2\in \mathrm{U}(3)$ such that
\begin{equation}
    a_1^\dag E_1 b_1 \subseteq \C \oplus M_2, \qquad a_2^\dag E_2 b_2 \subseteq \C \oplus M_2.
\end{equation}
\end{proposition}
We call a matrix subspace $E \subseteq M_3$ that is unitary equivalent to a subspace of $\C \oplus M_2$ \textit{block diagonalizable} and refer to the one-dimensional sector as the \textit{spectator}. The proof that this property holds separately for both operator Schmidt subspaces proceeds in three steps, proven below.

\begin{enumerate}
 \item An operator Schmidt subspace of dimension 5 is block diagonalizable. An operator Schmidt subspace of dimension 4 is either block diagonalizable, or at least one of $\mathcal{N}_1$, $\tilde{\mathcal{N}}_1$ is one-dimensional. \label{step:1}
 \item For a finite \DU{k} gate with $\mathcal{R}=4$, at least one of $E_1, E_2$ is block diagonalizable.\label{step:2}
 \item No gate entering the hierarchy at $k>1$ with $\mathcal{R}=4$ has exactly one block diagonalizable operator Schmidt subspace.\label{step:3}
\end{enumerate}

The proofs of each of these steps will repeatedly use the following elementary lemma.
\begin{lemma}\label{lem:line}
If $E_i \ket{v} \subseteq \C \ket{u}$ for normalized $\ket{u}, \ket{v}$, then $E_i$ is block diagonalizable.
\end{lemma}
\begin{proof}
Let $\Pi_v = \ket{v}\bra{v}$. The unital, trace-preserving map $\Phi_{U,i}$ defined in~\autoref{eq:phiU} satisfies
\begin{equation}\label{eq:spectator}
    \Phi_{U,i}(\Pi_v) = \Pi_u, \qquad \Phi_{U,i}(\mathbbm{1}-\Pi_v) = \mathbbm{1}-\Pi_u.
\end{equation} 
The latter identity implies that every matrix in $E_i$
also maps the orthogonal complement of $\ket{v}$ to the orthogonal complement of $\ket{u}$. This gives rise to a block decomposition of the channel $\Phi_{U,i}$ by applying a unitary rotation on the input that maps $\ket{v}$ to $\ket{0}$, and a unitary rotation on the output mapping $\ket{u}$ to $\ket{0}$. In this basis, the $A_n$ (for $i=1$) or $B_n$ (for $i=2$) are block diagonal, and thus so is $E_i$.
\end{proof}
The same argument applies to $E_i^\dagger$ using
$\Phi_{U,i}^\dagger$. A block decomposition of
$E_i^\dagger$ gives one of $E_i$ by taking adjoints.

\subsubsection{Step 1}
\autoref{step:1} is stated more formally as
 \begin{lemma}\label{lem:spect-local}
Suppose that both $E_iE_i^\dag$ and $E_i^\dag E_i$ are proper
subspaces of $M_3$. If $\dim E_i=5$, then $E_i$ is block diagonalizable. If $\dim E_i=4$ and $E_i$ is not block diagonalizable, then at least
one of $(E_iE_i^\dag)^\perp$ and $(E_i^\dag E_i)^\perp$ is
one-dimensional.
\end{lemma}

\begin{proof}
It suffices to prove the lemma for $E_2$, since site exchange will recover the result for $E_1$. 

From the proof of~\autoref{lem:rank}, we can choose nonzero Hermitian, traceless
$X\in \mathcal{N}_1$ and
$Y\in \tilde{\mathcal{N}}_1^T$, and since $\dim E_2 \geq 4$, both $X$ and $Y$ are singular. By \autoref{eq:N1},
\begin{equation}\label{eq:trace}
 \tr(B^\dagger XC)=\tr(B^\dagger CY)=0
 \qquad(B,C\in E_2).
\end{equation}

$X$ and $Y$ can be rescaled to have eigenvalues $1,-1,0$. Letting $\ket{v_+}, \ket{v_-},\ket{n_Y}$ denote an eigenbasis for $Y$, there is a fixed unitary $W$ that satisfies $B \ket{v_-} = W B \ket{v_+}$ for all $B \in E_2$. Every $B \in E_2$ can be written in the eigenbasis of $Y$ as \[ B = B \ket{v_+}\bra{v_+} + W B \ket{v_+} \bra{v_-} + B \ket{n_Y}\bra{n_Y}.\]

Consider the map $\pi_0(B) = B\ket{v_+}$ as defined in~\autoref{eq:piplus}. Its kernel consists of matrices in $E_2$ of the form $\ket{z}\bra{n_Y}$, and has dimension 
\begin{equation}\label{eq:pip}
    \dim\ker \pi_+ = \mathcal{R} - \dim(E_2 \ket{v_+}) \geq \mathcal{R} - 3.
\end{equation}

Our first goal is to prove that if (a)  $\dim E_2=5$, or  (b) $\dim E_2=4$ and
$\ket{n_X}\bra{n_Y}\notin E_2$, then this inequality is saturated, i.e., $E_2\ket{v_+}$ spans all of $\C^3$. Indeed, in either case, $\ker \pi_+$ contains a matrix with $\ket{z_0}$ not parallel to $\ket{n_X}$. For any other element $\ket{z}\bra{n_Y}$ in the kernel,  substituting into~\autoref{eq:trace} yields $\bra{z_0} X \ket{z}=0$, so that every allowed $\ket{z}$ lies inside the two-dimensional plane $(X z_0)^\perp = \spn\{z_0, n_X\}$. This proves that in case (a), $\dim\ker \pi_+ = 2$, and in case (b), since $\ket{n_X}\bra{n_Y} \notin E_2$ by construction, $\dim \ker \pi_+ = 1$.

Having proven that $\ket{b} := B \ket{v_+}$ ranges over $\C^3$, we arrive at two implications. First, from~\autoref{eq:trace}, 
\begin{equation}
\bra{b}X+W^\dagger XW\ket{b'}=0 \, \forall \, \ket{b},\ket{b'} \in \C^3 \quad\Longrightarrow\quad W^\dagger XW=-X.
\end{equation}
This allows us to write $W = a\ket{v_+}\bra{v_-} + b \ket{v_-}\bra{v_+} + \lambda\ket{n_X}\bra{n_X}$, so the eigenvalues of $W$ are $\mu,-\mu,\lambda$, where $|\mu|=|\lambda|=1$. 

Second, the state $\rho=\Phi_{U,2}(\Pi_{v_+})$ is positive definite. Since $\Phi_{U,2}$ is trace preserving, we also obtain  
\begin{equation}
 0=\tr\Phi_{U,2}(\ket{v_+}\bra{v_-})
   =\tr(\rho W^\dagger).
\end{equation}
Writing this in the eigenbasis of $W$ gives $\lambda=\pm \mu$, so $\mathbbm{1}-\lambda^*W$ is a rank one projector, call it $\Pi_w$. Every $B \in W_2$ maps the input vector $\ket{r}=(\ket{v_+} + \lambda^* \ket{v_-})/\sqrt{2}$ to a line,
\begin{equation}
B \ket{r} = \sqrt{2}\Pi_w B \ket{v_+},
\end{equation}
so $E_2$ is block diagonalizable by~\autoref{lem:line}.

This proves that $E_2$ is block diagonalizable if $\mathcal{R}=5$. If $\mathcal{R}=4$ and $E_2$ is \textit{not} block diagonalizable, $\ket{n_X}\bra{n_Y} \in E_2$ for all $X \in \mathcal{N}_1, Y \in \tilde{\mathcal{N}}_1^T$.

In the latter case, let $\mathcal V = \spn \{\ket{n_X}\}, \tilde{\mathcal V} = \spn \{\ket{n_Y}\}$. Linearity implies $\mathcal{V} \tilde{\mathcal {V}}^\dag \subseteq E_2$. At least one of $\mathcal{V},\tilde{\mathcal{V}}$ is one-dimensional, say $\mathcal V$.\footnote{Neither $\mathcal{V}$ nor $\tilde{\mathcal{V}}$ can be three-dimensional, since that would make
$E_2E_2^\dagger$ or $E_2^\dagger E_2$ equal to $M_3$. If both were two-dimensional, then a normalized $\ket{w} \in \tilde{\mathcal{V}}^\perp$ would be annihilated by $E_2=\mathcal V(\tilde{\mathcal V})^\dagger$, giving $\Phi_{U,2}(\Pi_w)=0$ in contradiction to trace preservation.} Then, if $\dim\mathcal N_1\ge2$, two independent Hermitian
elements of $\mathcal{N}_1$ act as traceless $2\times2$ matrices on
$\mathcal V^\perp$. We can choose a basis in which their span contains $\ket{1}\bra{2}$, so that $\bra1BC^\dagger\ket2=0$ for all
$B,C\in E_2$. This means that the states $\Phi_{U,2}^\dagger(\Pi_1)$ and
$\Phi_{U,2}^\dagger(\Pi_2)$ have orthogonal column
spaces, so one of these states is pure, and can be used as the spectator for a block decomposition of $E_2$.  This contradiction proves $\dim\mathcal N_1=1$. If instead $\tilde{\mathcal{V}}$ is one-dimensional, the same argument leads to $\dim\tilde{\mathcal{N}}_1=1$.
\end{proof}

\subsubsection{Step 2}
\begin{figure}[htbp]
\centering
\begin{tikzpicture}[x=0.45cm,y=0.45cm,font=\small]
\newcommand{\rgrid}[3]{%
 \foreach \r/\c in {#2}{\fill[#3] ({#1+\c},-\r) rectangle ++(1,-1);}
 \draw[black!25,line width=.3pt,step=1] (#1,-3) grid ++(3,3);
 \draw[black!70,line width=.6pt] (#1,0) rectangle ++(3,-3);
 \foreach \k in {0,1,2}{\node[font=\footnotesize] at ({#1+\k+.5},.45) {$\ket{\k}$};
  \node[anchor=east,font=\footnotesize] at ({#1-.1},{-\k-.5}) {$\bra{\k}$};}}
\rgrid{0}{0/0,0/1}{yellow!45}
\node at (1.5,-3.75) {$\ket{a}\mathcal W^\dagger$};
\rgrid{7}{0/0,1/0}{orange!35}
\node at (8.5,-3.75) {$\mathcal W'\bra{b}$};
\end{tikzpicture}
\caption{A row rectangle $v\mathcal W^\dagger$ (left) and a column
rectangle $\mathcal W'b^\dagger$ (right), in bases with $v=b=e_0$
and $\mathcal W=\mathcal W'=\spn(e_0,e_1)$.
The shaded entries specify the support of matrices in each subspace.}
\label{fig:rect}
\end{figure}
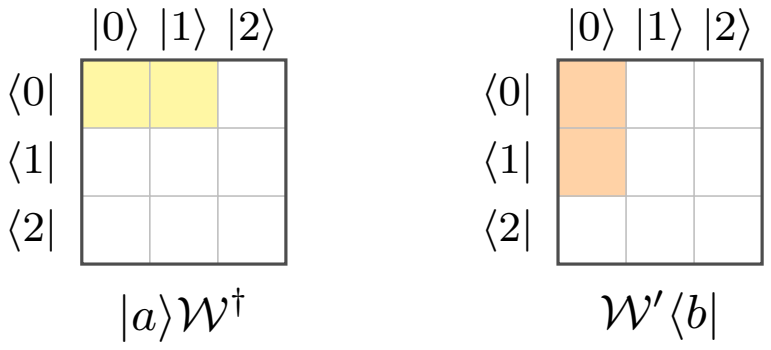

To prove~\autoref{step:2}, we define, for a plane $\mathcal{W}$, the \textit{row rectangle} $\ket{a} \mathcal{W}^\dag = \{\ket{a} \bra{w} \, : \, \ket{w} \in \mathcal{W}\}$ and the \textit{column rectangle} $\mathcal{W} \bra{a}$, illustrated in~\autoref{fig:rect}.

\begin{lemma}\label{lem:rect-split}
If $\dim E_i=4$ and $E_i$ contains a row rectangle
$\ket{a}\mathcal W^\dagger$ and a column rectangle
$\mathcal W'\bra{b}$, then $E_i$ is block diagonalizable.
\end{lemma}

\begin{proof}
If the rectangles are non-intersecting, their sum (of dimension 4) is equal to $E_i$. Therefore, every matrix $B \in E_i$ can be written as $\ket{a}\bra{w} + \ket{w'}\bra{b} \in E_i$ for some $w \in \mathcal{W}, w' \in \mathcal{W'}$. Then
\begin{equation}
    \Phi_{U,i}(\mathbbm{1} - \Pi_b) = c \Pi_a.
\end{equation}
The prefactor $c=2$ is fixed by $\tr \Phi_{U,i}(\mathbbm{1}-\Pi_b) = \tr(\mathbbm{1}-\Pi_b) = 2$. On the other hand, $\Phi_{U,i}(\mathbbm{1} - \Pi_b) \leq \Phi_{U,i}(\mathbbm{1}) = \mathbbm{1}$ imposes $c\leq 1$, a contradiction. 

Therefore, the rectangles intersect. Their intersection is the one-dimensional subspace $\C \ket{a}\bra{b}$,
with $b\in\mathcal W$ and $a\in\mathcal W'$, and their three-dimensional sum annihilates $\mathcal{W}^\perp$. Every $B \in E_i$ admits the decomposition
\begin{equation}
    B = \ket{a}\bra{w} + \ket{w'}\bra{b} + c_BT, \quad w \in \mathcal{W}, w' \in \mathcal{W}'
\end{equation}
for a fixed matrix $T$, and maps every $\ket{v} \in \mathcal{W}^\perp$ to $c_B T \ket{v}$. We can then invoke~\autoref{lem:line}, proving that $E_i$ is block diagonalizable.
\end{proof}

The next two lemmas give sufficient conditions for $E_i$ to contain a row and column rectangle, respectively. 
\begin{lemma}\label{lem:rect-row}
Suppose $\mathcal R=4$, $D_k=0$ for finite $k$, and $\mathcal N_1=\C X$.
Then $\dim\mathcal N_2=2$, and for a normalized $v$ and
$\mathcal W=(\ker X)^\perp$,
\begin{equation}
 \mathcal M(\mathcal N_2)=\C(X\otimes\Pi_v), \qquad 
\ket{v^*}\mathcal W^\dagger\subseteq E_1.
 \label{hier:rectangle}
\end{equation}
\end{lemma}

\begin{proof}
As in the proof of~\autoref{lem:rank}, $X$ is traceless and singular, and can be chosen to be Hermitian with eigenvalues $1,-1,0$.

If $\mathcal{N}_2 = \mathcal{N}_1$, then $D_2=0$, which implies, via~\autoref{hier:test1}, that  $D_1=X\otimes Z$ with $Z$ Hermitian. Then, in the eigenbasis of $X$,
\begin{equation}
 (U^R)^\dagger U^R
 =\operatorname{diag}(\mathbbm{1}+3Z,\mathbbm{1}-3Z,\mathbbm{1}).
\end{equation}
Then $(U^R)^\dag U^R$, and in turn $U^R$, has rank $\geq 6$, which contradicts $\mathcal{R}=4$.

So $\mathcal{N}_2 \neq \mathcal{N}_1$. For Hermitian $X'\in\mathcal N_2 \setminus \mathcal{N}_1$, write
$\mathcal M(X')=X\otimes Z'$ with $Z'$ Hermitian. From \[ \rank(X) \rank(Z') = \rank\mathcal{M}(X') \leq \rank U^R = 4,\] we obtain $\rank Z' \leq 2$. If the inequality were saturated, then the column space of $\mathcal M (X')$, which lies in $\mathcal W \otimes \C^3$, must match the column space of $(U^R)^\dag U^R$. That would imply, for $\ket{x} \in \ker X$,
\begin{equation}
    \bra{x} \tr_2 \left[(U^R)^\dag U^R\right] \ket{x} = 0,
\end{equation}
contradicting the fact that, by unitarity of $U$, $\tr_2 \left[(U^R)^\dag U^R\right] = 3\mathbbm{1}$.

$Z'=0$ implies $X'=0 \in \mathcal{N}_1$, so $\rank Z'=1$ for every Hermitian $X'\in \mathcal{N}_2 \setminus \mathcal{N}_1$. Since two nonzero Hermitian rank-one matrices with different
column spaces have a rank-two sum, all such $Z'$  must share a column space, $\C \ket{v}$, by linearity, yielding the first equality of~\autoref{hier:rectangle}. This also implies
\begin{equation}
    \dim \mathcal{N}_2 = \dim \mathcal{N}_1 + \dim \mathcal{M}(\mathcal{N}_2) = 2.
\end{equation}

We have established that the column space of $\mathcal M(X')$ is $\mathcal{W} \otimes \C\ket{v}$. This is contained in the column space of $(U^R)^\dag U^R$, which is $\spn\{\Ket{A_n^\dagger}\}$, the vectorization of $E_1^\dag$. Undoing the vectorization yields 
$\ket{w} \bra{v^*}\in E_1^\dagger$, and taking adjoints gives $\ket{v^*} \bra{w}\in E_1$.
\end{proof}

\begin{lemma}\label{lem:rect-col}
Suppose $\mathcal{R}=4$, both $\mathcal{N}_1$ and $\tilde{\mathcal{N}}_1$ are nonzero, and $E_2$ is not block
diagonalizable. If $E_2$ contains a row rectangle
$\ket{a}\mathcal W^\dagger$, then $\dim\mathcal N_1=1$ and $E_1$
contains a column rectangle.
\end{lemma}

\begin{proof}
For Hermitian $X\in\mathcal N_1$, substituting
$C=\ket a\bra w$ into \autoref{eq:trace} gives
$E_2^\dagger X\ket a\subseteq\mathcal W^\perp$. Since $\mathcal W$ is a plane, $\mathcal W^\perp$ is one-dimensional, $\C \ket{u}$ for some normalized $\ket{u}$. If $X\ket{a} \neq 0$, then we can invoke~\autoref{lem:line} for $E_2^\dag$, with input state $\ket{v} = X\ket{a}/\|X\ket{a}\|$ and output state $\ket{u}$. This would make $E_2^\dag$, and thus $E_2$, block diagonalizable, a contradiction.

So $X\ket{a} = 0$. By the argument in the final paragraph of the proof of~\autoref{lem:spect-local}, $\dim \mathcal N_1 = 1$, so 
$\mathcal N_1=\C X$.

Using~\autoref{hier:gauge}, we can choose an output basis and
scale $X$ so that $\ket a=\ket0$ and
$X=\operatorname{diag}(0,1,-1)$. By the fixed-unitary argument from the proof of
\autoref{lem:spect-local}, applied to $E_2^\dagger$, there is a fixed unitary $W$
such that $B^\dagger\ket2=W B^\dagger\ket1$ for every
$B\in E_2$. We then diagonalize $W^\dag$ using an input rotation so that
\begin{equation}
 U=\sum_{ij}U_{ij}\otimes\ket i\bra j,\qquad
 U_{1j}=C_j,\qquad U_{2j}=\lambda_jC_j,
 \qquad |\lambda_j|=1.
\end{equation}
\autoref{lem:line} rules out $C_j=0$, which would give
$E_2\ket j\subseteq\C\ket0$, and forces all $\lambda_j$ to be distinct: for example,
$\lambda_0=\lambda_1=\lambda$ would give
$E_2^\dagger(\ket2-\lambda^*\ket1)
\subseteq\C\ket2$.

Unitarity gives
\begin{equation}
 \sum_jC_jC_j^\dagger=\mathbbm{1},\qquad
 \sum_j\lambda_jC_jC_j^\dagger=0.
\end{equation}
Since the phases are distinct, this leads to an invertible system of three linear equations, solved by $C_jC_j^\dagger=p_j\mathbbm{1}$ with $p_j>0$,
and $C_j=\sqrt{p_j}\,\widetilde C_j$ with
$\widetilde C_j$ unitary. Skipping some algebra, we arrive at $U_{0j}=c_jT\widetilde C_j$ with $T$ unitary.

Now consider the map $B\mapsto\bra1B$
on $E_2$. Arguing along similar lines as~\autoref{eq:pip}, 
this map has a two-dimensional image, so since $C_j=\sum_n s_n(B_n)_{1j}A_n$, we obtain
\begin{equation}
 F:=\spn\{\widetilde C_j\},\qquad
 \dim F=2,\qquad E_1=F\oplus TF,
\end{equation}
where the last equality follows from $E_1\subseteq F+TF$
and $\dim E_1=4$.

No pair of $\widetilde{C}_j$ can be proportional; if they were, $E_2$ would contain a column rectangle, and would be block diagonalizable by~\autoref{lem:rect-split}. We can then apply an argument from Ref.~\cite{cohen2013}\footnote{In short: We write $Z=\widetilde{C}_0^\dag \widetilde{C}_1$ as the solution to a quadratic equation (Eq. 18 of Ref.~\cite{cohen2013}). $Z$ has exactly two distinct eigenvalues, so there is a linear combination of $\widetilde{C}_0,\widetilde{C}_1$ of rank 1.} to find a rank-one matrix $A=\ket u\bra v\in F$.
Because $E_1=F\oplus TF$, the matrices $A$ and $TA$
are independent, and
\begin{equation}
 \spn\{\ket u,T\ket u\}\bra v\subseteq E_1
\end{equation}
is the required column rectangle.
\end{proof}

Lemmas~\ref{lem:spect-local}-- \ref{lem:rect-col} provide the ingredients for the proof of \autoref{step:2}, as follows. Suppose for contradiction that neither $E_1$ nor $E_2$ is block diagonalizable. By \autoref{lem:spect-local}, replacing $U$ with $U^T$ as needed, $\dim \mathcal{N}_1 = 1$, so $\mathcal{N}_1 = \C X$. \autoref{lem:rect-row} then implies that $E_1$ contains a row rectangle. Since $E_1$ is not block diagonalizable, applying~\autoref{lem:rect-col} to $SUS$ (which exchanges the role of $E_1, E_2$) implies that $E_2$ contains a column rectangle and $\dim \mathcal{N}_1[SUS] = 1$. Substituting back into~\autoref{lem:rect-row}, with $\tilde{D}_{\tilde{k}} = 0$ for finite $\tilde{k}$, implies that $E_2$ contains a row rectangle as well. By \autoref{lem:rect-split}, $E_2$ is block diagonalizable, a contradiction.

\subsubsection{Step 3}\label{sec:spect-step3}
Together, \autoref{step:1} and \autoref{step:2} imply that for finite \DU{k} gates with $\mathcal{R}=4$, either $E_1$ and $E_2$ are both block diagonalizable, or exactly one of them is. The final step is to rule out the latter possibility.

It suffices to consider the case where $E_1$ is block diagonalizable and $E_2$ is not. From~\autoref{lem:spect-local} (replacing $U$ with $U^T$ as needed), $\dim \mathcal{N}_1 = 1$, which in turn implies, by \autoref{lem:rect-row}, that $E_1$ contains a row rectangle.

Applying input and output rotations on the first qutrit using~\autoref{hier:gauge} brings $E_1$ to a subspace of $\C \oplus M_2$. Without any other constraints, $\C \oplus M_2$ has complex dimension 5, so since $\dim E_1 = 4$, we need to impose one complex constraint. We package this constraint into the form
\begin{equation}\label{eq:constraint}
 E_1=\{z\oplus C:\ \alpha z-\tr(H^\dagger C)=0\},
 \qquad (\alpha,H)\ne(0,0),
\end{equation}
where $\alpha \in \C$ and $H$ is a complex $2\times2$ matrix.

The row rectangle has no support on the spectator, i.e. $z=0$, which means that $H^\dag$ has a nontrivial kernel. Unitary imposes $H\neq 0$, so $\rank H = 1$. By additional rotations on the first qutrit and an overall rescaling, we can choose $H = \Pi_2$ and $\alpha\geq 0$ real, so solving the constraint in~\autoref{eq:constraint} gives
\begin{equation}
    E_1 = \spn\{\Pi_0 + \alpha \Pi_2, \Pi_1,\ket1\bra2,\ket2\bra1\}.
\end{equation}
Note that $E_1$ is closed under adjoints; therefore, it also contains a column rectangle. 

At this point, our gate $U$ has the Schmidt decomposition
\begin{equation}
U=\sum_n s_n(z_n\oplus C_n)\otimes B_n.
\end{equation}
Let $V_0 = \sum_n s_n z_n B_n$; we refer to this as the spectator block. This block is unitary, and from the constraint above, 
\begin{equation}\label{eq:UV0}
    (\bra{0}\otimes \mathbbm{1}) U (\ket{0} \otimes \mathbbm{1}) = V_0, \qquad (\bra{2} \otimes \mathbbm{1}) U (\ket{2} \otimes \mathbbm{1}) = \alpha V_0.
\end{equation}
The block form of $E_1$, together with unitarity of $U$, yields, in the orthogonal basis of $E_1$,
\begin{equation}
U(\mathbbm{1}\otimes V_0^\dag) = (\Pi_0 + \alpha \Pi_2)\otimes \mathbbm{1} - \alpha \Pi_1 \otimes \Psi_1 \Psi_2 + \sqrt{1-\alpha^2} \ket{1}\bra{2} \otimes \Psi_1 + \sqrt{1-\alpha^2} \ket{2}\bra{1} \otimes \Psi_2, \qquad \Psi_1,\Psi_2\in\U(3).
 \label{hier:mixed}
\end{equation}
The condition $0<\alpha<1$ is required to attain Schmidt rank 4. \autoref{hier:mixed} gives \begin{equation}
E_2 V_0^\dag = \spn\{\mathbbm{1},\Psi_1,\Psi_2,\Psi_{1}\Psi_2\}\label{eq:E2V0}
\end{equation}
$E_2$ is block diagonalizable if and only if $E_2 V_0^\dag$ is, so going forward we implicitly substitute $U \mapsto U(\mathbbm{1}\otimes V_0^\dag)$. This leaves $\mathcal{M}(Y)$ unchanged. 

By \autoref{lem:rect-row}, $\dim\mathcal N_2=2$ and
$\mathcal M(\mathcal N_2)=\C(X\otimes\Pi_v)$. Any element of the column rectangle, $\ket{w}\bra{v^*}$ where $w \in (\ker X)^\perp$, lies inside the active block and has zero $22$ entry, so $\ket v=\ket1$ up to phase and
$\ker X=\C\ket0$.

Recall the expression for the channel $\mathcal{M}$ in terms of the Schmidt operators $A_n, B_n$. The same expression holds for any product decomposition of $U$, even if the $A_n, B_n$ do not form orthogonal bases. In the present case, we take
\begin{subequations}
\begin{align}\label{eq:AB}
    \Ket{A_0^\dag} &= \ket{00} + \alpha \ket{22}, \Ket{A_1^\dag} = \ket{11}, \Ket{A_2^\dag} = \ket{21}, \Ket{A_3^\dag} = \ket{12} \\
    B_0 &= \mathbbm{1}, B_1 = -\alpha \Psi_1 \Psi_2, B_2 = \sqrt{1-\alpha^2} \Psi_1, B_3 = \sqrt{1-\alpha^2} \Psi_2
\end{align}
\end{subequations}
Letting $h_{mn}(Y) = \tr(B_m^\dag Y B_n)$,
\begin{equation}\label{eq:M-h}
    \mathcal{M}(Y) = \sum_{m,n=0}^3 h_{mn}(Y) \Ket{A_m^\dag} \bra{A_n^\dag}, \qquad \mathcal{M}_{ab}(Y) = (\mathbbm{1} \otimes \bra{a}) \mathcal{M}(Y) (\mathbbm{1} \otimes \ket{b}).
\end{equation}
In particular, the diagonal entries satisfy
\begin{equation}
 (h_{00},h_{11},h_{22},h_{33})
 =\tr(Y)(1,\alpha^2,1-\alpha^2,1-\alpha^2).
\end{equation}
For traceless $Y$, therefore, $h_{nn}$ vanishes.
Taking $Y\in\mathcal N_2\setminus\mathcal N_1$ and comparing
with $\mathcal M(Y)\propto X\otimes\Pi_1$ gives
$X\in\mathcal O:=\spn\{\ket1\bra2,\ket2\bra1\}$.

This leaves two possibilities, which both lead to contradictions.
\begin{enumerate}
\item \emph{$\mathcal N_2\ne\mathcal O$.}
From~\autoref{eq:AB} and~\autoref{eq:M-h}, we read off, for Hermitian $Y\in\mathcal N_3$,
\begin{equation}
 \mathcal M_{01}(Y)=h_{01}\ket0\bra1+h_{02}\ket0\bra2,\quad \mathcal M_{02}(Y)=h_{03}\ket0\bra1.
\end{equation}
If either of these, say $\mathcal{M}_{01}(Y)$, is nonzero, then $\mathcal{N}_2$ contains at least three independent elements: $\mathcal{M}_{01}(Y), \mathcal{M}_{01}(Y)^\dag$, and $X$. This contradicts $\dim \mathcal{N}_2=2$, so $h_{0n}(Y)=h_{n0}(Y)=0$ for $n=1,2,3$. The remaining outputs are
\begin{equation}
 \mathcal M_{11}(Y)=h_{12}\ket1\bra2+h_{21}\ket2\bra1, \quad
 \mathcal M_{12}(Y)=h_{13}\ket1\bra1 + h_{23}\ket2\bra1,
 \quad \mathcal M_{21}(Y)=h_{32}\ket1\bra2.
\end{equation}
Tracelessness gives $h_{13}=0$. 

All of these blocks belong to $\mathcal O$, as well as $\mathcal{N}_2$ by construction. 
Since $X \in \mathcal{N}_1 \subset \mathcal{N}_2$, and $X \in \mathcal{O}$, it follows that $\mathcal{N}_2 \cap \mathcal O = \C X$. This implies $\mathcal{M}_{12}(Y)=\mathcal{M}_{21}(Y) = 0$, leaving $\mathcal{M}(Y) = \mathcal{M}_{11}(Y) \otimes \Pi_1 = c X \otimes \Pi_1 \in \mathcal{M}(\mathcal{N}_2)$. Therefore $\mathcal{N}_3=\mathcal{N}_2$, so since $U$ belongs to the finite hierarchy, \autoref{hier:test1} gives $(D_1)_{ab} \in \mathcal{N}_2$ for all $a,b$. Setting $a=b=0$ gives
$(D_1)_{00}=\Pi_0-\mathbbm{1}/3$, so since $\dim \mathcal{N}_2=2$, we obtain
\begin{equation}\label{eq:N2}
 \mathcal N_2=\spn\{X,3\Pi_0-\mathbbm{1}\}.
\end{equation}
All matrices in $\mathcal{N}_2$ have a zero $\ket{0}\bra{2}$ entry, but by~\autoref{eq:AB},
\[(D_1)_{02} = \alpha\ket{0}\bra{2} + \frac{\sqrt{1-\alpha^2}}{3} \tr(\Psi_2)\ket{0}\bra{1}\]
with $\alpha>0$, a contradiction. 
\item \emph{$\mathcal N_2=\mathcal O$.}
For $Y=\ket1\bra2,\ket2\bra1$,
$\mathcal M(Y)\in\C(X\otimes\Pi_1)$ forces $h_{0n}(Y)=0$. This implies $\bra{1} \Psi_1\ket{2} = \bra{2} \Psi_1 \ket{1} = 0$, and likewise for $\Psi_2, \Psi_1\Psi_2$. A qutrit unitary of this form has either $\ket1$ or $\ket2$ as an eigenvector. If the same $\ket{j}$ is an eigenvector of both $\Psi_1$ and $\Psi_2$, then $E_2 V_0^\dag$ is block diagonal, a contradiction. If not, then $\Psi_1 \Psi_2$ has a nonzero $12$ or $21$ entry, another contradiction.
\end{enumerate}

Together with steps 1 and 2, this proves \autoref{prop:spect}.

\subsection{Consequences of spectators}\label{sec:hier:spect}

Having proven the existence of a spectators on both the left and right qutrit, we now classify the finite \DU{k} gates with $\mathcal{R}=4,5$. 

Recall that $E_i[W]$ is a Schmidt subspace of a gate $W$.

\subsubsection{Normal form}
The residual local unitary degree of freedom in~\autoref{hier:gauge} allows us to block diagonalize one of the the two Schmidt subspaces; we choose to do so on the right qutrit, aligning its spectator with $\ket0$. Analogously to the proof of~\autoref{step:3} above (with the roles of the first and second qutrits exchanged), this implies
\begin{equation}
    (\mathbbm{1}\otimes \bra{0}) U (\mathbbm{1}\otimes \ket{0}) = V_0
\end{equation}
for a unitary $V_0$, so that $V_1^\dag E_1$ contains $\mathbbm{1}$. For the gate $W=(V_1^\dag \otimes \mathbbm{1}) U$, the input and output spectators on the first qutrit therefore coincide on some line $\C \ket{w}$. Projected onto this spectator block, $W$ applies some unitary, call it $V_2$, on the second qutrit, which satisfies $V_2 \ket 0 = \ket 0$. 
Writing $U=(V_1\otimes\mathbbm{1})U_0(\mathbbm{1}\otimes V_2)$
and applying a further gauge transformation [\autoref{hier:gauge}] with $u_1=V_2,u_2=\mathbbm{1}$ gives
\begin{equation}
 U \longmapsto U=(L_0\otimes\mathbbm{1})U_0,\qquad L_0=V_2V_1.
\end{equation}

This form is appealing because $U_0$ now acts as the identity on both $\ket{w}\otimes \C^3$ and $\C^3\otimes \ket{0}$, and as a two-qubit unitary $\Omega$ on the four-dimensional Hilbert space $\ket{w}^\perp \otimes \ket{0}^\perp$. This form enjoys the identities
\begin{equation}\label{eq:spec-push}
    U_0 (\Pi_w \otimes \mathbbm{1}) U_0^\dag = \Pi_w \otimes \mathbbm{1}, \qquad U_0(\mathbbm{1}\otimes \Pi_0) U_0^\dag = \mathbbm{1} \otimes \Pi_0.
\end{equation}

Since $E_2[U] = E_2[U_0], \mathcal{A}_j[U]=\mathcal{A}_j[U_0], \mathcal{N}_j[U]=\mathcal{N}_j[U_0]$, we will suppress the argument in what follows. The channel $\Phi_{U,1}(X) = L_0 \Phi_{U_0,1}(X)L_0^\dag$; since
\begin{equation}
    \Phi_{U,1}(X) = \tr(X) \mathbbm{1}/3 \Longleftrightarrow \Phi_{U_0,1}(X) = \tr(X) \mathbbm{1}/3,
\end{equation}
the depolarization condition [\autoref{hier:obs2}] for $D_k=0$ can be equivalently applied to $U$ or $U_0$.

Below, we will use the fact that
\begin{equation}\label{eq:A1}
 \mathcal A_1=\C\Pi_0\oplus M_2,\qquad
 \mathcal N_1=\spn\{\ket0\bra a,\ket a\bra0:a=1,2\}.
\end{equation}
To prove the first equality, note that
$E_2 \subseteq \mathcal{A}_1 \subseteq \C \Pi_0 \oplus M_2$. If $\dim E_2 = 5$, then both set inclusions are equalities. If $\dim E_2 = 4$, then the first inclusion must be strict: if $E_2 = \mathcal{A}_1 = E_2 E_2^\dag$, then $\mathcal{A}_1$ would be a four-dimensional unital $C^*$-subalgebra of $M_3$, which cannot exist~\cite{Wolf2012}. Indeed, the only allowed dimensions of a unital $C^*$-subalgebra of $M_3$ are $1,2,3,5,9$, a fact we use below. Two convenient sets of generators for $\mathcal{A}_1$ are
\begin{subequations}
\begin{align}
    \mathcal{A}_1 &= \spn\{\Pi_0,\Pi_1,\Pi_2,\ket{1}\bra{2},\ket{2}\bra{1}\} \label{eq:A1-genpi0}\\
    &= \spn\{\mathbbm{1},\Pi_1,\Pi_2,\ket{1}\bra{2},\ket{2}\bra{1}\}.\label{eq:A1-gen1}
\end{align}
\end{subequations}

\subsubsection{Relating the left and right spectators}

From the spectator $\ket{w}$ on the first qutrit, 
\begin{equation}
 \bra w\Phi_{U_0,1}(Y)\ket w=\bra wY\ket w.
 \label{spect:expectation}
\end{equation}
Choose $\ket{v}\perp \ket{w},\ket0$. Then $\Pi_v\in\mathcal A_1$, and by~\autoref{spect:expectation}, is not depolarized by $\Phi_{U_0,1}(\Pi_v)$. Therefore, $D_2\ne0$ and membership of $U$ in the finite hierarchy requires
$\mathcal N_2\supsetneq\mathcal N_1$.

For Hermitian $X\in\mathcal N_2\setminus\mathcal N_1$,
$\mathcal M(X)$ is nonzero and off diagonal between
$\ket0\otimes\C^3$ and $\ket0^\perp\otimes\C^3$.
Its column space therefore contains $\ket0\otimes\ket z\ne0$.
By the same reasoning as in \autoref{lem:rect-row}, this gives
$\ket0\bra{z^*}\in E_1[U_0]^\dagger$. Since a rank-one block-diagonal matrix can occupy only one block, either $\ket0\parallel \ket w$ or $\ket0\perp \ket{w}$. In the latter case, we can take $\ket{w}=\ket{1}$ without loss of generality, by the residual freedom in~\autoref{hier:gauge} (i.e., take $u_1 = u_2 = R$ where $R\ket{w} = \ket{1}, R\ket{0}=\ket{0}$). We refer to the cases $\ket{w}=\ket{0}$ and $\ket{w} = \ket{1}$ as \textit{parallel} and \textit{crossed} spectators, respectively.

\subsubsection{Terminating the sequence}

\begin{lemma}\label{lem:chain}
Suppose $U$ belongs to a spectator family in the finite \DU{k} hierarchy, whose spaces $\mathcal{A}_1$ and $\mathcal{N}_1$ are given by~\autoref{eq:A1}. Suppose in addition that $\mathcal{A}_2$ is a unital $C^*$-algebra. Then $\dim \mathcal{A}_j$ follows the chain 
\begin{subequations} 
\begin{align}
9&\to5\to2\to3\to1\label{eq:par-chain} \\
\text{or} \quad 9&\to5\to2\to1.
 \label{eq:crossed-chain}
 \end{align}
\end{subequations}
In particular, the defect test passes at $k$ exactly when $\mathcal{A}_{k-1} = \C \mathbbm{1}$.
\end{lemma}

\begin{proof} 
The lemma relies on the finite-dimensional structure theorem of unital $C^*$ algebras noted above, which for subalgebras of $M_3$ constrains their dimension to 1, 2, 3, or 5.

First note that since $\Pi_0 \in \mathcal{A}_1$ fails the depolarization test, membership of $U$ in the finite hierarchy requires $\mathcal{A}_2 \subsetneq \mathcal{A}_1$. Therefore $\dim \mathcal{A}_2 < 5$, and since it is a unital algebra by hypothesis, the only available dimensions are 1, 2, and 3. We exclude dimension 1 by the following argument. If $U_0(X\otimes\mathbbm{1})U_0^\dagger=Y\otimes\mathbbm{1}$, then since $U_0$ acts as the identity on the sector $\C^3 \otimes \ket{0}$, sandwiching between $\ket{0}_2$ yields $Y=X$. Thus $X$ belongs to the commutant of 
$E_1[U_0], \mathrm{Comm}(E_1[U_0]) = \spn\{\mathbbm{1},\Pi_w\}$. Therefore,
\begin{equation}
 \mathcal A_{j+1}=\C\mathbbm{1}
 \quad\Longleftrightarrow\quad
 \mathcal A_j\subseteq\spn\{\mathbbm{1},\Pi_w\}.
 \label{hier:stop}
\end{equation}
Thus if dimension 1 appears in the chain of $\mathcal{A}_j$, it must be immediately preceded by dimension 2.

This leaves $\dim \mathcal{A}_2=2$ or $\dim \mathcal{A}_2=3$. If the latter, then $\Pi_0 \in \mathcal{A}_2$, 
so $\mathcal{A}_2$ cannot be the end of the chain, and by \autoref{hier:stop}, it must be followed by $\mathcal{A}_3$ of dimension 2. A short calculation proves that $\mathcal{A}_3$ is also a unital $C^*$ algebra. 

Every two-dimensional unital $C^*$ algebra $\mathcal{A}_j$ can be written as $\spn\{\mathbbm{1},\Pi\}$, where $\Pi$ is a rank one projector. Suppose for contradiction that this is stationary, $\mathcal{A}_{j+1}=\mathcal{A}_j$, and satisfies the depolarization criterion~\autoref{hier:obs2}. Stationarity implies that
\begin{equation}\label{eq:Pi-out}
U_0(\Pi\otimes\mathbbm{1})U_0^\dag = O\otimes \Pi + O' \otimes (1-\Pi),
\end{equation}
where $O, O'$ are projectors. Depolarization implies that $O + 2O'=\mathbbm{1}$, which in turn gives $O=\mathbbm{1}, O'=0$. Plugging into~\autoref{eq:Pi-out} and sandwiching between $\ket{w}_1$ yields $\Pi=\bra{w} \Pi \ket{w}\mathbbm{1}$, contradicting the fact that $\Pi$ has rank one.

Therefore, the chain must reach dimension 1. By \autoref{hier:stop}, the last nonscalar space is
$\spn\{\mathbbm{1},\Pi_w\}$. The defect test first passes at $k=4$ or $k=5$ for~\autoref{eq:par-chain} or~\autoref{eq:crossed-chain}, respectively.
\end{proof}

\subsection{Spectator families}
As established in the previous subsection, the spectators fall into two families, parallel and crossed. In this subsection, we complete the classification by proving that both families satisfy the unital $C^*$-algebra condition of~\autoref{lem:chain} and imposing the resulting constraints on $U$ and $U^T$.

Let $\operatorname{Emb}_{ab}$ denote the embedding of a two-qubit unitary into a two-qutrit unitary. The embedding maps the local qubit bases $(\ket{0},\ket{1})$ to $(\ket{a},\ket{2})$ on the first site and $(\ket{b},\ket{2})$ on the second site and acts as the identity elsewhere. Then,
\begin{equation}
    U_0 = \operatorname{Emb}_{ab}(\Omega), \qquad (a,b)=\begin{cases} 
    (1,1) & \text{parallel,} \\
    (0,1) & \text{crossed.}
    \end{cases}
\end{equation}
That is, $U_0$ acts as the identity on five spectator states and applies the 2-qubit unitary $\Omega$ gate to the four active states; we call $\Omega$ the \textit{qubit core} of $U_0$. Since extending $\Omega-\mathbbm{1}_4$ by zero outside the active sector gives $U_0 - \mathbbm{1}_9$, we obtain 
\begin{equation}
 \mathcal R=1+\rank[(\Omega-\mathbbm{1}_4)^R].
 \label{spect:rank-core}
\end{equation}

Recall that the opposite staircase for $U$ (i.e. the defect test $\tilde{D}[U]=0$) can be obtained as the test $D=0$ applied to $U^T$. Analogously to the discussion of the normal form above, this condition can then be equivalently applied to the gates $U^T$ and 
\begin{equation}
    V^T :=(L_0^* \otimes \mathbbm{1}) U^T =  (L_0^* \otimes \mathbbm{1}) U_0^T (L_0^T \otimes \mathbbm{1})\label{spect:opposite}.
\end{equation}
\autoref{spect:opposite} has $L_0^* \ket{w^*}$ as a spectator on the first site, and its qubit core is
locally equivalent to $\Omega^T$.

In the analysis below, we denote 
$F_z(\ket v)=\mathbbm{1}+(z-1)\Pi_v$ for normalized $\ket v$
and $|z|=1$. 

\subsubsection{Parallel spectators}

Write $\Omega=\sum_{i,j=0}^1\ket i\bra j\otimes\Omega_{ij}$. Consider a nonzero block-diagonal
$X=x_0\Pi_0+X_2\in\mathcal N_2\setminus\mathcal N_1$, where $X_2$ is extended by zeroes outside the active block. Since $\mathcal{M}_{ab}(X)\in \mathcal{N}_1$ and, by~\autoref{eq:A1}, $\mathcal{N}_1$ has no support on the active block, $\mathcal{M}(X)$ must vanish on the active block,  giving
\begin{equation}
 \tr(\Omega_{ij}^\dagger X_2\Omega_{kl})
 =-x_0\delta_{ij}\delta_{kl}.
 \label{spect:parallel-trace}
\end{equation}
If $\Omega^R$ were invertible, i.e. the four $\Omega_{ij}$ spanned $M_2$, the left hand side of~\autoref{spect:parallel-trace} would have rank $2\rank X_2$, while the right hand side has
rank at most 1. This would force $X_2=x_0=0$, a contradiction. Since two-qubit unitaries have Schmidt rank 1, 2, or 4~\cite{Tyson2003}, and subtracting the identity can increase the Schmidt rank by at most 1, plugging $\mathcal{R}\geq 4$ into~\autoref{spect:rank-core} implies that $\Omega$ has Schmidt rank 2, $\Omega-\mathbbm{1}$ has Schmidt rank 3, and $\mathcal{R}=4$.

Thus, $\Omega$ is locally equivalent to a controlled unitary and can be brought into the form~\cite{cohen2013}
\begin{equation}
 \Omega=(K \otimes L) (\mathbbm{1}_2 \otimes \Pi_{h^\perp} + F_\zeta(\ket{s}) \otimes \Pi_{h}) = (K\otimes L)F_\zeta(\ket s\otimes\ket h)
 \qquad K,L\in\U(2),\quad \zeta\ne1, \quad |\zeta| = 1.
\end{equation}
For $\Omega-\mathbbm{1}$ to have Schmidt rank 3, we require $[K,\Pi_s]\ne0$ and $[L,\Pi_h]\ne0$. Restricting the first site to its active plane, $U_0$ acts as $\mathbbm{1}_2,K F_\zeta(\ket s),K$ for the second-qutrit control $\ket{0}, \ket{h}, \ket{h^\perp}$, respectively. We read off the subspace $\mathcal{A}_2$ as
\begin{equation}\label{eq:A2-par}
 \mathcal A_2=\spn\{\Pi_0,\mathbbm{1}-\Pi_0,L\Pi_hL^\dagger\}.
\end{equation}
This is a unital $C^*$ algebra of dimension 3, satisfying the hypothesis of~\autoref{lem:chain}, and implying the dimensional chain $9\to5\to3\to2\to1$.

To parametrize these gates, note that~\autoref{hier:stop} implies
$\mathcal A_3=\spn\{\mathbbm{1},\Pi_0\}$. Together with~\autoref{eq:A2-par}, this imposes $[\Pi_s,L\Pi_hL^\dagger]=0$, so either $\Pi_s = L\Pi_h L^\dag$, or $\mathbbm{1}-\Pi_s = L\Pi_hL^\dagger$. We can assume the former without loss of generality, using
\begin{equation}
 F_\zeta(\ket s\otimes\ket h)
 =\bigl(\mathbbm{1}\otimes F_\zeta(\ket h)\bigr)
 F_{\zeta^*}(\ket{s^\perp}\otimes\ket h)
\end{equation}
and redefining $\ket{s}\rightarrow\ket{s^\perp}, \zeta \rightarrow \zeta^*, L\rightarrow L F_{\zeta}(\ket{h})$. Therefore, fixing arbitrary phases, $\ket{s} = L\ket{h}$. After yet another basis transformation following~\autoref{hier:gauge}, we are free to take $\ket{h}=\ket{1}, \ket{s}=L\ket{1}$. 

For the opposite test to pass at a finite level, its
spectators must also be parallel: $\Omega^T$ has Schmidt
rank two, whereas we prove below that the crossed cores have rank four. This implies that $L_0\ket{0}=\ket{0}$, i.e., $L_0$ preserves the spectator on the first site. This yields $\tilde{A}_2 = \spn\{\mathbbm{1}, \Pi_0, \Pi_1\}, \tilde{A}_3 = \spn\{\mathbbm{1},\Pi_0\}$, which together force  
the active block of $L_0$, multiplied on the right by $KL$,
to be a phased permutation matrix $W$. Altogether, up to an overall phase,
\begin{equation}
 \Omega=(K\otimes L)
          F_\zeta(L\ket1\otimes\ket1),\qquad 
 U=\bigl((1\oplus WL^\dagger K^\dagger)
          \otimes\mathbbm{1}_3\bigr)
          \operatorname{Emb}_{11}(\Omega).
 \label{hier:parallel}
\end{equation}
Here $K,L\in\U(2)$ are subject to the constraints
$[K,L\Pi_1L^\dagger]\ne0$ and $[L,\Pi_1]\ne0$,
and $\zeta\ne1$ is a freely chosen phase.
Both chains have dimensions $9,5,3,2,1$, so $U\in\dDU{5,5}$.

\subsubsection{Crossed spectators}
In this case, $\ket{w}=\ket{1}$ and $U_0=\operatorname{Emb}_{01}(\Omega)$. We define
\begin{equation}\label{eq:Omega-cross}
 \Omega=\begin{pmatrix}\Omega_1&\Omega_2\\
                       \Omega_3&\Omega_4\end{pmatrix},
 \quad \Theta=\Omega_4-\mathbbm{1}_2,\quad
 \mathcal L=\spn\{\Omega_2,\Theta\}.
\end{equation}
Since $\mathcal{R}\geq 4$, $\Omega_2$ must be nonzero; otherwise, unitarity would imply $\Omega_3=0$ as well, and $U_0$ would reduce to a controlled unitary gate, with $\mathcal{R}\leq 3$. This leaves $\dim \mathcal{L}=1$ or $\dim \mathcal{L}=2$, which both appear below.

We proceed in three steps.
\begin{enumerate}
\item \emph{Compute $\mathcal A_2$ and fix its basis.}
Of the five generators in~\autoref{eq:A1-gen1}, $\Pi_1$ and $\mathbbm{1}$ both propagate to the identity on the second site. Direct computation of the remaining three outputs yields
\begin{equation}\label{eq:A2}
 \mathcal A_2=\C\mathbbm{1}_3+(0\oplus \mathcal S),\qquad
 \mathcal S=\spn\{\mathcal L, \mathcal{L}^\dag, \mathcal{L}\mathcal{L}^\dag\}.
\end{equation}
~\autoref{eq:A2} directly implies that $\dim \mathcal{A}_2 = 1 + \dim \mathcal{S}$.  If $\mathcal S=M_2$, then $\mathcal A_2=\mathcal A_1$, and since $\Pi_1\in\mathcal{A}_1$ fails the depolarization test, this would preclude $U$ from belonging to the finite hierarchy.

We use the two possible dimensions of $\mathcal L$ to
prove that $\mathcal S$, and in turn $\mathcal{A}_2$, is a commutative $C^*$ algebra, thus satisfying the hypothesis of~\autoref{lem:chain}.
From unitarity,
\begin{equation}
 \Omega_2^\dagger\Omega_2+\Theta^\dagger\Theta
                    +\Theta+\Theta^\dagger=0.
 \label{spect:cross-unitarity}
\end{equation}
If $\dim\mathcal L=1$, then 
$\Omega_2=\lambda\Theta \neq 0$, and
$\mathbbm{1}_2+(1+|\lambda|^2)\Theta$ is unitary.
Its spectral decomposition shows that $\mathcal S$ is
spanned by one or two mutually orthogonal spectral projectors,
and is therefore a commutative $C^*$ algebra.

If $\dim\mathcal L=2$, choose nonzero Hermitian
$\chi\perp\mathcal S$. A semidefinite $\chi$ leads to a contradiction, so we can diagonalize $\chi = \diag(p,-n),p,n>0$. Then, imposing $\tr(M\chi)=\tr(MN^\dag \chi)=0$ for all $M,N \in \mathcal{L}$ gives, after a brief calculation,
\begin{equation}
 \mathcal L=\left\{
 \begin{pmatrix}a&b\\e^{i\theta}b&a\end{pmatrix}:a,b\in\C
 \right\}
\end{equation}
in the eigenbasis of $\chi$.
This is a commutative $C^*$ algebra, so $\mathcal S=\mathcal L$.

Having shown that $\mathcal A_2$ is a unital $*$-algebra, we can now invoke~\autoref{lem:chain} to conclude that $\mathcal{A}_{k-2} = \spn\{\mathbbm{1},\Pi_1\}$. This implies that $\Pi_1 \in \mathcal{A}_2$. Writing $\Pi_1 = c \mathbbm{1}_3 + (0 \oplus X)$, where $X\in \mathcal{S}$ gives $c=0, \Pi_1 \in \mathcal{S}$. Since $\mathcal{S}$ is commutative, $\Pi_1$, $\Theta$, and $\Omega_2$ must all commute, and therefore are diagonal in the basis $(\ket1,\ket2)$. This leaves two possibilities:
\begin{equation}
 \mathcal A_2=
 \begin{cases}
  \spn\{\mathbbm{1}_3,\Pi_1\},\\
  \spn\{\Pi_0,\Pi_1,\Pi_2\}.
 \end{cases}
 \label{spect:cross-A2-cases}
\end{equation}
$\dim \mathcal{L}=2$ guarantees the second possibility; we will see below that $\dim \mathcal{L}=1$ leads only to the first possibility, namely $\mathcal{L}=\mathcal{S}$.

\item \emph{Distinguish the chains of length 4 and 5.}
If $\dim\mathcal A_2=3$,~\autoref{lem:chain} gives
$\mathcal A_3=\spn\{\mathbbm{1}_3,\Pi_1\}$. Then, requiring the second-site support of $U_0(\Pi_2\otimes \mathbbm{1})U_0^\dag$ to belong to $\mathcal{A}_3$ imposes
\begin{equation}\label{eq:Omega24}
    \Omega_2 = \diag(d, 0), \qquad \Omega_4 = \diag(f, \eta), \quad |\eta|=1.
\end{equation} 
If $\dim\mathcal A_2=2$, then $\mathcal{L} = \mathcal S=\C\Pi_1$, which by~\autoref{eq:Omega-cross} gives $\Omega_2$ and $\Omega_4$ the same form as~\autoref{eq:Omega24}, with the condition $\Theta \in \mathcal S = \C \Pi_1$ further fixing $\eta=1$. In both cases, imposing unitarity gives
\begin{equation}
 \Omega=\begin{pmatrix}
 m_1&m_2&d&0\\
 m_3&m_4&0&0\\
 m_5&g&f&0\\
 0&0&0&\eta
 \end{pmatrix},\qquad dm_3g\ne0.
 \label{hier:sparse}
\end{equation}
Indeed, $g=0$ forces either $\Omega_1$ diagonal or
$\Omega_2=\Omega_3=0$, both of which lead to $\mathcal R\le3$; if $g\ne0$,
unitarity gives $|m_3|^2=|m_2|^2+|g|^2>0$.

We can write the two cases together as
\begin{equation}
    \mathcal{L} = \spn\{\Pi_1,(\eta-1)\Pi_2\} = \mathcal{S}.
\end{equation}
The four blocks of $\Omega$ are independent, so $\Omega$ has Schmidt rank 4. $\Omega-\mathbbm{1}_4$ has Schmidt rank 3 when $\eta=1$, and 4 otherwise. Altogether, we can summarize the two cases as follows: 
\begin{equation}
 \begin{array}{c|c|c|c|c}
 &\dim\mathcal L
 &\text{chain dimensions}&\mathcal R&k\\ \hline
 \eta=1&1&9,5,2,1&4&4\\
 \eta\ne1&2&9,5,3,2,1&5&5
 \end{array}
 \label{spect:cross-levels}
\end{equation}

\item \emph{Impose the opposite staircase.}
It remains to choose $L_0$, which is constrained by applying the staircase condition to the gate $V^T$ in~\autoref{spect:opposite}. Since $\Omega^T$ has Schmidt rank 4, the spectators of the transpose gate must be crossed. We now impose the sparse form of \autoref{hier:sparse}
on the opposite core. To do so, we first need to rotate the spectator bases back to $\ket{1}_1,\ket{0}_2$.

From~\autoref{spect:opposite}, the gate $V^T$ has spectators $L_0^*\ket1$ and $\ket0$ on the first and second site respectively; since this gate belongs to the crossed family, $(L_0)_{01}=0$.

Thus we can choose $L'\in\U(2)$ such that
\begin{equation}
 (1\oplus L')\ket1=L_0\ket1,
\end{equation}
which in turn allows us to define
\begin{equation}
    L_0 = (1\oplus L')\hat{L}^\dag,
\end{equation}
where $\hat{L} = 1 \oplus L$ in the basis ordering $(1,0,2)$, and $L \in \U(2)$. As a final piece of notation, let $Q = 1 \oplus {L'^T}$. Then, in the bases $\ket{0},Q^\dag\ket{2}$, the active core of $V^T$ takes the form
\begin{equation}
    \Omega_{V^T} = (L^T \otimes \mathbbm{1}_2) \Omega^T (L^* \otimes \mathbbm{1}_2). 
\end{equation}

With a final gauge transformation $V^T \mapsto (Q \otimes Q) V^T (Q^\dag \otimes Q^\dag)$, which is of the form~\autoref{hier:gauge}, we bring the core into the form
 \begin{equation}
 \widetilde\Omega
 =(\mathbbm{1}_2\otimes L'^T)\Omega_{V^T}
                  (\mathbbm{1}_2\otimes\overline{L'})=\bigl[(L^\dagger\otimes L'^\dagger)
                  \Omega(L\otimes L')\bigr]^T.
 \label{spect:opposite-core}
\end{equation}
with $(Q \otimes Q) V^T (Q^\dag \otimes Q^\dag) =\mathrm{Emb}_{01}(\tilde{\Omega})$ as desired. This core must take the form of \autoref{hier:sparse}; in particular,
\begin{equation}\label{eq:tildeOmega}
\widetilde\Omega\ket{22}=\widetilde\eta\ket{22},
 \qquad \bra{02}\widetilde\Omega\ket{21}=0.
\end{equation}
The first of these equations imply
\begin{equation}
 \Omega\ket v=\widetilde\eta\ket v,
 \qquad \ket v=L\ket2\otimes L'\ket2 := \ket{v_1}\otimes \ket{v_2}.
\end{equation}
Both $\ket{v_1}$ and $\ket{v_2}$ must have two nonzero components. Indeed, the entries $d\ne0$, $m_3\ne0$, and $g\ne0$ of $\Omega$ forbid $\ket{v_1}=\ket{0}$ and $\ket{v_2}=\ket{1}$. A contradiction also arises if $\ket{v_i} =\ket{2}$ for either $i$: $d\neq 0$ or $g\neq 0$ would then force both $\ket{v}=\ket{22}$, making $L,L'$ diagonal and $|\bra{02}\widetilde\Omega\ket{21}|=|g|\neq 0$, contradicting the second equality of~\autoref{eq:tildeOmega}.

Therefore, $\langle22|v\rangle\ne0$, and the last row of $\Omega$
gives $\widetilde\eta=\eta$.

We now have two independent eigenvectors with eigenvalue $\eta$, $\ket{22}$ and $\ket{v}$. The linearly independent vectors
\begin{equation}
 \ket x=L\ket0\otimes\ket1,\qquad
 \ket y=\ket0\otimes L'\ket1.
\end{equation}
span the orthogonal complement to these two eigenvectors, and their outer products $\ket{x}\bra{x},\ket{x}\bra{y},\ket{y}\bra{x},\ket{y}\bra{y}$ span the matrix $\eta^*\Omega - \mathbbm{1}_4$. The coefficient of $\ket y\bra x$ vanishes because $\bra{02} \Omega \ket{21}=0$, so altogether,
\begin{equation}
 \eta^*\Omega-\mathbbm{1}_4
 =a\Pi_x+b\ket x\bra y+c\Pi_y.
\end{equation}
Next, since $\eta^*\Omega$ is unitary, it preserves the norm of every vector. Applying this to a vector $\ket t\perp\ket y$ gives
\begin{equation}
 0=\|\eta^*\Omega\ket t\|^2-\|\ket t\|^2 = (|1+a|^2-1)|\langle x|t\rangle|^2,
\end{equation}
which implies that $\alpha=1+a$
is a phase. Finally, note that the unitary
$F_\alpha(\ket x)^\dagger\eta^*\Omega$ acts as the identity on $y^\perp$ and as a phase $\beta$ on
$\C\ket y$, which is precisely the action of $F_\beta(\ket y)$.
\end{enumerate}
In summary, we find
\begin{equation}
 U=\bigl((1\oplus L')\hat L^\dagger\otimes\mathbbm{1}_3\bigr)\operatorname{Emb}_{01}(\Omega), \quad \Omega=\eta F_\alpha(\ket x)F_\beta(\ket y).
 \label{hier:cross}
\end{equation}
Here $\eta,\alpha,\beta$ are phases, $\alpha,\beta\ne1$,
and $L,L'$ are neither diagonal nor antidiagonal in their
respective active bases. These restrictions are precisely equivalent to demanding
$d\ne0$, $m_3\ne0$, and $g\ne0$. 
Substituting the phase factors into
\autoref{spect:opposite-core} gives
\begin{equation}
 \widetilde\Omega
 =\eta F_\beta(L^T\ket0\otimes\ket1)
       F_\alpha(\ket0\otimes L'^T\ket1).
\end{equation}
Thus the opposite core belongs to the same family as $\Omega$,
with $L,L'$ replaced by $L^T,L'^T$, $\alpha,\beta$
exchanged, and $\eta$ left unchanged. As a result, every crossed-spectator gate belongs to \dDU{4,4} for $\eta=1$ and to~\dDU{5,5} otherwise.~\autoref{hier:cross} gives a complete parametrization up to a global phase, site exchange, and the gauge freedom of~\autoref{hier:gauge}. Together with the parallel spectator family in~\autoref{hier:parallel}, this completes our classification of finite hierarchy gates with $\mathcal{R}=4,5$. Having exhausted all possible Schmidt ranks in the past two sections, we further conclude that no new two-qutrit gates enter past level five.

\section{Butterfly and entanglement velocity of \DU{k} gates}\label{sec:vB}
Entanglement membrane theory~\cite{Jonay2018,nahum2017,Zhou2019,Zhou2020} is an effective theory that describes how volume-law entanglement is generated under chaotic quantum dynamics, by relating the bipartite entanglement of a subsystem to the free energy of a spacetime interface (membrane) with one end pinned to the boundary of that subsystem. Concretely, consider a 1+1D circuit with open boundary conditions, acting on a pure state that initially consists of two separately equilibrated half-chains, $[-L/2,0]$ and $[0,L/2]$. Assuming homogeneity, the bipartite entanglement $S(x,t)$ of the subsystem $[-L/2,x]$ grows linearly in time for a fixed $v=x/t$ until saturation, with
\begin{equation}
    S(x,t) \simeq s_{eq} \mathcal{E}(x/t) t.
\end{equation} 
Here $s_{eq}$ is the equilibrium entropy density~\cite{Jonay2018}, $v$ is the coarse-grained slope of the membrane with endpoints at $(0,0)$ and $(x,t)$, and $\mathcal{E}(v)$ is its line tension, which is convex. Here we consider the Renyi-2 entropy.

The line tension can be interpreted as the density of information flow \textit{across} the membrane~\cite{Sommers2024}. When the dynamics across the membrane is local and unitary (or unitary within a subspace), this density is fixed by the dimension of the subspace, and $\mathcal{E}(v)$ is linear in $v$ throughout this interval. This trivially holds for $|v|\geq v_{LC}=1$ in all unitary circuits, whereby $\mathcal{E}(v)=|v|$ for $|v|\geq 1$. Dual unitarity and its generalizations extend this property to intervals inside the light cone, making $\mathcal{E}(v)$ piecewise linear in the regime where it is solvable.

Given full knowledge of the line tension, one can read off two important metrics. 
The entanglement velocity, $v_E=\mathcal{E}(0)$, is the cost per unit time of a membrane with zero coarse-grained velocity. When the line tension is symmetric, $\mathcal{E}(0)$ is its minimum, and corresponds to the speed of entanglement growth (assuming ergodicity) starting from a pure product state. Meanwhile, the butterfly velocity $v_B$, defined as the smallest $v$ for which $\mathcal{E}(v_B)=v_B$, is the speed of the operator front (as detected by the out-of-time-order correlator, or OTOC)~\cite{Jonay2018}. Outside the butterfly cone, $\mathcal{E}(v)=|v|$.

In a \DU{1} circuit, both $v_E$ and $v_B$ are maximal: $v_E=v_B=1$~\cite{bertini2019prx,Zhou2020,zhou2022}. In this section, we review prior results on higher levels of the hierarchy and use the classification in~\autoref{sec:hierarchy} to bound the butterfly velocity above level 2, culminating in the following proposition:
\begin{proposition}[Non-maximal butterfly velocity beyond \DU{2}]\label{prop:butterfly}
    Let $v_L\leq 0,v_R\geq 0$ denote the left and right butterfly velocities, respectively, in a brickwork quantum circuit with a two-qubit or two-qutrit gate in \dDU{k,\tilde{k}}. Then
    \begin{equation}
        |v_L| \leq v^*(\tilde{k}) \quad \text{if } \tilde{k}\geq 3, \qquad v_R \leq v^*(k) \quad \text{if } k\geq 3, \qquad \text{ where } v^*(k) = \frac{k-2}{k}.
    \end{equation}
\end{proposition}
\subsection{Information transfer along the light cone}
Imposing $\DU{k\leq 2}$ makes the line tension solvable for all $v$~\cite{rampp2024}. In a \dDU{2} circuit composed of entangling gates, the butterfly velocity is still maximal, but the entanglement velocity is reduced, as the spatial evolution is only unitary within a subspace. The dimension of this subspace is fixed by the Schmidt rank $\mathcal{R}$~\cite{foligno2024,rampp2024}.

For $k\geq 3$, the \DU{k} conditions alone do not grant full solvability of the entanglement line tension~\cite{rampp2024}. Instead, for a \dDU{k,\tilde{k}} circuit, we can only evaluate $\mathcal{E}(v)$ for 
\begin{equation}\label{eq:butterfly}
v \in (-\infty, -v^*(\tilde{k})] \cup [v^*(k),\infty).
\end{equation}
Whether $v_B=1$ depends on the gate. In particular, the butterfly velocity is maximal if and only if some information propagates along the light cone as $t\rightarrow \infty$. For gates belonging to the finite hierarchy, it suffices to consider the finite staircase $V_{k-1}$, where
\begin{equation}
 V_{n}=\qpic{\begin{scope}[scale=.82,transform shape]
  \foreach \step in {0,1,2}{
   \begin{scope}[shift={({24*\step},{24*\step})}]
    \qlegs\qbody{qtGate}{U}
   \end{scope}}
  \node[anchor=north east,inner sep=1pt] at (-12,-12) {$\scriptstyle A$};
  \node[anchor=north west,inner sep=1pt] at (12,-12) {$\scriptstyle B_1$};
  \node[anchor=north west,inner sep=1pt] at (36,12) {$\scriptstyle B_2$};
  \node[anchor=north west,inner sep=1pt] at (60,36) {$\scriptstyle B_3$};
  \node[anchor=south east,inner sep=1pt] at (-12,12) {$\scriptstyle C_1$};
  \node[anchor=south east,inner sep=1pt] at (12,36) {$\scriptstyle C_2$};
  \node[anchor=south east,inner sep=1pt] at (36,60) {$\scriptstyle C_3$};
  \node[anchor=south west,inner sep=1pt] at (60,60) {$\scriptstyle D$};
 \end{scope}}\, ,
 \label{eq:stair-partition}
\end{equation}
shown here for $n=3$.

Consider the Choi state of $V_n$, and let $\rho_{AC}^{(n)}$ denote its reduced density matrix on $AC$. Its purity is 
\begin{equation}
\tr[(\rho^{(n)}_{AC})^2] = \qstairtwo{3},
 \label{eq:bnfold}
\end{equation}
where the purple gate represents $(U\otimes U^*)^{\otimes 2}$, and we have introduced the pairing states
\begin{equation}
 \qpic{
  \draw (0,1.7)--(0,8);
  \qopen{0}{0}
 }
 =\frac1q\,\qpic{
  \foreach \x/\lab in {0/1,12/\bar1,24/2,36/\bar2}{
   \draw (\x,0)--(\x,5);
   \node[anchor=south,inner sep=.5pt] at (\x,5)
     {$\scriptscriptstyle\lab$};
  }
  \draw (0,0)..controls (0,-7) and (12,-7)..(12,0);
  \draw (24,0)..controls (24,-7) and (36,-7)..(36,0);
 }
 =\frac1q\sum_{i,j}\ket{i,i,j,j},
\qquad 
 \qpic{
  \draw (0,1.7)--(0,8);
  \draw[fill=white,line width=.7pt]
    (-1.7,-1.7) rectangle (1.7,1.7);
 }
 =\frac1q\,\qpic{
  \foreach \x/\lab in {0/1,12/\bar1,24/2,36/\bar2}{
   \draw (\x,0)--(\x,5);
   \node[anchor=south,inner sep=.5pt] at (\x,5)
     {$\scriptscriptstyle\lab$};
  }
  \draw (0,0)..controls (0,-13) and (36,-13)..(36,0);
  \draw (12,0)..controls (12,-5) and (24,-5)..(24,0);
 }
 =\frac1q\sum_{i,j}\ket{i,j,j,i}.
 \label{eq:replica-pairings}
\end{equation}
Ref.~\cite{rampp2023} defined the quantity
\begin{equation}
    B_n = q^{n+1} \tr[(\rho_{AC}^{(n)})^2],
\end{equation}
whose difference from 1 quantifies the fidelity of information transfer along the light cone~\cite{Rampp2024hayden}. This quantity in turn determines the line tension of a \dDU{k,\cdot} circuit in the solvable interval~\cite{rampp2024}:
\begin{equation}
 \mathcal E(v)=1-(1-v)\frac{\log B_{k-1}}{\log q^2}, \quad v^*(k)\leq v \leq 1.
 \label{eq:membrane}
\end{equation}
In the left-moving direction, replacing $U$ with $U^T$ gives the opposite staircase $\tilde{B}_n$; explicitly, in a \dDU{\cdot,\tilde{k}} circuit,
\begin{equation}\label{eq:membrane2}
    \mathcal E(v) =  1 - (1-|v|)\frac{\log \tilde{B}_{\tilde{k}-1}}{\log q^2}, \qquad -1 \leq v \leq -v^*(\tilde{k}).
\end{equation}
In what follows, we focus without loss of generality on the forward staircase. 

Note that \autoref{eq:membrane} has a kink at $v=1$ if and only if $B_{k-1} < q^2$. This kink signals that some information is carried along the right edge of the lightcone, i.e., $v_R = 1$. Otherwise, $\mathcal{E}(v^*)=v^*$, which sets an upper bound on the butterfly velocity, $v_R\leq v^*(k)$.

From~\autoref{eq:membrane}, we can immediately see why entangling $\dDU{2}$ gates have $|v_L|=v_R=1$. Indeed, 
\begin{equation}
 \begin{aligned}
 B_1&=q^{-2}\tr[(U^RU^{R\dagger})^2]
     =q^{-2}\sum_m s_m^4,
 \end{aligned}
 \label{eq:bn}
\end{equation}
where $s_m$ are the operator Schmidt coefficients of
\autoref{sschmidt}. This equals $q^2$ if and only if $U$ has Schmidt rank 1, i.e., is a product gate. As an aside,~\autoref{eq:membrane} also determines the entanglement velocity of \DU{2} circuits: as proven in Ref.~\cite{foligno2024}, such gates have a flat Schmidt spectrum, so together with~\autoref{eq:bn} we obtain
\begin{equation}
    v_E = \frac{\log \mathcal{R}}{\log q^2}.
\end{equation}
We found in~\autoref{sec:controlled} that the only \DU{2} two-qutrit gates have Schmidt rank 1 (product gates, entering at $(k,k)=(2,2)$), 3 (controlled unitaries with $G,\tilde{G}$ complete), and 9 (\DU{1} gates). This validates our claim in the main text that all \dDU{2} two-qutrit gates have either $v_E=0$ or $v_E=1/2$.

Returning to $v_B$, while Ref.~\cite{foligno2024} claimed that $v_B=1$ persists to higher levels of the hierarchy, Ref.~\cite{rampp2024} observed that for $k\geq 3$, $B_{k-1}=q^2$ can be satisfied even by entangling gates.~\autoref{prop:butterfly} is equivalent to the statement that, perhaps surprisingly, \textit{all} gates entering the hierarchy above level 2 have $B_{k-1}=q^2$, for $q=2,3$.  

\subsection{An equivalent condition}
To prove the proposition, we relate the condition $B_n=q^2$ to a property of the observable subspace $\mathcal{A}_n$ defined in~\autoref{hier:survive}: for every two-site unitary,
\begin{equation}
B_n=q^2\quad\Longleftrightarrow\quad
 \mathcal A_n=\C\mathbbm{1}.
 \label{eq:criterion}
\end{equation}
To prove this, consider feeding an operator $P_{ab} = \mathsf X^a\mathsf Z^b$ into the bottom of the staircase (on site A), tensored with identities on the B inputs. Propagating through the staircase yields
\begin{equation}
    T_n(P_{ab}) := V_n\left(P_{ab} \otimes \mathbbm{1}^{\otimes n}\right) V_n^\dag = q^{n/2} \qstairin{3}{$P_{ab}$} = q^{n/2}\qTdiagram{P_{ab}}{}
\end{equation}
We then define $\Pi_D$ as the projection onto operators that act trivially on site $D$:
\begin{equation}
\Pi_D(O) = q^{-1}\tr_D(O)\otimes \mathbbm{1}_D \Rightarrow \Pi_D(T_n(P_{ab})) = q^{n/2}\qTdiagram{P_{ab}}{
     \qopen{15}{12.5}

     \draw (23,16.5)--(31,24.5);
     \qopen{23}{16.5}
   }.
\end{equation}
The $P_{ab}$ form an orthogonal basis on $M_q$: $\tr(P_{ab}^\dag P_{cd}) = q \delta_{ac}\delta_{bd}$. This allows us to expand the Choi state $\rho_{AC}^{(n)}$ in terms of the $P_{ab}$ and their evolutions $T_n(P_{ab})$:
\begin{equation}
\rho_{AC}^{(n)} = q^{-n-2}\sum_{ab} P_{ab}^* \otimes \tr_D T_n(P_{ab}).
\end{equation}
From orthogonality, and $\|T_n(P_{ab})\|^2_F = q^{n+1}$, we obtain 
\begin{equation}
 q^2-B_n=q^{-n-1}\sum_{a,b}
 \|T_n(P_{ab})- \Pi_D(T_n(P_{ab}))\|_F^2.
 \label{eq:deficit}
\end{equation}
The right hand side equals zero if and only if every $T_n(P_{ab})$ acts trivially on $D$. Varying $a,b$, the action of $T_n(P_{ab})$ on site $D$ precisely span $\mathcal{A}_n$, thereby proving
\autoref{eq:criterion}.

\begin{proof}[Proof of~\autoref{prop:butterfly}]
It suffices to prove the bound on $v_R$ given the staircase condition $D_k=0$; the analogous bound on $v_L$ follows from the opposite staircase condition $\tilde{D}_{\tilde k} = 0$. 

From~\autoref{eq:membrane}, $v_R \leq v^*(k)$ if $B_{k-1}=q^2$, which by~\autoref{eq:criterion} is equivalent to $\mathcal{A}_{k-1}=\C \mathbbm{1}$.

For qubits, this property is immediate: the only gates entering the hierarchy above level two are \dDU{3,\cdot} gates, whose corresponding graph $G$ is edgeless. As discussed in~\autoref{sec:hier:controlled}, an edgeless graph $G$ leads to $\mathcal{A}_2=\C \mathbbm{1}$. 

For qutrits, we separately consider the controlled unitary gates with $\mathcal{R} \leq 3$ and the gates with spectators, which have $\mathcal{R}=4,5$. As discussed in~\autoref{sec:hier:controlled}, the controlled unitary gates are classified by the graph $G$, which for $k>2$ is either edgeless or has a single edge. In the edgeless case, $\mathcal{A}_2=\C\mathbbm{1}$. In the single edge case, either $\mathcal{A}_2=\C\mathbbm{1}$ and the defect passes at $k=3$, or $\mathcal{A}_3=\C\mathbbm{1}$ and the defect test passes at $k=4$. 
For the spectator families, we found in~\autoref{sec:hier:spect} that the chain of $\mathcal{A}_n$ terminates at dimension 1 for both parallel and crossed spectators (\autoref{lem:chain}); thus $\mathcal{A}_{k-1}=\C\mathbbm{1}$. This exhausts the hierarchy, so~\autoref{prop:butterfly} is proven.
\end{proof}
\section{Full dual unitarity}\label{sec:fdu}
As discussed in the previous section, \DU{k>2} alone grants us access to only part of the light cone; worse still, for $q=2,3$ the dynamics in this sliver of the light cone is trivial in the sense that it lies outside the butterfly cone. 

Ref.~\cite{rampp2026fdu} proposed a set of conditions complementary to \DU{k} to make the rest of the light cone solvable. The new conditions, called \DUs{k}, read, for $k>2$:

\begin{equation}
 \qdustarl\ =\ \qdustarr\ ,\qquad \qdustarlm\ =\ \qdustarrm\label{fdu:dustar}
\end{equation}
in addition to their rotations by $\pi$.

At a given level $k$, gates which satisfy both the \DU{k} conditions and the \DUs{k} conditions are called fully dual unitary, \FDU{k}, and we say $\FDU{1}=\DU{1}$ and $\FDU{2}=\DU{2}$ for completeness. The hope is that full dual unitarity with $k>2$ can grant us access to fully solvable behavior outside the scope of dual unitary and \DU{2} circuits. While Ref.~\cite{rampp2026fdu} found examples of such behavior in circuits with $q$ as small as 4,  we prove that new behavior does not occur in circuits of qubits and qutrits, in the following sense:
\begin{proposition}[No \FDU{k} gates beyond level 2] \label{prop:fdu}
For $q=2$ and $q=3$, and $k$ finite, all \FDU{k} gates satisfy $D_2=0$ and/or $\tilde{D}_2=0$.
\end{proposition}

\subsection{The corner identities}\label{sec:fdu:corner}
We work with the first equation in~\autoref{fdu:dustar}. Feeding in a pair of operators $X,Y$ into the two lower left legs, the difference between the two sides of this equation becomes
\begin{equation}
 C_n(X,Y)=
 \qpic{\begin{scope}[scale=.78,transform shape]
  \qlegs\qbody{qtFold}{}
  \begin{scope}[shift={(-24,24)}]
   \qlegs\qbody{qtFold}{}
  \end{scope}
  \begin{scope}[shift={(24,24)}]
   \qlegs\qbody{dtFold}{}
   \qopen{12}{12}\qopen{12}{-12}
  \end{scope}
  \begin{scope}[shift={(0,48)}]
   \qlegs\qbody{qtFold}{}
  \end{scope}
  \draw (12,60)--(12,65.5);
  \qmap{12}{70}{T}
\draw[line width=1.2pt] (5,74.5)--(-3,82.5);
\node[anchor=south east,inner sep=1pt] at (-3,82.5)
  {$\scriptstyle n$};

\draw (19,74.5)--(25,80.5);
\qopen{25}{80.5}

\Xclose{-36}{12}{-48}{8}{$\scriptstyle X$}

\Xclose{-12}{-12}{-24}{-16}{$\scriptstyle Y$}

\qopen{12}{-12}
 \end{scope}}\, .
 \label{fdu:corner}
\end{equation}
The level-$r$ corner identity is
$C_{r-2}(X,Y)=0$ for every $X,Y$, and is required
for $U,SUS,U^T,SU^TS$. \DUs{r+1} implies \DUs{r}, since tracing out the top left leg of $T$ and invoking unitarity reduces the length $(r-1)$ staircase to a length $(r-2)$ staircase. Thus, an \FDU{k} gate satisfies the corner identities for all $3\leq r\leq k$.

To prove~\autoref{prop:fdu}, it suffices to prove that a \dDU{k,\tilde{k}} gate with $3\leq \tilde{k} \leq k$ cannot satisfy the corner identities at level $k$. The proof of this fact relies on the following observation. If the map $P \mapsto \tr_{n+1} T_n(P)$ is injective on the space of operators that survive to the input leg of $T_n$, then we can undo this map to arrive at a four-gate corner:
\begin{equation}\label{eq:four}
 \qpic{\begin{scope}[scale=.78,transform shape]
  \qlegs\qbody{qtFold}{}
  \begin{scope}[shift={(-24,24)}]
   \qlegs\qbody{qtFold}{}
  \end{scope}
  \begin{scope}[shift={(24,24)}]
   \qlegs\qbody{dtFold}{}
   \qopen{12}{12}\qopen{12}{-12}
  \end{scope}
  \begin{scope}[shift={(0,48)}]
   \qlegs\qbody{qtFold}{}
  \end{scope}

\Xclose{-36}{12}{-48}{8}{$\scriptstyle X$}

\Xclose{-12}{-12}{-24}{-16}{$\scriptstyle Y$}

\qopen{12}{-12}
 \end{scope}} = 0 \quad \forall \, X, Y.
\end{equation}
Setting $X=\mathbbm{1}$ and undoing the top and left unitary gates yields precisely the $k=2$ defect test:
\begin{equation}
\qpic{\begin{scope}[scale=.78,transform shape]
    \qlegs\qbody{dtFold}{}
    \qopen{12}{12}
    \qopen{12}{-12}

    \begin{scope}[shift={(-24,-24)}]
      \qlegs\qbody{qtFold}{}
      \qopen{12}{-12}
    \end{scope}

    \Xclose{-36}{-36}{-45}{-39}{$\scriptstyle Y$}
  \end{scope}} = 0 \quad \forall \, Y \Longleftrightarrow
 D_2=\dstairm{2}=0.
 \label{fdu:injective}
\end{equation}

Suppose for contradiction that $C_{k-2}(X,Y)=0$ for all $X,Y$, and 
\begin{equation}
 U \in \dDU{k,\tilde{k}}, \qquad 3\leq \tilde{k}\leq k < \infty.
 \label{fdu:contrary}
\end{equation}

\subsection{Qubits}\label{sec:fdu:qubits}
By~\autoref{sec:qubits}, a finite-level qubit gate satisfying~\autoref{fdu:contrary} belongs to \dDU{3,3}, and has a controlled representative
$U=\sum_a\ket a\bra a\otimes V_a$, where the $V_a$ are phased permutation gates with the same permutation, so $\Delta_{ab}=V_aV_b^\dagger$ is diagonal for all $a,b$. 

Since $U$ has the first site as a control, any diagonal matrix $X$ on the first site commutes through the gate, and
\begin{equation}
    \tr_2 T_1(P) = q \Phi_{U,1}(P) = q P \quad \forall \, \text{diagonal } P.
\end{equation}
This map is injective on diagonal matrices, so to prove a contradiction, it suffices to prove that all blocks surviving on the input of $T$ are diagonal. 

Indeed, direct computation of the output on the three open legs of~\autoref{eq:four} yields
\begin{align}
    \sum_{a,b,c,d,i,j}
X_{ab}Y_{cd}
(V_a)_{ic}{(V_b)^*_{jd}}
\ket a\bra b
\otimes \ket i\bra j
\otimes
V_i\left(
\Delta_{cd}
-\frac{\tr\Delta_{cd}}{q}\,\mathbbm{1}
\right)V_j^\dagger, \notag 
\end{align}
whose support on the final site is diagonal. 

This argument applies in any local dimension when the
controlled blocks are phased permutation gates with matching permutations.

\subsection{Qutrits at $k=\tilde{k}=3$}\label{sec:fdu:three}
Two-qutrit gates in \dDU{3,3} are controlled unitaries of Schmidt rank 2 and 3.

For \dDU{3,3} gates with $\mathcal{R}=3$, the $V_a$ are phased permutation gates with a common permutation. Thus we can apply the injectivity argument on diagonal matrices from the previous subsection.

For Schmidt rank $\mathcal{R}=2$, we prove that $\tr_2 T_1(P)$ is injective on all of $M_3$. $U$ is locally equivalent, after exchanging sites as necessary, to~\cite{cohen2013}
\begin{equation}
U_0 = V_0\otimes\bigl(\ket0\bra0+\ket1\bra1\bigr)
 +V_2\otimes\ket2\bra2,
 \qquad V_0,V_2\in\U(3).
\end{equation}
Writing $U = (u_1 \otimes u_2) U_0 (v_1 \otimes v_2)$ gives
\begin{equation}
    \tr_2 T_1(P) = q \Phi_{U,1}(P) = 2 (u_1 V_0 v_1) P (u_1V_0 v_1)^\dag + (u_1V_2v_1) P (u_1V_2v_1)^\dag.
\end{equation}
This satisfies, by the triangle inequality and unitarity,
\begin{equation}
    \|\tr_2 T_1(P)\|_{\rm op} \geq 2 \|(u_1V_0v_1) P (u_1V_0v_1)^\dag\|_{\rm op} - \|(u_1V_2v_1) P (u_1V_2v_1)^\dag\|_{\rm op} = \|P\|_{\rm op}, 
\end{equation}
proving injectivity and thus contradicting~\autoref{fdu:contrary}.

\subsection{Qutrits at $k\geq4$}\label{sec:fdu:four}
For the remaining families, we prove that the map
$P\mapsto\tr_{n+1}T_n(P)$ is injective on all of $M_3$
for an appropriate $n$.

Controlled gates in \dDU{4,3} and \dDU{4,4} are those for which $G$ has a single edge (chosen to be (0,1) without loss of generality) and $\Delta_{10}$ is a nonscalar, diagonal matrix. We therefore study the map with $n=2$. Writing $U$ in the form of~\autoref{eq:cUV}, we recall from~\autoref{sec:hier:controlled} that in this single-edge case, $\Delta_{ab}$ are block diagonal on the blocks $(0,1)\oplus 2$, and $|(\Delta_{ab})_{22}|=1$, for all $a,b$. Therefore $\Phi_{U,1}(\Delta_{ab})\neq 0$ for every $a, b$, since the (22) entry is preserved under the channel. Observing that
\begin{equation}
 \tr_3T_2(\ket a\bra b)
 =3\ket a\bra b\otimes\Phi_{U,1}(\Delta_{ab}),
\end{equation}
we immediately conclude that $\tr_3 T_2$ is injective.

For spectator gates, consider $T_{k-2}(P)$, where $k=4$ for crossed spectators with $\eta = 1$ and $k=5$ for crossed spectators with $\eta\neq 1$ and for parallel spectators. As derived in~\autoref{sec:spectators}, $\mathcal A_{k-2}=\spn\{\mathbbm{1},\Pi\}$ for a rank-one
orthogonal projector $\Pi$.
Since the rightmost blocks of $T_n(P)$ belong to
$\mathcal A_n$, we can write
\begin{equation}
 T_{k-2}(P)=F(P)\otimes\Pi
       +G(P)\otimes(\mathbbm{1}-\Pi).
\end{equation}
$F$ and $G$ separately preserve products, adjoints, and the identity, and thus are both unital representations of $M_3$ on
$\C^{3^{k-2}}$, unitarily equivalent to
$P\mapsto P\otimes\mathbbm{1}_{3^{k-3}}$. In particular,
\begin{equation}
 \|F(P)\|_{\mathrm{op}}
 =\|G(P)\|_{\mathrm{op}}
 =\|P\|_{\mathrm{op}}.
\end{equation}
Tracing the last site gives
\begin{equation}
 \tr_{k-1}T_{k-2}(P)=F(P)+2G(P) \Rightarrow \|\tr_{k-1}T_{k-2}(P)\|_{\mathrm{op}}
 \geq2\|G(P)\|_{\mathrm{op}}-\|F(P)\|_{\mathrm{op}}=\|P\|_{\mathrm{op}}.
 \label{fdu:spectator-injective}
\end{equation}
Thus $\tr_{k-1}T_{k-2}$ is injective, so the level $k$ corner identity reduces to $D_2=0$, a contradiction.

\subsection{Consequences for the line tension}

\begin{corollary}
For $q=2$ and $q=3$ and $k$ finite, the line tension of an \FDU{k} circuit has at most three kinks. 
\end{corollary}
\begin{proof}
\FDU{1} circuits are ordinary dual-unitary, with a flat line tension inside the light cone.

From~\autoref{prop:fdu}, all \FDU{}~gates outside \DU{1} must belong either to $\dDU{k,2}$ or $\dDU{2,k}$ for some finite $k$. If $k=2$, i.e. the gate is \dDU{2}, $\mathcal{E}(v)$ has a kink at $v=0$, and kinks at $|v|=1$ if and only if the gate is entangling (~\autoref{eq:membrane} and~\autoref{eq:membrane2}).

Now suppose $k>2$. We may assume without loss of generality (exchanging sites as needed) that $D_2=0,\tilde{D}_2 \neq 0$. From our complete parametrization, the only remaining candidates are \dDU{2,3} gates with Schmidt rank $\mathcal{R}=q$. From~\autoref{eq:membrane} and \autoref{eq:membrane2}, we obtain the piecewise form for $\mathcal{E}(v)$:
\begin{equation}\label{eq:sheared}
    \mathcal{E}(v) = \begin{cases}
        -v & v \leq -1/3 \\
        \frac{1+v}{2} & -1/3 < v \leq 1 \\
        v & v \geq  1.
    \end{cases}
\end{equation}
The line tension in the interval $[-1/3,0]$ can be deduced in two ways. The \DUs{3} conditions give an explicit formula for $|v| \leq 1/3$~\cite{rampp2026fdu}. It turns out, however, that the form of the line tension outside this interval, derived from $\dDU{2,3}$ alone, leaves no other choice for $\mathcal{E}(v)$ in the remaining interval: convexity~\cite{Jonay2018,rampp2025solvable} imposes a slope $\leq 1/2$ throughout the entire interval, while continuity imposes an average slope of $1/2$. 

\autoref{eq:sheared} has exactly two kinks (indeed, it is the line tension of a \textit{sheared dual unitary} circuit, which is dual unitary on a sheared lattice~\cite{Sommers2024,rampp2024}), completing the proof.
\end{proof}

\end{document}